\pdfoutput=1
\documentclass[aps,prl,reprint,amsmath,amssymb,floatfix,superscriptaddress,nofootinbib,nobibnotes]{revtex4-2}
\usepackage[utf8]{inputenc}
\usepackage[T1]{fontenc}
\usepackage{graphicx}
\usepackage{array}[=2016-10-06]
\usepackage{xcolor}
\usepackage{tikz}
\usepackage{capt-of}
\usepackage{afterpage}
\usetikzlibrary{arrows.meta,calc,decorations.pathreplacing}
\usepackage[colorlinks=true,linkcolor=blue,citecolor=blue,urlcolor=blue]{hyperref}
\hypersetup{pdftitle={Exact density expansion of the pair and bridge functions of the Gaussian-model fluid to tenth order},pdfauthor={Maximilien Levesque}}
\newcommand{\lead}[1]{\textit{#1}}
\newcommand{\cb}{\mathfrak{b}}

\begin{document}
\setcounter{secnumdepth}{3}

\title{Exact density expansion of the pair and bridge functions of the Gaussian-model fluid to tenth order}
\author{Maximilien Levesque}
\email{maximilien.levesque@aqemia.com}
\affiliation{Aqemia}
\date{December 14, 2026}

\begin{abstract}
The theory of liquids is exact except for one function, the bridge function, and its approximations are hard to test: in three dimensions, no bridge function is known analytically beyond the lowest order. This paper establishes, for one model fluid, what can be obtained analytically for the bridge function. In the Gaussian-model fluid of Uhlenbeck and Ford, with Mayer function $f(r) = -\exp (-r^{2}/\sigma ^{2})$, every cluster integral is one Gaussian with rational parameters. We use this property to compute the density expansions of the cavity function $y(r)$, the direct correlation function $c(r)$, the indirect correlation function $t(r) = h(r) - c(r)$ and the bridge function $b(r)$ up to order $\rho ^{10}$. Orders $\rho$ to $\rho ^{7}$ are analytical: finite sums of Gaussians, valid in any dimension. Orders $\rho ^{8}$ to $\rho ^{10}$ are numerical: the same sums, evaluated in three dimensions to at least 19 digits (10 at order $\rho ^{10}$). The lowest orders are given in closed form and all orders as data files. The results reproduce the known virial coefficients up to $B_{12}$ and reveal discrepancies with tables of four articles from 1964 to 2026. We also derive, in analytical form, the density expansions of the hypernetted-chain (HNC) and Percus-Yevick (PY) closures. Both are correct to order $\rho$ and wrong from order $\rho ^{2}$. At order $\rho ^{10}$ the HNC error on $y(r)$ is more than twelve times the coefficient itself. The bridge function starts at order $\rho ^{2}$: $b_{0} = b_{1} = 0$. Its first nonzero coefficient obeys $b_{2}(r) = -t_{1}(r)^{2}/2^{1+d/2}$ in dimension $d$, but order $\rho ^{3}$ proves that the bridge function is not a function of $t(r)$ alone. The series converges only below $\rho \sigma ^{3} \approx 0.44$. These coefficients are a reference without noise, order by order, to test closures and density functionals, and to train and test machine-learned bridge functions.
\end{abstract}

\maketitle

\section{Introduction}\label{sec:I}

\afterpage{\noindent\begin{minipage}{\columnwidth}
\centering
\begin{tikzpicture}[x=1cm,y=1cm,line cap=round,line join=round,
  lbl/.style={font=\small\itshape},
  eq/.style={font=\normalsize},
  flow/.style={-{Stealth[length=5pt,width=4pt]},line width=0.8pt}]
\useasboundingbox (0,0) rectangle (8.6,8.3);

\draw[line width=0.4pt,rounded corners=3pt] (0.05,5.72) rectangle (8.55,8.05);
\node[lbl,fill=white,inner sep=2.5pt] at (4.3,8.05) {two exact relations between $u(r)$ and $g(r)$};
\node[draw,line width=0.7pt,minimum width=3.05cm,minimum height=1.25cm,inner sep=0pt] (oz) at (1.82,7.0) {};
\node[draw,line width=0.7pt,minimum width=4.6cm,minimum height=1.25cm,inner sep=0pt] (cl) at (6.0,7.0) {};
\node[lbl] at ($(oz.north)+(0,-0.27)$) {Ornstein-Zernike};
\node[eq]  at ($(oz.center)+(0,-0.2)$) {$h = c + \rho\, c \ast h$};
\node[lbl] at ($(cl.north)+(0,-0.27)$) {definition of $b$};
\node[eq,anchor=east,inner sep=0pt] (lhs) at ($(cl.center)+(1.3,-0.2)$) {$g = \exp\bigl(-\beta u + t + {}$};
\node[eq,anchor=west,inner sep=1.2pt,draw,circle,line width=0.5pt] (b) at ($(lhs.east)+(0.02,0)$) {$b$};
\node[eq,anchor=west,inner sep=0pt] at ($(b.east)+(0.03,0)$) {$\bigr)$};
\node[font=\small,anchor=west] at (0.3,6.02) {with $\;h = g - 1\;$ and $\;t = h - c$};

\node[draw,dash pattern=on 3pt off 2pt,line width=0.8pt,minimum width=2.9cm,minimum height=0.95cm,inner sep=0pt] (unk) at (6.95,4.62) {$b(r) = \;$\textbf{?}};
\draw[flow] (b.south) -- (b.south |- unk.north);
\node[lbl,anchor=east,align=right] at ($(unk.west)+(-0.2,0)$) {bridge function:\\the only unknown};

\draw[line width=0.8pt] (unk.south) -- (6.95,3.02);
\draw[flow] (6.95,3.02) -- (6.35,3.02);
\node[lbl,anchor=west] at (0.05,3.55) {approximate closures};
\node[eq,anchor=west] at (0.05,2.98) {HNC: $\;b = 0$};
\node[eq,anchor=west] at (2.55,2.98) {PY: $\;b = \ln(1+t) - t$};

\draw[flow] (6.95,3.02) -- (6.95,2.3);
\draw[line width=1.1pt] (0.05,0.12) rectangle (8.55,2.3);
\node[lbl] at (4.3,1.98) {this work: Gaussian-model fluid};
\node[eq] at (4.3,1.38) {$b = b_{2}\,\rho^{2} + b_{3}\,\rho^{3} + \cdots + b_{10}\,\rho^{10} + O(\rho^{11})$};
\node[font=\small] at (4.3,0.78) {$b_{2}$ to $b_{7}$: analytical, in any dimension};
\node[font=\small] at (4.3,0.4) {$b_{8}$ to $b_{10}$: numerical, $d = 3$};
\end{tikzpicture}

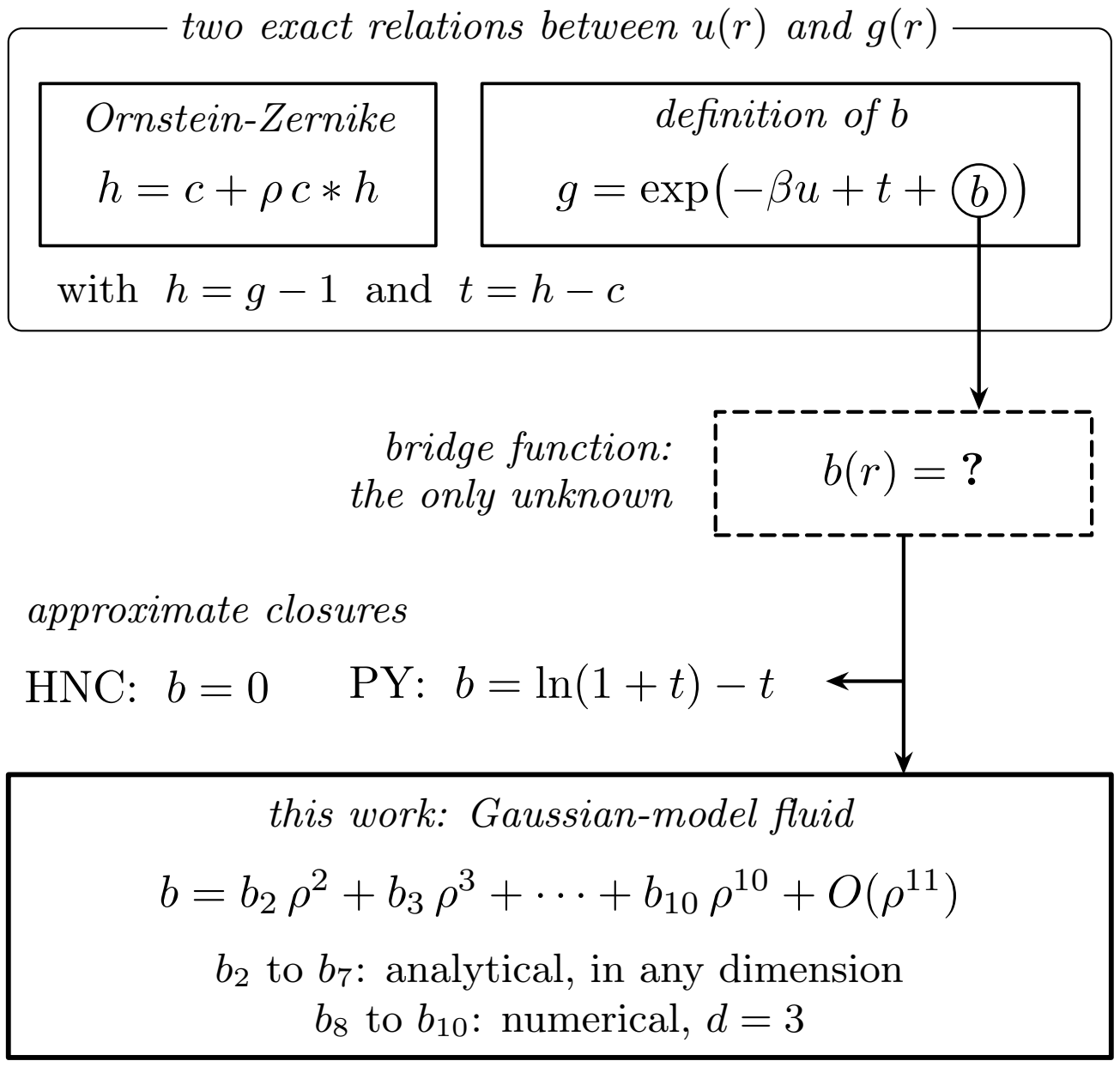
\captionof{figure}{Two exact relations link the pair potential $u(r)$ to the pair distribution function $g(r)$. They are identities: they hold without approximation. The Ornstein-Zernike equation defines the direct correlation function $c(r)$, with $h = g - 1$ and $t = h - c$. The star is a convolution. The second relation defines the bridge function $b(r)$. The two relations leave one function unknown: $b(r)$. A closure replaces it by an approximation: the hypernetted-chain closure (HNC) sets $b = 0$, and the Percus-Yevick closure (PY) sets $b = \ln (1 + t) - t$. This work gives the density expansion of $b(r)$ for the Gaussian-model fluid, up to order $\rho ^{10}$. The coefficients $b_{2}$ to $b_{7}$ are analytical, in any dimension $d$. The coefficients $b_{8}$ to $b_{10}$ are numerical, for $d = 3$: at least 19 digits for $b_{8}$ and $b_{9}$, and at least 10 digits for $b_{10}$.}\label{fig:1}
\end{minipage}\par\medskip}

Most of chemistry and all of biology take place in a liquid. To predict how a liquid organizes around a molecule, one can simulate it, at a high cost. One can also use the theory of liquids: integral equations and classical density functional theory (DFT) give the structure and the free energy of a liquid at a small fraction of that cost~\cite{HansenMcDonald2013,Evans1979,Jeanmairet2013,Ding2017}. These theories are exact in principle. In practice, their accuracy is limited by one function that nobody knows how to compute in general: the bridge function. Its approximations have been built and tested on a few model fluids, above all hard spheres, for which the bridge function is known only numerically. This paper studies a fluid for which it can be obtained analytically, order by order in the density: the Gaussian-model fluid of Uhlenbeck and Ford.

\lead{The bridge function.} The structure of a simple liquid is described by its pair distribution function $g(r)$. Two exact relations link $g(r)$ to the pair potential $u(r)$ (Fig.~\ref{fig:1}). The first, the Ornstein-Zernike (OZ) equation, does not contain $u(r)$: it defines the direct correlation function $c(r)$ from $g(r)$. The second contains $u(r)$ and defines one more function, the bridge function $b(r)$~\cite{OrnsteinZernike1914,HansenMcDonald2013}. Together they are the integral equations of the theory of liquids. They do not fix $b(r)$. A third relation is needed: it is called a closure, and in practice it is an approximation. If $b(r)$ were known, the theory would be exact. In Fig.~\ref{fig:1}, $h(r) = g(r) - 1$ is the total correlation function and $t(r) = h(r) - c(r)$ is the indirect correlation function. We write this function $t(r)$, as in the two articles on the density expansions of closures that are closest to this work~\cite{Shaul2011,Zhang2015}. Articles that build closures, and articles on molecular DFT, usually write it $\gamma (r)$~\cite{KolafaLabikMalijevsky2002,GoodallLee2021,MonteroSantos2019,Ding2017,Belloni2017}. A reader used to $\gamma (r)$ can read $\gamma$ wherever we write $t$.

\lead{The same unknown in density functional theory.} The bridge function has a counterpart in classical DFT. There, the unknown is the excess free energy, a functional of the density~\cite{Evans1979}. It is usually expanded in powers of the change of density around the homogeneous fluid. The second-order term contains only the direct correlation function $c(r)$ of that fluid, and stopping there gives the hypernetted-chain (HNC) approximation. All the higher terms together are the bridge functional. For the fluid around one fixed particle of the same kind, the bridge functional gives the bridge function $b(r)$. It is the main source of error in applications, for example in the molecular DFT of solvation~\cite{Jeanmairet2013,Ding2017}. In this paper we use the language of integral equations, because we compute the pair functions of the homogeneous fluid.

\lead{Today the bridge function is approximated.} HNC sets it to zero~\cite{vanLeeuwen1959,MoritaHiroike1960}. The Percus-Yevick (PY) closure~\cite{PercusYevick1958} and many later closures write it as a function of the indirect correlation function $t(r)$~\cite{Verlet1980,MartynovSarkisov1983,Ballone1986}. Other approaches borrow the bridge function or the bridge functional of hard spheres, or build a simpler one from a coarse-grained density~\cite{Levesque2012,Sergiievskyi2015,Gageat2017}. These approximations are tested against simulations. The alternative is to extract the bridge function from simulations, as was done for water~\cite{Belloni2017}: a closure is then needed only at long range, but the result is numerical and carries noise.

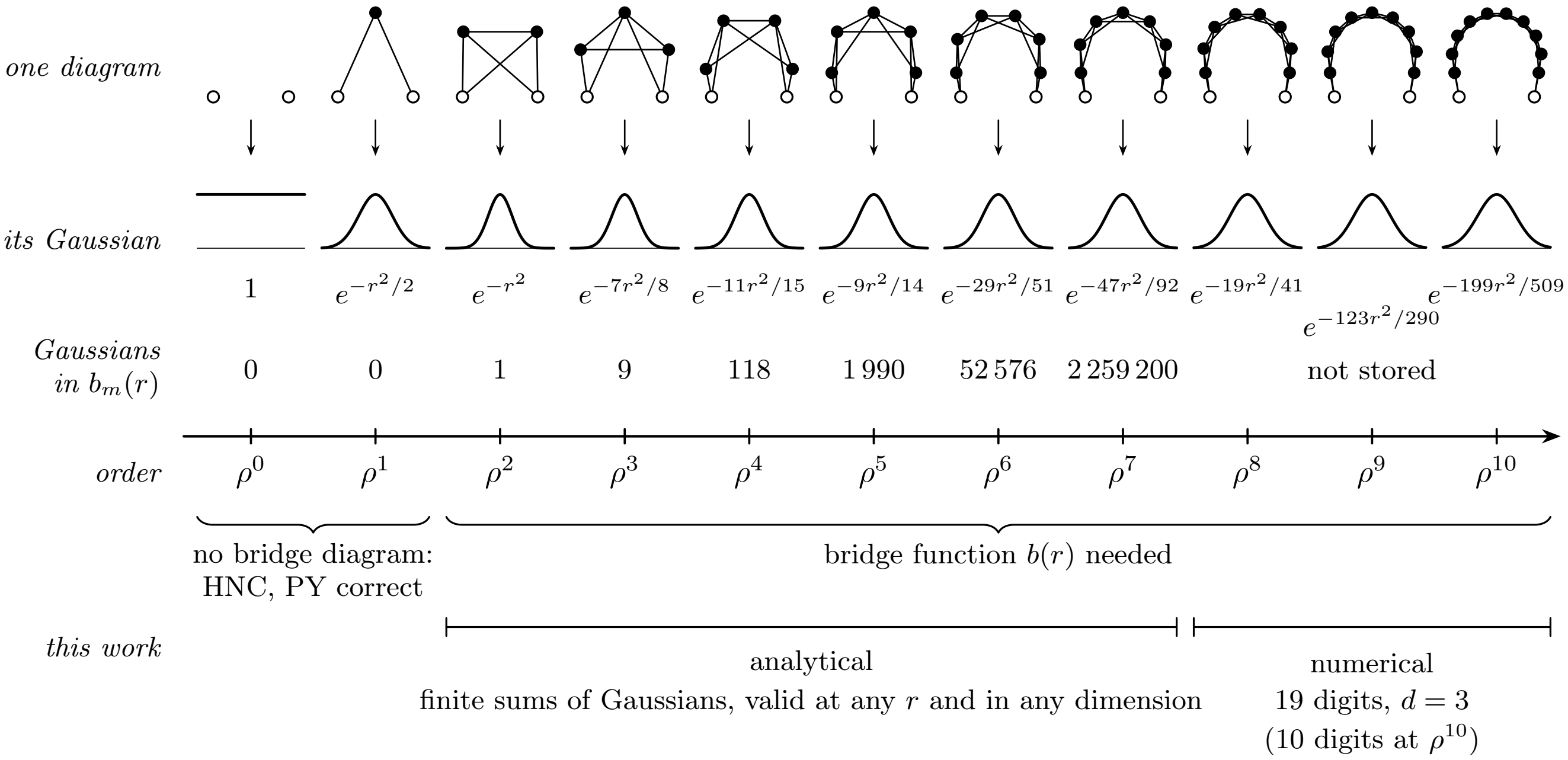
\begin{figure*}
\centering
\begin{tikzpicture}[x=1cm,y=1cm,line cap=round,line join=round,
  root/.style={circle,draw,fill=white,inner sep=0pt,minimum size=3.6pt,line width=0.6pt},
  field/.style={circle,draw,fill=black,inner sep=0pt,minimum size=3.6pt},
  bond/.style={line width=0.5pt},
  lbl/.style={font=\small\itshape},
  num/.style={font=\small}]
\useasboundingbox (0,0.05) rectangle (17.7,8.75);
\node[root] at (2.560,7.640) {};
\node[root] at (3.400,7.640) {};
\draw[line width=0.5pt,-{Stealth[length=3.5pt]}] (2.980,7.380)--(2.980,6.980);
\draw[line width=0.3pt] (2.380,5.950)--(3.580,5.950);
\draw[line width=0.9pt] (2.380,6.550)--(3.580,6.550);
\node[font=\small] at (2.980,5.500) {$1$};
\node[num] at (2.980,4.600) {0};
\draw[line width=0.7pt] (2.980,3.770)--(2.980,3.930);
\node[font=\normalsize] at (2.980,3.450) {$\rho^{0}$};
\draw[bond] (3.950,7.640)--(4.370,8.580);
\draw[bond] (4.370,8.580)--(4.790,7.640);
\node[field] at (4.370,8.580) {};
\node[root] at (3.950,7.640) {};
\node[root] at (4.790,7.640) {};
\draw[line width=0.5pt,-{Stealth[length=3.5pt]}] (4.370,7.380)--(4.370,6.980);
\draw[line width=0.3pt] (3.770,5.950)--(4.970,5.950);
\draw[line width=0.9pt] plot coordinates {(3.7705,5.9536) (3.7855,5.9546) (3.8005,5.9559) (3.8155,5.9575) (3.8305,5.9595) (3.8455,5.9619) (3.8605,5.9648) (3.8755,5.9684) (3.8905,5.9726) (3.9055,5.9777) (3.9205,5.9837) (3.9355,5.9907) (3.9505,5.9988) (3.9655,6.0082) (3.9805,6.0190) (3.9955,6.0312) (4.0105,6.0450) (4.0255,6.0604) (4.0405,6.0775) (4.0555,6.0963) (4.0705,6.1168) (4.0855,6.1390) (4.1005,6.1628) (4.1155,6.1880) (4.1305,6.2145) (4.1455,6.2421) (4.1605,6.2705) (4.1755,6.2994) (4.1905,6.3285) (4.2055,6.3574) (4.2205,6.3857) (4.2355,6.4130) (4.2505,6.4389) (4.2655,6.4629) (4.2805,6.4847) (4.2955,6.5039) (4.3105,6.5201) (4.3255,6.5330) (4.3405,6.5424) (4.3555,6.5481) (4.3705,6.5500) (4.3855,6.5481) (4.4005,6.5424) (4.4155,6.5330) (4.4305,6.5201) (4.4455,6.5039) (4.4605,6.4847) (4.4755,6.4629) (4.4905,6.4389) (4.5055,6.4130) (4.5205,6.3857) (4.5355,6.3574) (4.5505,6.3285) (4.5655,6.2994) (4.5805,6.2705) (4.5955,6.2421) (4.6105,6.2145) (4.6255,6.1880) (4.6405,6.1628) (4.6555,6.1390) (4.6705,6.1168) (4.6855,6.0963) (4.7005,6.0775) (4.7155,6.0604) (4.7305,6.0450) (4.7455,6.0312) (4.7605,6.0190) (4.7755,6.0082) (4.7905,5.9988) (4.8055,5.9907) (4.8205,5.9837) (4.8355,5.9777) (4.8505,5.9726) (4.8655,5.9684) (4.8805,5.9648) (4.8955,5.9619) (4.9105,5.9595) (4.9255,5.9575) (4.9405,5.9559) (4.9555,5.9546) (4.9705,5.9536)};
\node[font=\small] at (4.370,5.500) {$e^{-r^{2}/2}$};
\node[num] at (4.370,4.600) {0};
\draw[line width=0.7pt] (4.370,3.770)--(4.370,3.930);
\node[font=\normalsize] at (4.370,3.450) {$\rho^{1}$};
\draw[bond] (5.341,7.640)--(5.351,8.367);
\draw[bond] (5.351,8.367)--(6.171,8.367);
\draw[bond] (6.171,8.367)--(6.181,7.640);
\draw[bond] (5.341,7.640)--(6.171,8.367);
\draw[bond] (5.351,8.367)--(6.181,7.640);
\node[field] at (5.351,8.367) {};
\node[field] at (6.171,8.367) {};
\node[root] at (5.341,7.640) {};
\node[root] at (6.181,7.640) {};
\draw[line width=0.5pt,-{Stealth[length=3.5pt]}] (5.761,7.380)--(5.761,6.980);
\draw[line width=0.3pt] (5.161,5.950)--(6.361,5.950);
\draw[line width=0.9pt] plot coordinates {(5.1610,5.9500) (5.1760,5.9500) (5.1910,5.9501) (5.2060,5.9501) (5.2210,5.9501) (5.2360,5.9502) (5.2510,5.9504) (5.2660,5.9506) (5.2810,5.9509) (5.2960,5.9513) (5.3110,5.9519) (5.3260,5.9528) (5.3410,5.9540) (5.3560,5.9556) (5.3710,5.9579) (5.3860,5.9610) (5.4010,5.9650) (5.4160,5.9703) (5.4310,5.9771) (5.4460,5.9857) (5.4610,5.9964) (5.4760,6.0095) (5.4910,6.0254) (5.5060,6.0444) (5.5210,6.0666) (5.5360,6.0922) (5.5510,6.1211) (5.5660,6.1534) (5.5810,6.1887) (5.5960,6.2266) (5.6110,6.2664) (5.6260,6.3073) (5.6410,6.3483) (5.6560,6.3885) (5.6710,6.4265) (5.6860,6.4613) (5.7010,6.4916) (5.7160,6.5164) (5.7310,6.5348) (5.7460,6.5462) (5.7610,6.5500) (5.7760,6.5462) (5.7910,6.5348) (5.8060,6.5164) (5.8210,6.4916) (5.8360,6.4613) (5.8510,6.4265) (5.8660,6.3885) (5.8810,6.3483) (5.8960,6.3073) (5.9110,6.2664) (5.9260,6.2266) (5.9410,6.1887) (5.9560,6.1534) (5.9710,6.1211) (5.9860,6.0922) (6.0010,6.0666) (6.0160,6.0444) (6.0310,6.0254) (6.0460,6.0095) (6.0610,5.9964) (6.0760,5.9857) (6.0910,5.9771) (6.1060,5.9703) (6.1210,5.9650) (6.1360,5.9610) (6.1510,5.9579) (6.1660,5.9556) (6.1810,5.9540) (6.1960,5.9528) (6.2110,5.9519) (6.2260,5.9513) (6.2410,5.9509) (6.2560,5.9506) (6.2710,5.9504) (6.2860,5.9502) (6.3010,5.9501) (6.3160,5.9501) (6.3310,5.9501) (6.3460,5.9500) (6.3610,5.9500)};
\node[font=\small] at (5.761,5.500) {$e^{-r^{2}}$};
\node[num] at (5.761,4.600) {1};
\draw[line width=0.7pt] (5.761,3.770)--(5.761,3.930);
\node[font=\normalsize] at (5.761,3.450) {$\rho^{2}$};
\draw[bond] (6.732,7.640)--(6.659,8.167);
\draw[bond] (6.659,8.167)--(7.152,8.580);
\draw[bond] (7.152,8.580)--(7.644,8.167);
\draw[bond] (7.644,8.167)--(7.572,7.640);
\draw[bond] (6.732,7.640)--(7.152,8.580);
\draw[bond] (6.659,8.167)--(7.644,8.167);
\draw[bond] (7.152,8.580)--(7.572,7.640);
\node[field] at (6.659,8.167) {};
\node[field] at (7.152,8.580) {};
\node[field] at (7.644,8.167) {};
\node[root] at (6.732,7.640) {};
\node[root] at (7.572,7.640) {};
\draw[line width=0.5pt,-{Stealth[length=3.5pt]}] (7.152,7.380)--(7.152,6.980);
\draw[line width=0.3pt] (6.552,5.950)--(7.752,5.950);
\draw[line width=0.9pt] plot coordinates {(6.5515,5.9501) (6.5665,5.9501) (6.5815,5.9502) (6.5965,5.9503) (6.6115,5.9504) (6.6265,5.9506) (6.6415,5.9509) (6.6565,5.9513) (6.6715,5.9519) (6.6865,5.9528) (6.7015,5.9539) (6.7165,5.9554) (6.7315,5.9574) (6.7465,5.9601) (6.7615,5.9636) (6.7765,5.9681) (6.7915,5.9738) (6.8065,5.9810) (6.8215,5.9899) (6.8365,6.0008) (6.8515,6.0139) (6.8665,6.0295) (6.8815,6.0478) (6.8965,6.0689) (6.9115,6.0931) (6.9265,6.1202) (6.9415,6.1502) (6.9565,6.1829) (6.9715,6.2179) (6.9865,6.2547) (7.0015,6.2927) (7.0165,6.3312) (7.0315,6.3693) (7.0465,6.4060) (7.0615,6.4405) (7.0765,6.4716) (7.0915,6.4986) (7.1065,6.5205) (7.1215,6.5367) (7.1365,6.5466) (7.1515,6.5500) (7.1665,6.5466) (7.1815,6.5367) (7.1965,6.5205) (7.2115,6.4986) (7.2265,6.4716) (7.2415,6.4405) (7.2565,6.4060) (7.2715,6.3693) (7.2865,6.3312) (7.3015,6.2927) (7.3165,6.2547) (7.3315,6.2179) (7.3465,6.1829) (7.3615,6.1502) (7.3765,6.1202) (7.3915,6.0931) (7.4065,6.0689) (7.4215,6.0478) (7.4365,6.0295) (7.4515,6.0139) (7.4665,6.0008) (7.4815,5.9899) (7.4965,5.9810) (7.5115,5.9738) (7.5265,5.9681) (7.5415,5.9636) (7.5565,5.9601) (7.5715,5.9574) (7.5865,5.9554) (7.6015,5.9539) (7.6165,5.9528) (7.6315,5.9519) (7.6465,5.9513) (7.6615,5.9509) (7.6765,5.9506) (7.6915,5.9504) (7.7065,5.9503) (7.7215,5.9502) (7.7365,5.9501) (7.7515,5.9501)};
\node[font=\small] at (7.152,5.500) {$e^{-7 r^{2}/8}$};
\node[num] at (7.152,4.600) {9};
\draw[line width=0.7pt] (7.152,3.770)--(7.152,3.930);
\node[font=\normalsize] at (7.152,3.450) {$\rho^{3}$};
\draw[bond] (8.122,7.640)--(8.059,7.951);
\draw[bond] (8.059,7.951)--(8.255,8.490);
\draw[bond] (8.255,8.490)--(8.829,8.490);
\draw[bond] (8.829,8.490)--(9.025,7.951);
\draw[bond] (9.025,7.951)--(8.962,7.640);
\draw[bond] (8.122,7.640)--(8.255,8.490);
\draw[bond] (8.059,7.951)--(8.829,8.490);
\draw[bond] (8.255,8.490)--(9.025,7.951);
\draw[bond] (8.829,8.490)--(8.962,7.640);
\node[field] at (8.059,7.951) {};
\node[field] at (8.255,8.490) {};
\node[field] at (8.829,8.490) {};
\node[field] at (9.025,7.951) {};
\node[root] at (8.122,7.640) {};
\node[root] at (8.962,7.640) {};
\draw[line width=0.5pt,-{Stealth[length=3.5pt]}] (8.542,7.380)--(8.542,6.980);
\draw[line width=0.3pt] (7.942,5.950)--(9.142,5.950);
\draw[line width=0.9pt] plot coordinates {(7.9420,5.9503) (7.9570,5.9505) (7.9720,5.9507) (7.9870,5.9510) (8.0020,5.9514) (8.0170,5.9519) (8.0320,5.9526) (8.0470,5.9536) (8.0620,5.9549) (8.0770,5.9566) (8.0920,5.9588) (8.1070,5.9616) (8.1220,5.9651) (8.1370,5.9696) (8.1520,5.9751) (8.1670,5.9819) (8.1820,5.9902) (8.1970,6.0001) (8.2120,6.0119) (8.2270,6.0257) (8.2420,6.0418) (8.2570,6.0602) (8.2720,6.0811) (8.2870,6.1046) (8.3020,6.1304) (8.3170,6.1587) (8.3320,6.1891) (8.3470,6.2214) (8.3620,6.2552) (8.3770,6.2900) (8.3920,6.3253) (8.4070,6.3603) (8.4220,6.3943) (8.4370,6.4267) (8.4520,6.4567) (8.4670,6.4836) (8.4820,6.5066) (8.4970,6.5252) (8.5120,6.5388) (8.5270,6.5472) (8.5420,6.5500) (8.5570,6.5472) (8.5720,6.5388) (8.5870,6.5252) (8.6020,6.5066) (8.6170,6.4836) (8.6320,6.4567) (8.6470,6.4267) (8.6620,6.3943) (8.6770,6.3603) (8.6920,6.3253) (8.7070,6.2900) (8.7220,6.2552) (8.7370,6.2214) (8.7520,6.1891) (8.7670,6.1587) (8.7820,6.1304) (8.7970,6.1046) (8.8120,6.0811) (8.8270,6.0602) (8.8420,6.0418) (8.8570,6.0257) (8.8720,6.0119) (8.8870,6.0001) (8.9020,5.9902) (8.9170,5.9819) (8.9320,5.9751) (8.9470,5.9696) (8.9620,5.9651) (8.9770,5.9616) (8.9920,5.9588) (9.0070,5.9566) (9.0220,5.9549) (9.0370,5.9536) (9.0520,5.9526) (9.0670,5.9519) (9.0820,5.9514) (9.0970,5.9510) (9.1120,5.9507) (9.1270,5.9505) (9.1420,5.9503)};
\node[font=\small] at (8.542,5.500) {$e^{-11 r^{2}/15}$};
\node[num] at (8.542,4.600) {118};
\draw[line width=0.7pt] (8.542,3.770)--(8.542,3.930);
\node[font=\normalsize] at (8.542,3.450) {$\rho^{4}$};
\draw[bond] (9.512,7.640)--(9.463,7.909);
\draw[bond] (9.463,7.909)--(9.523,8.367);
\draw[bond] (9.523,8.367)--(9.932,8.580);
\draw[bond] (9.932,8.580)--(10.342,8.367);
\draw[bond] (10.342,8.367)--(10.402,7.909);
\draw[bond] (10.402,7.909)--(10.352,7.640);
\draw[bond] (9.512,7.640)--(9.523,8.367);
\draw[bond] (9.463,7.909)--(9.932,8.580);
\draw[bond] (9.523,8.367)--(10.342,8.367);
\draw[bond] (9.932,8.580)--(10.402,7.909);
\draw[bond] (10.342,8.367)--(10.352,7.640);
\node[field] at (9.463,7.909) {};
\node[field] at (9.523,8.367) {};
\node[field] at (9.932,8.580) {};
\node[field] at (10.342,8.367) {};
\node[field] at (10.402,7.909) {};
\node[root] at (9.512,7.640) {};
\node[root] at (10.352,7.640) {};
\draw[line width=0.5pt,-{Stealth[length=3.5pt]}] (9.932,7.380)--(9.932,6.980);
\draw[line width=0.3pt] (9.332,5.950)--(10.532,5.950);
\draw[line width=0.9pt] plot coordinates {(9.3325,5.9508) (9.3475,5.9511) (9.3625,5.9516) (9.3775,5.9521) (9.3925,5.9529) (9.4075,5.9539) (9.4225,5.9552) (9.4375,5.9568) (9.4525,5.9589) (9.4675,5.9615) (9.4825,5.9648) (9.4975,5.9689) (9.5125,5.9738) (9.5275,5.9799) (9.5425,5.9872) (9.5575,5.9959) (9.5725,6.0061) (9.5875,6.0181) (9.6025,6.0319) (9.6175,6.0478) (9.6325,6.0657) (9.6475,6.0859) (9.6625,6.1082) (9.6775,6.1327) (9.6925,6.1593) (9.7075,6.1877) (9.7225,6.2179) (9.7375,6.2494) (9.7525,6.2818) (9.7675,6.3147) (9.7825,6.3476) (9.7975,6.3800) (9.8125,6.4111) (9.8275,6.4405) (9.8425,6.4674) (9.8575,6.4914) (9.8725,6.5118) (9.8875,6.5282) (9.9025,6.5402) (9.9175,6.5475) (9.9325,6.5500) (9.9475,6.5475) (9.9625,6.5402) (9.9775,6.5282) (9.9925,6.5118) (10.0075,6.4914) (10.0225,6.4674) (10.0375,6.4405) (10.0525,6.4111) (10.0675,6.3800) (10.0825,6.3476) (10.0975,6.3147) (10.1125,6.2818) (10.1275,6.2494) (10.1425,6.2179) (10.1575,6.1877) (10.1725,6.1593) (10.1875,6.1327) (10.2025,6.1082) (10.2175,6.0859) (10.2325,6.0657) (10.2475,6.0478) (10.2625,6.0319) (10.2775,6.0181) (10.2925,6.0061) (10.3075,5.9959) (10.3225,5.9872) (10.3375,5.9799) (10.3525,5.9738) (10.3675,5.9689) (10.3825,5.9648) (10.3975,5.9615) (10.4125,5.9589) (10.4275,5.9568) (10.4425,5.9552) (10.4575,5.9539) (10.4725,5.9529) (10.4875,5.9521) (10.5025,5.9516) (10.5175,5.9511) (10.5325,5.9508)};
\node[font=\small] at (9.932,5.500) {$e^{-9 r^{2}/14}$};
\node[num] at (9.932,4.600) {1\,990};
\draw[line width=0.7pt] (9.932,3.770)--(9.932,3.930);
\node[font=\normalsize] at (9.932,3.450) {$\rho^{5}$};
\draw[bond] (10.903,7.640)--(10.853,7.909);
\draw[bond] (10.853,7.909)--(10.866,8.283);
\draw[bond] (10.866,8.283)--(11.136,8.544);
\draw[bond] (11.136,8.544)--(11.510,8.544);
\draw[bond] (11.510,8.544)--(11.780,8.283);
\draw[bond] (11.780,8.283)--(11.793,7.909);
\draw[bond] (11.793,7.909)--(11.743,7.640);
\draw[bond] (10.903,7.640)--(10.866,8.283);
\draw[bond] (10.853,7.909)--(11.136,8.544);
\draw[bond] (10.866,8.283)--(11.510,8.544);
\draw[bond] (11.136,8.544)--(11.780,8.283);
\draw[bond] (11.510,8.544)--(11.793,7.909);
\draw[bond] (11.780,8.283)--(11.743,7.640);
\node[field] at (10.853,7.909) {};
\node[field] at (10.866,8.283) {};
\node[field] at (11.136,8.544) {};
\node[field] at (11.510,8.544) {};
\node[field] at (11.780,8.283) {};
\node[field] at (11.793,7.909) {};
\node[root] at (10.903,7.640) {};
\node[root] at (11.743,7.640) {};
\draw[line width=0.5pt,-{Stealth[length=3.5pt]}] (11.323,7.380)--(11.323,6.980);
\draw[line width=0.3pt] (10.723,5.950)--(11.923,5.950);
\draw[line width=0.9pt] plot coordinates {(10.7230,5.9518) (10.7380,5.9524) (10.7530,5.9531) (10.7680,5.9541) (10.7830,5.9554) (10.7980,5.9570) (10.8130,5.9589) (10.8280,5.9614) (10.8430,5.9644) (10.8580,5.9682) (10.8730,5.9727) (10.8880,5.9781) (10.9030,5.9846) (10.9180,5.9923) (10.9330,6.0013) (10.9480,6.0117) (10.9630,6.0238) (10.9780,6.0375) (10.9930,6.0531) (11.0080,6.0705) (11.0230,6.0899) (11.0380,6.1113) (11.0530,6.1345) (11.0680,6.1596) (11.0830,6.1863) (11.0980,6.2146) (11.1130,6.2440) (11.1280,6.2744) (11.1430,6.3053) (11.1580,6.3363) (11.1730,6.3670) (11.1880,6.3968) (11.2030,6.4253) (11.2180,6.4520) (11.2330,6.4763) (11.2480,6.4978) (11.2630,6.5161) (11.2780,6.5307) (11.2930,6.5413) (11.3080,6.5478) (11.3230,6.5500) (11.3380,6.5478) (11.3530,6.5413) (11.3680,6.5307) (11.3830,6.5161) (11.3980,6.4978) (11.4130,6.4763) (11.4280,6.4520) (11.4430,6.4253) (11.4580,6.3968) (11.4730,6.3670) (11.4880,6.3363) (11.5030,6.3053) (11.5180,6.2744) (11.5330,6.2440) (11.5480,6.2146) (11.5630,6.1863) (11.5780,6.1596) (11.5930,6.1345) (11.6080,6.1113) (11.6230,6.0899) (11.6380,6.0705) (11.6530,6.0531) (11.6680,6.0375) (11.6830,6.0238) (11.6980,6.0117) (11.7130,6.0013) (11.7280,5.9923) (11.7430,5.9846) (11.7580,5.9781) (11.7730,5.9727) (11.7880,5.9682) (11.8030,5.9644) (11.8180,5.9614) (11.8330,5.9589) (11.8480,5.9570) (11.8630,5.9554) (11.8780,5.9541) (11.8930,5.9531) (11.9080,5.9524) (11.9230,5.9518)};
\node[font=\small] at (11.323,5.500) {$e^{-29 r^{2}/51}$};
\node[num] at (11.323,4.600) {52\,576};
\draw[line width=0.7pt] (11.323,3.770)--(11.323,3.930);
\node[font=\normalsize] at (11.323,3.450) {$\rho^{6}$};
\draw[bond] (12.293,7.640)--(12.244,7.909);
\draw[bond] (12.244,7.909)--(12.235,8.223);
\draw[bond] (12.235,8.223)--(12.415,8.481);
\draw[bond] (12.415,8.481)--(12.713,8.580);
\draw[bond] (12.713,8.580)--(13.012,8.481);
\draw[bond] (13.012,8.481)--(13.192,8.223);
\draw[bond] (13.192,8.223)--(13.183,7.909);
\draw[bond] (13.183,7.909)--(13.133,7.640);
\draw[bond] (12.293,7.640)--(12.235,8.223);
\draw[bond] (12.244,7.909)--(12.415,8.481);
\draw[bond] (12.235,8.223)--(12.713,8.580);
\draw[bond] (12.415,8.481)--(13.012,8.481);
\draw[bond] (12.713,8.580)--(13.192,8.223);
\draw[bond] (13.012,8.481)--(13.183,7.909);
\draw[bond] (13.192,8.223)--(13.133,7.640);
\node[field] at (12.244,7.909) {};
\node[field] at (12.235,8.223) {};
\node[field] at (12.415,8.481) {};
\node[field] at (12.713,8.580) {};
\node[field] at (13.012,8.481) {};
\node[field] at (13.192,8.223) {};
\node[field] at (13.183,7.909) {};
\node[root] at (12.293,7.640) {};
\node[root] at (13.133,7.640) {};
\draw[line width=0.5pt,-{Stealth[length=3.5pt]}] (12.713,7.380)--(12.713,6.980);
\draw[line width=0.3pt] (12.114,5.950)--(13.313,5.950);
\draw[line width=0.9pt] plot coordinates {(12.1135,5.9532) (12.1285,5.9542) (12.1435,5.9553) (12.1585,5.9568) (12.1735,5.9587) (12.1885,5.9609) (12.2035,5.9637) (12.2185,5.9671) (12.2335,5.9711) (12.2485,5.9759) (12.2635,5.9816) (12.2785,5.9884) (12.2935,5.9962) (12.3085,6.0053) (12.3235,6.0158) (12.3385,6.0277) (12.3535,6.0413) (12.3685,6.0564) (12.3835,6.0733) (12.3985,6.0919) (12.4135,6.1122) (12.4285,6.1343) (12.4435,6.1580) (12.4585,6.1832) (12.4735,6.2098) (12.4885,6.2375) (12.5035,6.2661) (12.5185,6.2953) (12.5335,6.3247) (12.5485,6.3540) (12.5635,6.3827) (12.5785,6.4104) (12.5935,6.4367) (12.6085,6.4612) (12.6235,6.4834) (12.6385,6.5029) (12.6535,6.5194) (12.6685,6.5326) (12.6835,6.5422) (12.6985,6.5480) (12.7135,6.5500) (12.7285,6.5480) (12.7435,6.5422) (12.7585,6.5326) (12.7735,6.5194) (12.7885,6.5029) (12.8035,6.4834) (12.8185,6.4612) (12.8335,6.4367) (12.8485,6.4104) (12.8635,6.3827) (12.8785,6.3540) (12.8935,6.3247) (12.9085,6.2953) (12.9235,6.2661) (12.9385,6.2375) (12.9535,6.2098) (12.9685,6.1832) (12.9835,6.1580) (12.9985,6.1343) (13.0135,6.1122) (13.0285,6.0919) (13.0435,6.0733) (13.0585,6.0564) (13.0735,6.0413) (13.0885,6.0277) (13.1035,6.0158) (13.1185,6.0053) (13.1335,5.9962) (13.1485,5.9884) (13.1635,5.9816) (13.1785,5.9759) (13.1935,5.9711) (13.2085,5.9671) (13.2235,5.9637) (13.2385,5.9609) (13.2535,5.9587) (13.2685,5.9568) (13.2835,5.9553) (13.2985,5.9542) (13.3135,5.9532)};
\node[font=\small] at (12.713,5.500) {$e^{-47 r^{2}/92}$};
\node[num] at (12.713,4.600) {2\,259\,200};
\draw[line width=0.7pt] (12.713,3.770)--(12.713,3.930);
\node[font=\normalsize] at (12.713,3.450) {$\rho^{7}$};
\draw[bond] (13.684,7.640)--(13.634,7.909);
\draw[bond] (13.634,7.909)--(13.614,8.179);
\draw[bond] (13.614,8.179)--(13.737,8.420);
\draw[bond] (13.737,8.420)--(13.969,8.561);
\draw[bond] (13.969,8.561)--(14.239,8.561);
\draw[bond] (14.239,8.561)--(14.471,8.420);
\draw[bond] (14.471,8.420)--(14.594,8.179);
\draw[bond] (14.594,8.179)--(14.574,7.909);
\draw[bond] (14.574,7.909)--(14.524,7.640);
\draw[bond] (13.684,7.640)--(13.614,8.179);
\draw[bond] (13.634,7.909)--(13.737,8.420);
\draw[bond] (13.614,8.179)--(13.969,8.561);
\draw[bond] (13.737,8.420)--(14.239,8.561);
\draw[bond] (13.969,8.561)--(14.471,8.420);
\draw[bond] (14.239,8.561)--(14.594,8.179);
\draw[bond] (14.471,8.420)--(14.574,7.909);
\draw[bond] (14.594,8.179)--(14.524,7.640);
\node[field] at (13.634,7.909) {};
\node[field] at (13.614,8.179) {};
\node[field] at (13.737,8.420) {};
\node[field] at (13.969,8.561) {};
\node[field] at (14.239,8.561) {};
\node[field] at (14.471,8.420) {};
\node[field] at (14.594,8.179) {};
\node[field] at (14.574,7.909) {};
\node[root] at (13.684,7.640) {};
\node[root] at (14.524,7.640) {};
\draw[line width=0.5pt,-{Stealth[length=3.5pt]}] (14.104,7.380)--(14.104,6.980);
\draw[line width=0.3pt] (13.504,5.950)--(14.704,5.950);
\draw[line width=0.9pt] plot coordinates {(13.5040,5.9552) (13.5190,5.9566) (13.5340,5.9583) (13.5490,5.9603) (13.5640,5.9628) (13.5790,5.9659) (13.5940,5.9695) (13.6090,5.9737) (13.6240,5.9788) (13.6390,5.9847) (13.6540,5.9916) (13.6690,5.9995) (13.6840,6.0087) (13.6990,6.0190) (13.7140,6.0308) (13.7290,6.0440) (13.7440,6.0587) (13.7590,6.0750) (13.7740,6.0928) (13.7890,6.1122) (13.8040,6.1332) (13.8190,6.1557) (13.8340,6.1795) (13.8490,6.2046) (13.8640,6.2308) (13.8790,6.2578) (13.8940,6.2855) (13.9090,6.3135) (13.9240,6.3414) (13.9390,6.3691) (13.9540,6.3960) (13.9690,6.4219) (13.9840,6.4463) (13.9990,6.4688) (14.0140,6.4892) (14.0290,6.5071) (14.0440,6.5222) (14.0590,6.5342) (14.0740,6.5429) (14.0890,6.5482) (14.1040,6.5500) (14.1190,6.5482) (14.1340,6.5429) (14.1490,6.5342) (14.1640,6.5222) (14.1790,6.5071) (14.1940,6.4892) (14.2090,6.4688) (14.2240,6.4463) (14.2390,6.4219) (14.2540,6.3960) (14.2690,6.3691) (14.2840,6.3414) (14.2990,6.3135) (14.3140,6.2855) (14.3290,6.2578) (14.3440,6.2308) (14.3590,6.2046) (14.3740,6.1795) (14.3890,6.1557) (14.4040,6.1332) (14.4190,6.1122) (14.4340,6.0928) (14.4490,6.0750) (14.4640,6.0587) (14.4790,6.0440) (14.4940,6.0308) (14.5090,6.0190) (14.5240,6.0087) (14.5390,5.9995) (14.5540,5.9916) (14.5690,5.9847) (14.5840,5.9788) (14.5990,5.9737) (14.6140,5.9695) (14.6290,5.9659) (14.6440,5.9628) (14.6590,5.9603) (14.6740,5.9583) (14.6890,5.9566) (14.7040,5.9552)};
\node[font=\small] at (14.104,5.500) {$e^{-19 r^{2}/41}$};
\draw[line width=0.7pt] (14.104,3.770)--(14.104,3.930);
\node[font=\normalsize] at (14.104,3.450) {$\rho^{8}$};
\draw[bond] (15.074,7.640)--(15.025,7.909);
\draw[bond] (15.025,7.909)--(14.999,8.145);
\draw[bond] (14.999,8.145)--(15.085,8.367);
\draw[bond] (15.085,8.367)--(15.264,8.524);
\draw[bond] (15.264,8.524)--(15.494,8.580);
\draw[bond] (15.494,8.580)--(15.725,8.524);
\draw[bond] (15.725,8.524)--(15.904,8.367);
\draw[bond] (15.904,8.367)--(15.990,8.145);
\draw[bond] (15.990,8.145)--(15.964,7.909);
\draw[bond] (15.964,7.909)--(15.914,7.640);
\draw[bond] (15.074,7.640)--(14.999,8.145);
\draw[bond] (15.025,7.909)--(15.085,8.367);
\draw[bond] (14.999,8.145)--(15.264,8.524);
\draw[bond] (15.085,8.367)--(15.494,8.580);
\draw[bond] (15.264,8.524)--(15.725,8.524);
\draw[bond] (15.494,8.580)--(15.904,8.367);
\draw[bond] (15.725,8.524)--(15.990,8.145);
\draw[bond] (15.904,8.367)--(15.964,7.909);
\draw[bond] (15.990,8.145)--(15.914,7.640);
\node[field] at (15.025,7.909) {};
\node[field] at (14.999,8.145) {};
\node[field] at (15.085,8.367) {};
\node[field] at (15.264,8.524) {};
\node[field] at (15.494,8.580) {};
\node[field] at (15.725,8.524) {};
\node[field] at (15.904,8.367) {};
\node[field] at (15.990,8.145) {};
\node[field] at (15.964,7.909) {};
\node[root] at (15.074,7.640) {};
\node[root] at (15.914,7.640) {};
\draw[line width=0.5pt,-{Stealth[length=3.5pt]}] (15.494,7.380)--(15.494,6.980);
\draw[line width=0.3pt] (14.894,5.950)--(16.095,5.950);
\draw[line width=0.9pt] plot coordinates {(14.8945,5.9578) (14.9095,5.9597) (14.9245,5.9619) (14.9395,5.9646) (14.9545,5.9678) (14.9695,5.9716) (14.9845,5.9760) (14.9995,5.9812) (15.0145,5.9872) (15.0295,5.9942) (15.0445,6.0021) (15.0595,6.0112) (15.0745,6.0214) (15.0895,6.0329) (15.1045,6.0458) (15.1195,6.0600) (15.1345,6.0756) (15.1495,6.0927) (15.1645,6.1113) (15.1795,6.1312) (15.1945,6.1526) (15.2095,6.1752) (15.2245,6.1990) (15.2395,6.2238) (15.2545,6.2495) (15.2695,6.2758) (15.2845,6.3024) (15.2995,6.3292) (15.3145,6.3559) (15.3295,6.3820) (15.3445,6.4074) (15.3595,6.4316) (15.3745,6.4543) (15.3895,6.4753) (15.4045,6.4941) (15.4195,6.5106) (15.4345,6.5245) (15.4495,6.5355) (15.4645,6.5435) (15.4795,6.5484) (15.4945,6.5500) (15.5095,6.5484) (15.5245,6.5435) (15.5395,6.5355) (15.5545,6.5245) (15.5695,6.5106) (15.5845,6.4941) (15.5995,6.4753) (15.6145,6.4543) (15.6295,6.4316) (15.6445,6.4074) (15.6595,6.3820) (15.6745,6.3559) (15.6895,6.3292) (15.7045,6.3024) (15.7195,6.2758) (15.7345,6.2495) (15.7495,6.2238) (15.7645,6.1990) (15.7795,6.1752) (15.7945,6.1526) (15.8095,6.1312) (15.8245,6.1113) (15.8395,6.0927) (15.8545,6.0756) (15.8695,6.0600) (15.8845,6.0458) (15.8995,6.0329) (15.9145,6.0214) (15.9295,6.0112) (15.9445,6.0021) (15.9595,5.9942) (15.9745,5.9872) (15.9895,5.9812) (16.0045,5.9760) (16.0195,5.9716) (16.0345,5.9678) (16.0495,5.9646) (16.0645,5.9619) (16.0795,5.9597) (16.0945,5.9578)};
\node[font=\small] at (15.494,5.140) {$e^{-123 r^{2}/290}$};
\draw[line width=0.7pt] (15.494,3.770)--(15.494,3.930);
\node[font=\normalsize] at (15.494,3.450) {$\rho^{9}$};
\draw[bond] (16.465,7.640)--(16.415,7.909);
\draw[bond] (16.415,7.909)--(16.387,8.119);
\draw[bond] (16.387,8.119)--(16.447,8.322);
\draw[bond] (16.447,8.322)--(16.586,8.481);
\draw[bond] (16.586,8.481)--(16.779,8.569);
\draw[bond] (16.779,8.569)--(16.991,8.569);
\draw[bond] (16.991,8.569)--(17.184,8.481);
\draw[bond] (17.184,8.481)--(17.323,8.322);
\draw[bond] (17.323,8.322)--(17.383,8.119);
\draw[bond] (17.383,8.119)--(17.355,7.909);
\draw[bond] (17.355,7.909)--(17.305,7.640);
\draw[bond] (16.465,7.640)--(16.387,8.119);
\draw[bond] (16.415,7.909)--(16.447,8.322);
\draw[bond] (16.387,8.119)--(16.586,8.481);
\draw[bond] (16.447,8.322)--(16.779,8.569);
\draw[bond] (16.586,8.481)--(16.991,8.569);
\draw[bond] (16.779,8.569)--(17.184,8.481);
\draw[bond] (16.991,8.569)--(17.323,8.322);
\draw[bond] (17.184,8.481)--(17.383,8.119);
\draw[bond] (17.323,8.322)--(17.355,7.909);
\draw[bond] (17.383,8.119)--(17.305,7.640);
\node[field] at (16.415,7.909) {};
\node[field] at (16.387,8.119) {};
\node[field] at (16.447,8.322) {};
\node[field] at (16.586,8.481) {};
\node[field] at (16.779,8.569) {};
\node[field] at (16.991,8.569) {};
\node[field] at (17.184,8.481) {};
\node[field] at (17.323,8.322) {};
\node[field] at (17.383,8.119) {};
\node[field] at (17.355,7.909) {};
\node[root] at (16.465,7.640) {};
\node[root] at (17.305,7.640) {};
\draw[line width=0.5pt,-{Stealth[length=3.5pt]}] (16.885,7.380)--(16.885,6.980);
\draw[line width=0.3pt] (16.285,5.950)--(17.485,5.950);
\draw[line width=0.9pt] plot coordinates {(16.2850,5.9610) (16.3000,5.9633) (16.3150,5.9662) (16.3300,5.9695) (16.3450,5.9734) (16.3600,5.9780) (16.3750,5.9833) (16.3900,5.9893) (16.4050,5.9963) (16.4200,6.0042) (16.4350,6.0131) (16.4500,6.0232) (16.4650,6.0344) (16.4800,6.0468) (16.4950,6.0606) (16.5100,6.0756) (16.5250,6.0920) (16.5400,6.1097) (16.5550,6.1287) (16.5700,6.1490) (16.5850,6.1705) (16.6000,6.1931) (16.6150,6.2167) (16.6300,6.2411) (16.6450,6.2662) (16.6600,6.2917) (16.6750,6.3174) (16.6900,6.3431) (16.7050,6.3685) (16.7200,6.3933) (16.7350,6.4172) (16.7500,6.4399) (16.7650,6.4612) (16.7800,6.4808) (16.7950,6.4983) (16.8100,6.5136) (16.8250,6.5265) (16.8400,6.5366) (16.8550,6.5440) (16.8700,6.5485) (16.8850,6.5500) (16.9000,6.5485) (16.9150,6.5440) (16.9300,6.5366) (16.9450,6.5265) (16.9600,6.5136) (16.9750,6.4983) (16.9900,6.4808) (17.0050,6.4612) (17.0200,6.4399) (17.0350,6.4172) (17.0500,6.3933) (17.0650,6.3685) (17.0800,6.3431) (17.0950,6.3174) (17.1100,6.2917) (17.1250,6.2662) (17.1400,6.2411) (17.1550,6.2167) (17.1700,6.1931) (17.1850,6.1705) (17.2000,6.1490) (17.2150,6.1287) (17.2300,6.1097) (17.2450,6.0920) (17.2600,6.0756) (17.2750,6.0606) (17.2900,6.0468) (17.3050,6.0344) (17.3200,6.0232) (17.3350,6.0131) (17.3500,6.0042) (17.3650,5.9963) (17.3800,5.9893) (17.3950,5.9833) (17.4100,5.9780) (17.4250,5.9734) (17.4400,5.9695) (17.4550,5.9662) (17.4700,5.9633) (17.4850,5.9610)};
\node[font=\small] at (16.885,5.500) {$e^{-199 r^{2}/509}$};
\draw[line width=0.7pt] (16.885,3.770)--(16.885,3.930);
\node[font=\normalsize] at (16.885,3.450) {$\rho^{10}$};
\node[num] at (15.494,4.600) {not stored};
\draw[line width=0.8pt,-{Stealth[length=6pt]}] (2.230,3.850)--(17.6,3.850);
\node[lbl,anchor=east] at (2.080,7.950) {one diagram};
\node[lbl,anchor=east] at (2.080,6.050) {its Gaussian};
\node[lbl,anchor=east,align=right] at (2.080,4.600) {Gaussians\\in $b_{m}(r)$};
\node[lbl,anchor=east] at (2.080,3.450) {order};
\node[lbl,anchor=east] at (2.080,1.5) {this work};
\draw[decorate,decoration={brace,mirror,amplitude=5pt},line width=0.6pt] (2.380,2.950)--(4.970,2.950);
\node[num,align=center] at (3.675,2.330) {no bridge diagram:\\HNC, PY correct};
\draw[decorate,decoration={brace,mirror,amplitude=5pt},line width=0.6pt] (5.161,2.950)--(17.485,2.950);
\node[num] at (11.323,2.510) {bridge function $b(r)$ needed};
\draw[line width=0.6pt] (5.161,1.72)--(13.313,1.72);
\draw[line width=0.6pt] (5.161,1.62)--(5.161,1.82);
\draw[line width=0.6pt] (13.313,1.62)--(13.313,1.82);
\node[num] at (9.237,1.32) {analytical};
\draw[line width=0.6pt] (13.504,1.72)--(17.485,1.72);
\draw[line width=0.6pt] (13.504,1.62)--(13.504,1.82);
\draw[line width=0.6pt] (17.485,1.62)--(17.485,1.82);
\node[num] at (15.494,1.32) {numerical};
\node[num] at (9.237,0.88) {finite sums of Gaussians, valid at any $r$ and in any dimension};
\node[num] at (15.494,0.88) {19 digits, $d = 3$};
\node[num] at (15.494,0.46) {(10 digits at $\rho^{10}$)};
\end{tikzpicture}
\caption{Diagrams and Gaussians, order by order in the density. The top row shows, for each order $\rho ^{m}$, one diagram with $m$ field points. Open circles are the two roots, filled circles are the field points, and each line is a bond $f$. From order $\rho ^{2}$ on, the diagram shown is a bridge diagram. The second row shows the Gaussian of each diagram: for the Gaussian-model fluid, each diagram is one Gaussian (Sec.~\ref{sec:III}). The curve is drawn with its true width and without its prefactor. At order $\rho ^{0}$ there is no field point and the value is 1. The third row gives the number of Gaussians in the bridge coefficient $b_{m}(r)$, once all bridge diagrams of that order are summed. Orders $\rho ^{0}$ and $\rho ^{1}$ have no bridge diagram, so HNC and PY are correct there. From order $\rho ^{2}$ on, the bridge function is needed. The bottom row shows what this work gives. Orders $\rho ^{2}$ to $\rho ^{7}$ are analytical. Orders $\rho ^{8}$ to $\rho ^{10}$ are numerical: their Gaussians are too many to store, and their sums are evaluated for $d = 3$, with at least 19 digits at orders $\rho ^{8}$ and $\rho ^{9}$ and at least 10 digits at order $\rho ^{10}$.}\label{fig:3}
\end{figure*}

\begin{figure*}
\includegraphics[width=0.98\textwidth]{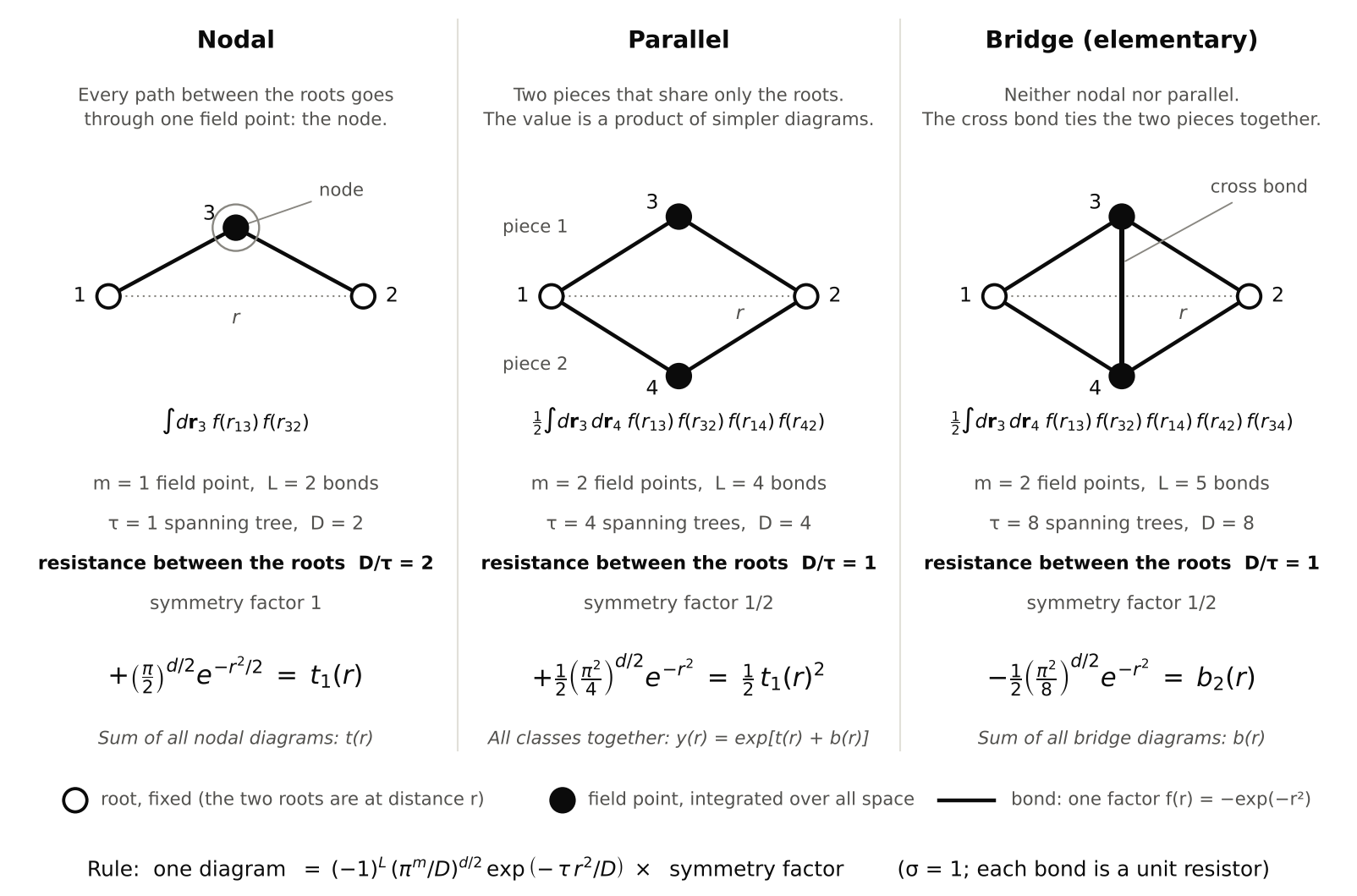}
\caption{The three classes of diagrams, and the rule ``one diagram, one Gaussian''. Each column shows the simplest diagram of one class. Open circles are the two roots, 1 and 2, held at distance $r$. Filled circles are the field points, 3 and 4, integrated over all space. Each line is a bond and carries one Mayer function $f$. The left diagram is nodal: every path between the roots goes through the node. It is the only diagram of $t_{1}(r)$. The middle diagram is parallel: it is made of two pieces that share only the roots, and its value is the product $t_{1}(r)^{2}/2$. The right diagram is a bridge diagram: the cross bond ties the two pieces together. It is the only diagram of $b_{2}(r)$. Under each diagram we give the integral that it stands for, the number $m$ of field points, the number $L$ of bonds, the number $\tau$ of spanning trees, the number $D$ of spanning forests made of two trees, one for each root, and the symmetry factor. The symmetry factor is 1/2 when the exchange of the two field points leaves the diagram unchanged. The last line is the resulting Gaussian, with $\sigma = 1$. If each bond is replaced by a unit resistor, $D/\tau$ is the electrical resistance between the roots. It sets the width of the Gaussian.}\label{fig:4}
\end{figure*}

\lead{Few bridge functions are known beyond the approximate closures.} We know of four kinds. (i) In one dimension, fluids with nearest-neighbour interactions, such as hard rods, are solvable analytically~\cite{Salsburg1953,Santos2016}, and their bridge function follows from this solution~\cite{MonteroSantos2019}. (ii) For hard spheres in three dimensions, the density coefficients of $b(r)$ are known up to order $\rho ^{6}$~\cite{KolafaLabik2006}. The bridge function can also be expanded in diagrams whose bonds are the full $h(r)$ instead of the Mayer function. This is the skeleton expansion (Sec.~\ref{sec:skel}), known up to order $\rho ^{4}$~\cite{KwakKofke2005}. These results are numerical: they come from Monte Carlo integration of the diagrams. (iii) Bridge functions have been extracted from simulations of hard spheres, soft spheres and plasmas~\cite{KolafaLabikMalijevsky2002,LlanoRestrepoChapman1994,Poll1988}. (iv) For molecular liquids, the bridge function of a dipolar fluid~\cite{PuibassetBelloni2012}, and then the angle-dependent direct correlation, cavity and bridge functions of SPC/E water~\cite{Belloni2017}, have been extracted from simulations. This extraction is delicate. A simulation gives $g(r)$ only at distances shorter than half the box and for a fixed number of molecules, and it does not sample the short distances at which two molecules overlap. So $g(r)$ is completed at long range with the HNC closure, assumed to hold there, and it is corrected for the finite size of the system~\cite{Belloni2017,BelloniPuibasset2017,Belloni2018}. Inside the core, the cavity function is measured in a separate simulation, in which a finite potential replaces the true one between one pair of molecules~\cite{Belloni2017}. The same method was used to extract the direct correlation functions of supercritical $\mathrm{CO}_{2}$~\cite{Mohamed2025}. The results of (iii) and (iv) are numerical too, and they carry noise. We know of no fluid in three dimensions for which $b(r)$ is known in analytical form beyond the lowest order. Such a reference would let anyone expand a proposed bridge function in powers of the density and compare it with the analytical result, coefficient by coefficient, without simulation and without noise.

\lead{Machine-learned bridge functions.} Machine learning is now used to obtain bridge functions and density functionals directly from simulation data~\cite{GoodallLee2021,Sammuller2023,Sammuller2024,SammullerSchmidt2026,Panholzer2025}. This field is growing fast. A learned model is only as good as the data it is trained on and tested against. This is one more reason to seek analytical reference results, which have no noise.

\lead{The Gaussian-model fluid makes this possible.} Montroll, Berlin and Hart, and then Uhlenbeck and Ford, studied a fluid whose Mayer function, $f(r) = \exp [-\beta u(r)] - 1$ with $\beta = 1/(k_B T)$, is a Gaussian~\cite{Montroll1952,UhlenbeckFord1962}. The density expansions of a fluid are sums of integrals of products of Mayer functions, called cluster integrals. For this fluid every cluster integral can be done in closed form (Fig.~\ref{fig:3}). In 1964, Helfand and Kornegay examined the density expansions of $g(r)$ and $c(r)$ up to order $\rho ^{5}$, and listed every diagram up to order $\rho ^{4}$~\cite{HelfandKornegay1964}. In 1969, Carley printed their coefficients of $g(r)$ up to order $\rho ^{5}$ at 20 distances, and summed the series with Padé approximants in the density~\cite{Carley1969}. The same year, Watts and Henderson studied its equation of state with Padé approximants of the virial series~\cite{WattsHenderson1969}. In 1972, for a mixture of two species in which only unlike particles interact, Helfand and Wasserman reached order $\rho ^{9}$~\cite{HelfandWasserman1972}. The virial coefficients of the pure fluid are known up to $B_{13}$~\cite{BaramRowlinson1991,Zhang2015,PaulaLeite2016}, and those of HNC and PY up to $B_{5}$~\cite{Chung1976}. Van Leeuwen extended the model with an attractive term~\cite{vanLeeuwen2023}. The model is also used in practice: it serves as a reference system for free-energy calculations of fluids, in three dimensions~\cite{PaulaLeite2016} and in two dimensions~\cite{Cajahuaringa2026}. To our knowledge, the bridge function itself has not been isolated beyond its first term.

\lead{Analytical and numerical results.} In this paper, we call a result analytical when it is a closed formula: here, a finite sum of Gaussians whose parameters are integers or rational numbers, valid at any distance and in any dimension. We call it numerical when it is a number computed from such a formula, with every diagram included and no statistical error: its only error is that of the arithmetic, and we state how many digits are correct. The coefficients of orders $\rho$ to $\rho ^{7}$ are analytical. Those of orders $\rho ^{8}$ to $\rho ^{10}$ are numerical, in three dimensions: they are the same finite sums, but with too many terms to store, so we give their values at 101 distances. At least 19 digits are correct at orders $\rho ^{8}$ and $\rho ^{9}$. At order $\rho ^{10}$, which needed another engine, at least 10 digits are correct (Sec.~\ref{sec:IV}). The code that computes them is provided with the data files. It handles orders up to $\rho ^{10}$; Sec.~\ref{sec:IX} says what order $\rho ^{11}$ would take. We keep the word exact for two things: a relation that holds without approximation, such as the OZ equation, and the series of the fluid itself, called the exact series, as opposed to the series of an approximate closure. In this paper, a series is a density expansion, unless stated otherwise.

\lead{What this paper does.}

\begin{enumerate}
\item It computes the density expansions of $y(r)$, $c(r)$, $t(r)$ and $b(r)$ up to order $\rho ^{10}$: analytical, in any dimension, up to order $\rho ^{7}$, and numerical, in three dimensions, at orders $\rho ^{8}$ to $\rho ^{10}$ (Secs.~\ref{sec:III} to \ref{sec:V}).
\item It reports the lowest orders in closed form, all orders as data files, and a compact fitted formula for quick tests (Secs.~\ref{sec:V} and \ref{sec:VIII}).
\item It derives the density expansions of HNC and PY to the same order, in analytical form, and shows where and by how much they fail (Sec.~\ref{sec:VI}).
\item It proves an analytical identity for the first bridge coefficient, valid in any dimension, and it proves that the bridge function is not a function of $t(r)$ alone (Secs.~\ref{sec:V} and \ref{sec:VI}).
\item It collects the analytical limits and sum rules already known, uses them as checks of the tables (Sec.~\ref{sec:VII}), and adds new ones (Sec.~\ref{sec:new}).
\item It measures how much of the bridge function the first terms of its skeleton expansion carry (Sec.~\ref{sec:skel}).
\item It locates the radius of convergence of the series (Sec.~\ref{sec:IX}).
\end{enumerate}

We define every function from scratch in Sec.~\ref{sec:II}, so that the paper can be read without prior knowledge of diagram expansions. A full account of this theory is given in Ref.~\cite{HansenMcDonald2013} and in the original articles~\cite{vanLeeuwen1959,MoritaHiroike1960}.

\begin{figure*}
\includegraphics[width=0.98\textwidth]{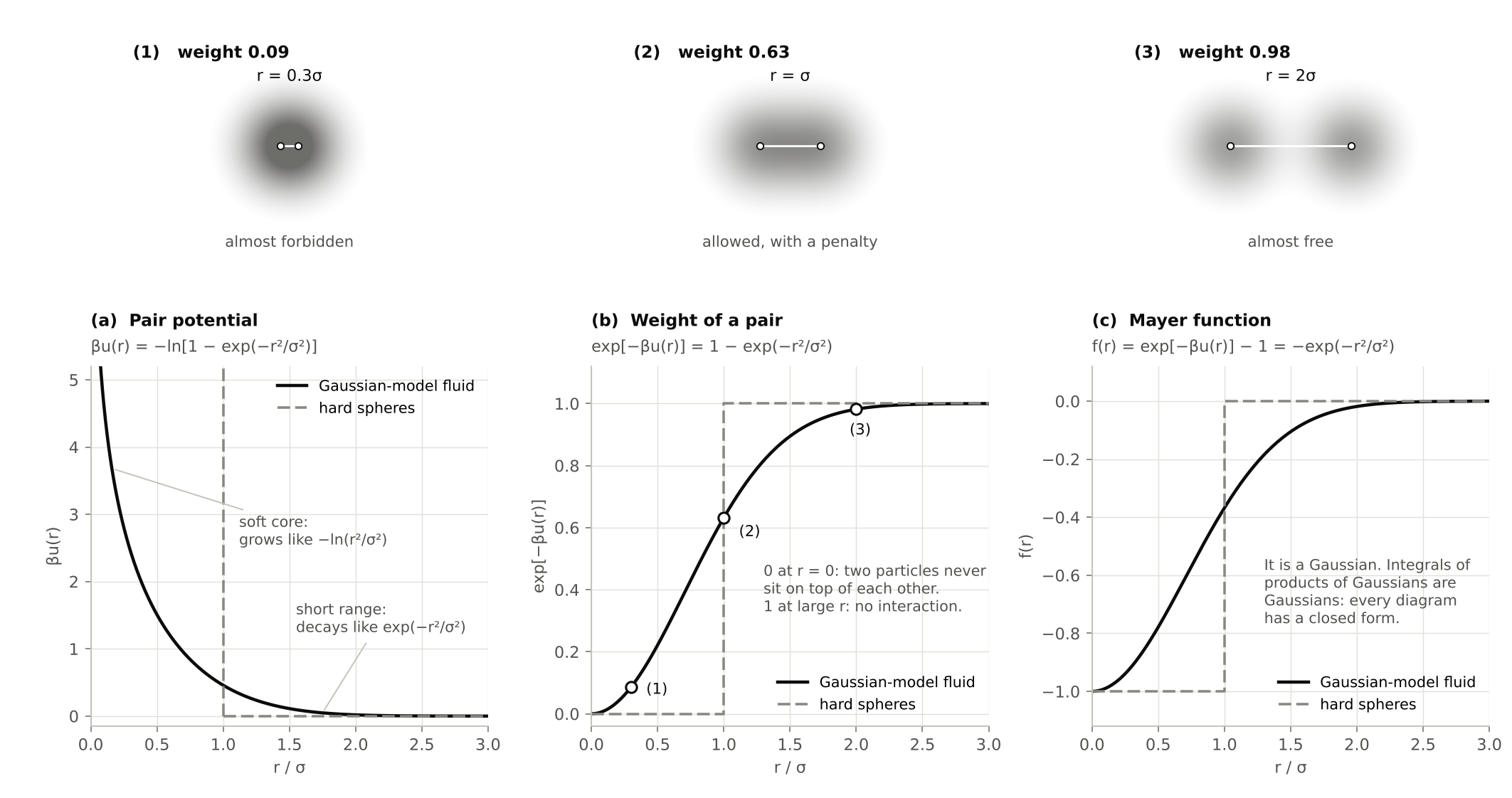}
\caption{The Gaussian-model fluid of Uhlenbeck and Ford. The top row shows three pairs of particles, at distance $r = 0.3\sigma$, $\sigma$ and $2\sigma$. Each pair has a statistical weight $\exp [-\beta u(r)]$, between 0 (forbidden) and 1 (free). The particles are soft: they can overlap, but an overlap is penalized, and two particles never sit at the same point. The bottom row shows three functions. (a) The pair potential is $\beta u(r) = -\ln [1 - \exp (-r^{2}/\sigma ^{2})]$. It is purely repulsive. It grows slowly, like a logarithm, when $r$ goes to 0, and it vanishes beyond about $2\sigma$. (b) The weight of a pair is $\exp [-\beta u(r)] = 1 - \exp (-r^{2}/\sigma ^{2})$. The points (1), (2) and (3) are the three pairs of the top row. (c) The Mayer function is $f(r) = \exp [-\beta u(r)] - 1 = -\exp (-r^{2}/\sigma ^{2})$. It is a Gaussian, and this is why every cluster integral has a closed form. The dashed grey lines are for hard spheres of diameter $\sigma$, for which the same three functions are steps. Like hard spheres, the model is defined by its Mayer function, so the temperature plays no role. It has one length, $\sigma$, and one parameter, the reduced density $\rho \sigma ^{3}$.}\label{fig:2}
\end{figure*}

\section{Definitions}\label{sec:II}

We consider a homogeneous (bulk) fluid: $N$ identical particles in a volume $V$, at temperature $T$, with $\beta = 1/(k_B T)$, where $k_B$ is the Boltzmann constant. Its density $\rho = N/V$ is uniform: it is a number, not a function of the position. The particles interact through a pair potential $u(r)$. Space has dimension $d$. We take $d = 3$ unless stated otherwise.

\lead{Pair distribution function $g(r)$.} The quantity $\rho g(r)$ is the average density of particles at distance $r$ from a given particle. In an ideal gas, $g(r) = 1$. The total correlation function is $h(r) = g(r) - 1$.

\lead{Mayer function $f(r)$.} It is defined from the pair potential:

\begin{equation}
f(r) = e^{-\beta u(r)} - 1
\end{equation}

It is $-1$ where the potential is infinite and 0 where it vanishes.

\lead{Direct correlation function $c(r)$.} For a homogeneous fluid, it is defined by the OZ equation:

\begin{equation}
h(r) = c(r) + \rho \int c(|\mathbf{r}-\mathbf{r}'|)\, h(r')\, d\mathbf{r}'
\end{equation}

The OZ equation is a definition, not an approximation. It splits the correlation between two particles into two parts: a direct one, $c(r)$, and one that is relayed by a third particle, itself correlated with the second. In DFT, $c(r)$ is the second functional derivative of the excess free energy, up to a factor $-\beta$.

\lead{Indirect correlation function $t(r)$.} It is the integral term of the OZ equation: $t(r) = h(r) - c(r)$. It is the part of the correlation that is relayed by the other particles. It is often written $\gamma (r)$.

\lead{Cavity function $y(r)$.} The factor $\exp [-\beta u(r)]$ is the statistical weight of an isolated pair at distance $r$. The cavity function is $g(r)$ divided by this factor:

\begin{equation}
y(r) = g(r)\, e^{\beta u(r)} = \frac{g(r)}{1 + f(r)}
\end{equation}

It is what the rest of the fluid does to the pair. It stays finite where the potential diverges.

\lead{Bridge function $b(r)$.} It is defined by

\begin{equation}
\begin{gathered}
\ln y(r) = t(r) + b(r) \\
\Longleftrightarrow\quad g(r) = \exp\left[-\beta u(r) + t(r) + b(r)\right]
\end{gathered}
\end{equation}

This relation is exact: it is the definition of $b(r)$. In physical terms, $-k_B T \ln y(r)$ is the effective potential that the rest of the fluid creates between the two particles. The term $t(r)$ is the part relayed by chains of correlations, and $b(r)$ is the rest. With the OZ equation, this definition gives two equations for three unknown functions, $h$, $c$ and $b$. The sign convention for $b(r)$ varies between authors.

\lead{Closures.} A closure is a third relation, which makes the system solvable. HNC sets $b(r) = 0$. PY sets $y(r) = 1 + t(r)$, which is the same as $b(r) = \ln [1 + t(r)] - t(r)$.

\lead{Diagrams.} Each function above is a sum of diagrams. A diagram has two roots, held at distance $r$, and $m$ field points, integrated over all space. Points are joined by bonds, and each bond carries a Mayer function $f$. A diagram with $m$ field points contributes at order $\rho ^{m}$ (Fig.~\ref{fig:3}). The diagrams of $y(r)$ have no bond between the two roots. They fall into three classes (Fig.~\ref{fig:4}), each with a simple test:

\begin{itemize}
\item In a nodal diagram, all paths between the roots go through one same field point, called a node: removing this point disconnects the roots. The sum of the nodal diagrams is $t(r)$.
\item In a parallel diagram, the roots are joined by two or more pieces that share only the roots: removing both roots disconnects the field points. Such a diagram is a product of simpler diagrams.
\item A bridge diagram is neither nodal nor parallel. The data files call it an elementary diagram. The sum of the bridge diagrams is $b(r)$.
\end{itemize}

In short, $t(r)$ is the sum of the nodal diagrams, and $b(r)$ is the sum of the bridge diagrams. The parallel diagrams are in neither sum: each one is a product of nodal and bridge diagrams, and they appear when the exponential in $y(r) = \exp [t(r) + b(r)]$ is expanded~\cite{vanLeeuwen1959,MoritaHiroike1960,HansenMcDonald2013}. So $\ln y(r) = t(r) + b(r)$ contains the nodal and the bridge diagrams, and $y(r) - 1$ contains all three classes. Figure~\ref{fig:4} (middle) shows the simplest case: the parallel diagram of order $\rho ^{2}$ is the product $t_{1}(r)^{2}/2$, the second term of the exponential. Figure~\ref{fig:4} also gives two integers for each diagram, $\tau$ and $D$, which count its spanning trees and forests. Section~\ref{sec:III} defines them and shows how they fix the value of the diagram.

\lead{Density expansions.} We write each function as a power series in the density:

\begin{equation}\label{eq:X}
X(r) = \sum_{m \ge 0} X_m(r)\, \rho^m, \qquad X = y,\ c,\ t,\ b
\end{equation}

Here $X_{m}(r)$ is the coefficient of order $\rho ^{m}$ of the function $X$. The first terms are $y_{0} = 1$, $c_{0} = f$ and $t_{0} = 0$. A bridge diagram needs at least two field points (Fig.~\ref{fig:4}), so $b_{0} = b_{1} = 0$. The bridge function starts at order $\rho ^{2}$: $b_{2}(r)$ is its first nonzero coefficient. We call it the first bridge coefficient. We use $\sigma$ as the unit of length and $\rho \sigma ^{d}$ as the reduced density.

\section{The Gaussian-model fluid: one diagram is one Gaussian}\label{sec:III}

\lead{The model.} The fluid is defined by its Mayer function (Fig.~\ref{fig:2}):

\begin{equation}
\begin{gathered}
f(r) = -\exp\left(-r^2/\sigma^2\right) \\
\Longleftrightarrow\quad \beta u(r) = -\ln\left[1 - \exp\left(-r^2/\sigma^2\right)\right]
\end{gathered}
\end{equation}

The potential is purely repulsive. It diverges like $-\ln (r^{2}/\sigma ^{2})$ at short distance, so $g(0) = 0$. It decays like $\exp (-r^{2}/\sigma ^{2})$ at long distance. The temperature does not appear: the only parameter is the reduced density $\rho \sigma ^{d}$. The second virial coefficient is $B_{2} = \pi ^{d/2} \sigma ^{d} / 2$. In three dimensions this is the second virial coefficient of hard spheres of diameter $1.10\sigma$: at low density, a particle of the model takes the room of a hard sphere slightly larger than $\sigma$.

\lead{One diagram, one Gaussian.} Take a diagram with $m$ field points and $L$ bonds. Its value is the integral, over the field points, of a product of $L$ Gaussians. This integral can be done analytically, and the result is a Gaussian in $r$. With $\sigma = 1$, it reads

\begin{equation}\label{eq:diag}
(-1)^{L} \left(\frac{\pi^{m}}{D}\right)^{d/2} \exp\left(-\frac{\tau}{D}\, r^2\right)
\end{equation}

\lead{The two integers $\tau$ and $D$.} The Gaussian of a diagram is fixed by two integers. A spanning tree of a diagram is a set of its bonds that joins all its points and closes no loop. The first integer, $\tau$, is the number of spanning trees of the diagram. A spanning forest made of two trees is a set of bonds, again without a loop, that splits the points into two connected groups. The second integer, $D$, is the number of such forests with one root in each group. For the chain of Fig.~\ref{fig:4} (left), $\tau = 1$ (the two bonds together) and $D = 2$ (either bond alone). They arise as follows. The integrand is the exponential of a quadratic form in the positions of the points. Its matrix is the Laplacian matrix of the diagram: the number of bonds of each point on the diagonal, and $-1$ for each bond off the diagonal. The Gaussian integral over the field points gives a determinant, $D$, in the prefactor. It leaves a Gaussian in $r$, whose exponent $\tau /D$ is the coupling that remains between the two roots. The matrix-tree theorem turns both determinants into counts of trees~\cite{Kirchhoff1847,UhlenbeckFord1962}.

\lead{A worked example: the chain.} The only diagram of $t_{1}$ is a chain: root 1, field point 3, root 2 (Fig.~\ref{fig:4}, left). Its value is the integral, over $\mathbf{r}_{3}$, of $f(r_{13})\, f(r_{32})$, that is, of $\exp (-|\mathbf{r}_{1} - \mathbf{r}_{3}|^{2} - |\mathbf{r}_{3} - \mathbf{r}_{2}|^{2})$. Completing the square, the exponent is $-r^{2}/2 - 2|\mathbf{r}_{3} - \mathbf{r}_{c}|^{2}$, where $\mathbf{r}_{c}$ is the midpoint of the two roots. The integral over $\mathbf{r}_{3}$ gives $(\pi /2)^{d/2}$. So $t_{1}(r) = (\pi /2)^{d/2} \exp (-r^{2}/2)$. This is Eq.~(\ref{eq:diag}) with $m = 1$, $L = 2$, $\tau = 1$ and $D = 2$.

\lead{A second example: the first bridge diagram.} The only diagram of $b_{2}$ has two field points, each bonded to both roots and to each other (Fig.~\ref{fig:4}, right). It has five bonds, $\tau = 8$, $D = 8$ and a symmetry factor 1/2. The two examples give

\begin{equation}\label{eq:t1b2}
\begin{gathered}
t_1(r) = \left(\frac{\pi}{2}\right)^{d/2} e^{-r^2/2}, \\
b_2(r) = -\frac{1}{2}\left(\frac{\pi^2}{8}\right)^{d/2} e^{-r^2}
\end{gathered}
\end{equation}

The coefficient $t_{1}(r)$ is positive and the coefficient $b_{2}(r)$ is negative. Our interpretation is the following. A third particle, repelled by both roots, has more room when the roots are close and the two zones from which they repel it overlap: this favours close pairs, as in the depletion effect. Two such particles also repel each other, which weakens this effect and gives $b_{2}$ its sign.

\lead{An electrical picture.} The same two integers appear in electrical networks. Build the diagram out of wires: each bond is a resistor of 1 ohm, and the two roots are the terminals. By Kirchhoff's rules~\cite{Kirchhoff1847}, the resistance measured between the terminals is $D/\tau$. So the exponent $\tau /D$ is a conductance. Many short paths between the roots mean a high conductance and a narrow Gaussian: the diagram holds the roots close. Few, long paths mean a wide Gaussian. For the chain, two resistors in series give a resistance of 2, and the Gaussian is $\exp (-r^{2}/2)$. Figure~\ref{fig:4} shows three examples.

\lead{Consequence.} The dimension $d$ enters only through the power $d/2$. So one table describes all dimensions. Every coefficient $X_{m}(r)$ of Eq.~(\ref{eq:X}) is a finite sum of Gaussians:

\begin{equation}\label{eq:sum}
X_m(r) = \sum_i q_i \left(\frac{\pi^{m}}{D_i}\right)^{d/2} \exp\left(-\alpha_i r^2\right)
\end{equation}

Here $q_{i}$ and $\alpha _{i} = \tau _{i}/D_{i}$ are rational numbers and $D_{i}$ is an integer. The weight $q_{i}$ collects the signs and the symmetry factors of all diagrams that share the same Gaussian.

\begin{table*}
\caption{Size of the calculation. The last three columns give the number of Gaussians in the coefficient $y_{m}(r)$ of the exact series and of the two closures of Sec.~\ref{sec:VI}. At order $\rho ^{10}$ the biconnected graphs with twelve points were not listed: their number is the known one~\cite{OEISA002218}, and the calculation used the 11\,716\,571 connected graphs with ten points instead (Sec.~\ref{sec:IV}).}\label{tab:1}
\begin{ruledtabular}
\begin{tabular}{lcccccc}
 & & & Gaussians in $b$ & \multicolumn{3}{c}{Gaussians in $y$} \\
Points $n$ & Order & Biconnected graphs & Exact series & Exact series & HNC & PY \\
\colrule
4 & $\rho ^{2}$ & 3 & 1 & 4 & 3 & 2 \\
5 & $\rho ^{3}$ & 10 & 9 & 22 & 10 & 5 \\
6 & $\rho ^{4}$ & 56 & 118 & 190 & 35 & 12 \\
7 & $\rho ^{5}$ & 468 & 1\,990 & 2\,604 & 133 & 33 \\
8 & $\rho ^{6}$ & 7\,123 & 52\,576 & 60\,475 & 535 & 90 \\
9 & $\rho ^{7}$ & 194\,066 & 2\,259\,200 & 2\,431\,808 & 2\,220 & 260 \\
10 & $\rho ^{8}$ & 9\,743\,542 & not stored & not stored & 9\,455 & 760 \\
11 & $\rho ^{9}$ & 900\,969\,091 & not stored & not stored & 41\,227 & 2\,285 \\
12 & $\rho ^{10}$ & 153\,620\,333\,545 & not stored & not stored & 182\,844 & 6\,963 \\
\end{tabular}
\end{ruledtabular}
\end{table*}

\lead{Bonds of unequal widths.} This paragraph extends the rule to bonds of different widths. We need it in Sec.~\ref{sec:skel}, where each bond is the full correlation function $h(r)$, written as a sum of Gaussians, instead of the Mayer function. The rule ``one diagram, one Gaussian'' of Eq.~(\ref{eq:diag}) does not need equal bonds. Give each bond its own Gaussian, $\exp (-\kappa _{i}x^{2})$, where $x$ is the length of the bond. Take the first bridge diagram, with roots 1 and 2 and field points 3 and 4. Its five bonds carry $\kappa _{1}$ (between points 1 and 3), $\kappa _{2}$ (3 and 2), $\kappa _{3}$ (1 and 4), $\kappa _{4}$ (4 and 2) and $\kappa _{5}$ (3 and 4). The integral over the two field points is

\begin{equation}\label{eq:W}
\begin{gathered}
W(r) = \left(\frac{\pi^2}{\Delta}\right)^{d/2} e^{-G r^2}, \\
\Delta = (\kappa_1 + \kappa_2 + \kappa_5)(\kappa_3 + \kappa_4 + \kappa_5) - \kappa_5^2
\end{gathered}
\end{equation}

\begin{equation}\label{eq:G}
\begin{aligned}
G = \frac{1}{\Delta} \big[ & \kappa_1 \kappa_2 (\kappa_3 + \kappa_4) + \kappa_3 \kappa_4 (\kappa_1 + \kappa_2) \\
& + \kappa_5 (\kappa_1 + \kappa_3)(\kappa_2 + \kappa_4) \big]
\end{aligned}
\end{equation}

This is the Wheatstone bridge of electrical circuits: $G$ is its conductance when the bonds have conductances $\kappa _{i}$. For equal bonds, $\Delta = 8$ and $G = 1$: these are $D$ and $\tau /D$ of the first bridge diagram, and $W(r)$ gives back $b_{2}(r)$ once its sign and its symmetry factor are included. We checked the formula in rational arithmetic and by direct numerical integration. The same rule holds for any diagram: $\Delta$ is the determinant of the weighted Laplacian matrix, and $G$ is the weighted conductance between the roots~\cite{Kirchhoff1847,Labelle2007,vanLeeuwen2023}.

\lead{Use for other fluids.} Take any function written as a sum of Gaussians. Its first bridge diagram is then a finite sum of closed forms. This applies to the Gaussian-model fluid at every order (Sec.~\ref{sec:skel}). It also applies to any fluid whose correlation function is fitted by Gaussians, in the way Gaussian basis sets are used in quantum chemistry. For example, the Mayer function of the Gaussian core model~\cite{Stillinger1976}, $f(r) = \exp [-\varepsilon \exp (-r^{2})] - 1$ with $\varepsilon$ the potential at the origin in units of $k_B T$, is the sum over $j \ge 1$ of $(-\varepsilon)^{j} \exp (-j r^{2})/j!$.

\section{Method}\label{sec:IV}

This section describes how the calculation is done on a computer. A reader interested only in the results can go to Sec.~\ref{sec:V}.

\lead{From diagrams to graphs.} Up to order $\rho ^{9}$ we follow the route of Helfand and Wasserman~\cite{HelfandWasserman1972}. Order $\rho ^{10}$ follows another route, described at the end of this section. Take a diagram of order $\rho ^{m}$ and add a bond between its roots. The result is a biconnected graph with $n = m + 2$ points: a graph that stays connected when any one point is removed. So we list all biconnected graphs with $n$ points, without labels (Table~\ref{tab:1}). For each graph, each pair of points is taken in turn as the roots. A pair joined by a bond gives one diagram of $y(r)$, once that bond is removed. The number of symmetries of the graph gives the weight of each diagram. Appendix~\ref{app:A} gives the steps of the enumeration.

\lead{Classification.} Each diagram is sorted into its class by the two connectivity tests of Sec.~\ref{sec:II}.

\lead{Exact integers.} The two integers $\tau$ and $D$ of a diagram are determinants (Sec.~\ref{sec:III}). A rounding error on either would give a wrong Gaussian. So we compute them in integer arithmetic, with an elimination that keeps every intermediate number an integer~\cite{Bareiss1968}. No floating-point number enters before the final evaluation. Up to order $\rho ^{7}$ we store the complete tables of Gaussians: these orders are analytical.

\lead{Sums in extended precision.} At orders $\rho ^{8}$ and $\rho ^{9}$ the tables are too large to store. We keep the list of graphs instead, and we accumulate the values of each function at 101 distances from 0 to $5\sigma$. These sums cancel strongly: at order $\rho ^{9}$ the terms add up to as much as $2 \times 10^{9}$ times the result. Ordinary double precision, with 16 digits, would leave about 6. We therefore use double-double arithmetic, a software format in which each number is a pair of double-precision numbers and carries 31 digits~\cite{Dekker1971,Hida2001}. At least 19 digits remain on every value: these two orders are numerical.

\lead{Fingerprints.} Our checks rest on identities between tables of Gaussians. For example, the table of the nodal diagrams, built graph by graph, must be the table that the OZ equation builds from the lower orders. Up to order $\rho ^{7}$ the two tables are stored and compared line by line. At orders $\rho ^{8}$ and $\rho ^{9}$ they are not stored. We then compare a short summary of each table, its fingerprint, as one compares two files by their checksums. Each Gaussian gets a fixed pseudo-random number, its code. The fingerprint of a table is the sum, over its Gaussians, of weight times code. It is computed while the graphs are generated, and kept as three integers, modulo three 31-bit primes. Two equal tables have the same fingerprint. Two different tables have the same fingerprint with a probability of about $10^{-27}$.

\lead{A second engine for order $\rho ^{9}$.} The first engine builds the list of all graphs with $n$ points and removes the duplicates by comparing them. For order $\rho ^{9}$ we wrote a second engine, which needs no list. It uses canonical augmentation~\cite{McKay1998}: a rule accepts each graph with $n$ points from one single graph with $n - 1$ points, its parent, so no duplicate can appear. Each parent is then treated alone. So the work splits into independent blocks, which run in parallel and can be stopped and restarted. Up to order $\rho ^{8}$ the second engine gives the same counts and the same fingerprints as the first one. At orders $\rho ^{3}$ to $\rho ^{7}$ its values agree with the stored tables to better than $10^{-29}$.

\lead{A third engine for order $\rho ^{10}$.} With the two engines above, order $\rho ^{10}$ needs the 153\,620\,333\,545 biconnected graphs with twelve points. We wrote a third engine, which avoids them. It rests on a decomposition that Helfand and Kornegay used to generate their diagrams~\cite{HelfandKornegay1964}. Take a nodal or bridge diagram with $m$ field points, that is, a diagram of $\ln y(r) = t(r) + b(r)$, and remove its two roots. What remains is a connected graph on the $m$ field points, the field graph. Conversely, each of these diagrams is a connected field graph to which the two roots are attached in one of the possible ways. So the engine lists the connected graphs with $m$ points: 11\,716\,571 graphs for $m = 10$. For one field graph, let $s_{1}$ and $s_{2}$ be the vectors of zeros and ones that mark the field points bonded to root 1 and to root 2, and let $M$ be the Laplacian matrix of the field graph, with $s_{1} + s_{2}$ added on its diagonal. The two integers of the diagram are then

\begin{equation}\label{eq:root}
D = \det M, \qquad \tau = s_1^{\mathsf{T}}\, \mathrm{adj}(M)\, s_2
\end{equation}

Here $\mathrm{adj}(M)$ is the adjugate matrix of $M$. Helfand and Kornegay computed two determinants for each diagram. Here $\det M$ and $\mathrm{adj}(M)$ are polynomials of degree one in each diagonal entry of $M$. So their values for all the attachments of the roots follow, by additions, from the $2^{m}$ matrices in which each field point is bonded to one root or to none. The engine thus treats all the diagrams of one field graph together. At order $\rho ^{10}$ it goes through $1.2 \times 10^{13}$ attachments of the roots. It gives $t_{10}$ and $b_{10}$. The cavity function follows from $y = \exp (t + b)$, with the lower orders, and $c_{10}$ from $c_{m} = [1 + f]\, y_{m} - t_{m}$. Order $\rho ^{10}$ took 17 core-hours: about one hour on a laptop with 16 cores. At order $\rho ^{9}$ this engine needs 8 core-minutes, against 11.4 core-hours for the second one.

\lead{Accuracy of order $\rho ^{10}$.} The integers $\tau$ and $D$ are again exact, but they are obtained in another way: each update is a floating-point operation whose result, an integer below $2^{53}$, is recovered by rounding. The fingerprints check this (Appendix~\ref{app:B}). The sums are again done in double-double arithmetic, with one more step: the exponents $\tau /D$ are sorted into bins of width 1/2048, and each Gaussian is expanded around the centre of its bin, up to the seventh power of the distance to this centre. What this expansion leaves out is below $10^{-22}$ of each Gaussian. At orders $\rho ^{8}$ and $\rho ^{9}$ the third engine agrees with the second one to 16 digits, at the 101 distances. At order $\rho ^{10}$ and $r = 0$ the terms add up to $1.3 \times 10^{9}$ times the result, and no other engine gives the values. The data files print 15 digits. From the agreement at orders $\rho ^{8}$ and $\rho ^{9}$ we expect 13 of them to be correct, and independent checks confirm 10 (Appendix~\ref{app:B}). We therefore state 10 digits.

\lead{Validation.} Appendix~\ref{app:B} gives the details. The main checks are the following.

\begin{itemize}
\item The number of graphs matches the known sequence at every $n$. The number of labelled diagrams of each class matches independent counts from generating functions.
\item Foster's identity (the resistances of all bonds add up to $n - 1$) holds in integers on every graph, including each of the 900\,969\,091 graphs with eleven points.
\item The OZ equation reproduces the sum of the nodal diagrams, and the exponential relation reproduces the sum of the parallel diagrams, at every order up to $\rho ^{9}$.
\item Independent recalculations agree: a second code that works with fractions, without rounding, at low orders, a recalculation of the 438 million determinants at ten points with another library, a direct sum over labelled diagrams, and a numerical integration in one dimension. The second engine, used at order $\rho ^{9}$, gives the same counts, the same fingerprints and the same list of 9\,743\,542 graphs as the first one at ten points. It gives the same result, bit for bit, on two different processors, for any number of cores, and after a stop and a restart.
\item The virial coefficients match the published values up to $B_{11}$: to 10 digits in dimensions 1 to 10~\cite{Zhang2015,Zhang2016}, and to 20 digits in dimension 3~\cite{PaulaLeite2016}. Appendix~\ref{app:C} lists the published values that differ from ours. At order $\rho ^{9}$ the virial route from $y_{9}(r)$ gives back $B_{11}$ to $2 \times 10^{-8}$, which is the size of the tail cut at $r = 5\sigma$.
\item At order $\rho ^{10}$ the third engine is checked in four ways. The numbers of labelled nodal and bridge diagrams match the generating functions. On 448 field graphs with ten points, an independent program, which computes $\tau$ and $D$ of each diagram in integer arithmetic, gives the same fingerprints. A separate sum at $r = 0$ agrees to 10 digits. The virial route from $y_{10}(r)$ gives back the $B_{12}$ of Paula Leite et al.~\cite{PaulaLeite2016} to $5 \times 10^{-9}$, again the size of the tail cut at $r = 5\sigma$.
\end{itemize}

\section{Analytical and numerical coefficients}\label{sec:V}

\begin{figure*}
\includegraphics[width=0.98\textwidth]{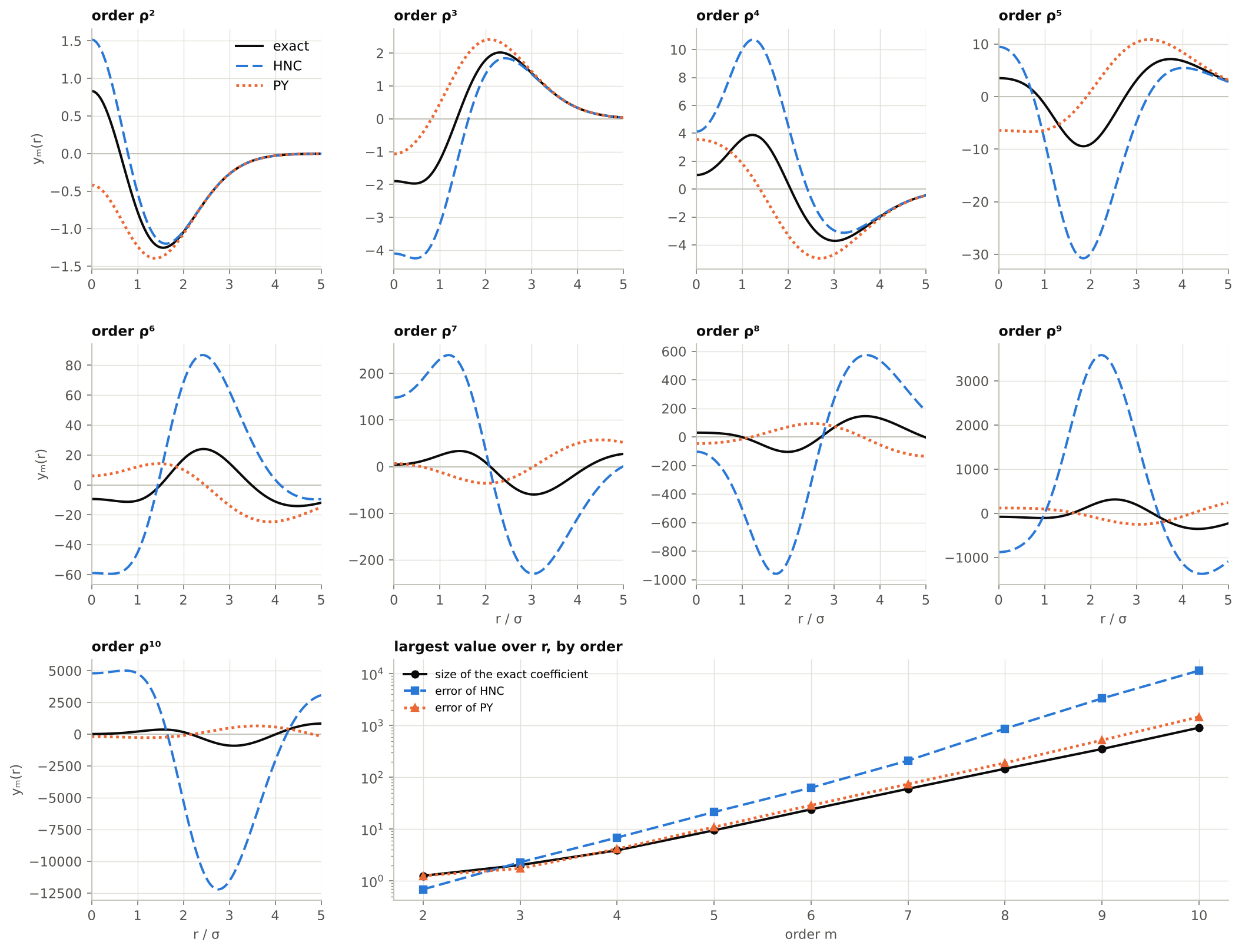}
\caption{The coefficients $y_{m}(r)$ of the cavity function, from order $\rho ^{2}$ to order $\rho ^{10}$, for $d = 3$. The black lines show the exact series, analytical up to order $\rho ^{7}$ and numerical at orders $\rho ^{8}$ to $\rho ^{10}$. The blue dashed lines show HNC, and the orange dotted lines show PY. The three series agree at orders $\rho ^{0}$ and $\rho ^{1}$, which are not shown. The vertical scale changes from panel to panel. The last panel gives, for each order $m$, the largest value of $|y_{m}(r)|$ for $r \le 5\sigma$ (black circles), and the largest error of HNC (blue squares) and of PY (orange triangles), on a logarithmic scale. At order $\rho ^{10}$ the error of HNC is more than twelve times the size of the coefficient itself.}\label{fig:5}
\end{figure*}

\begin{figure*}
\includegraphics[width=0.98\textwidth]{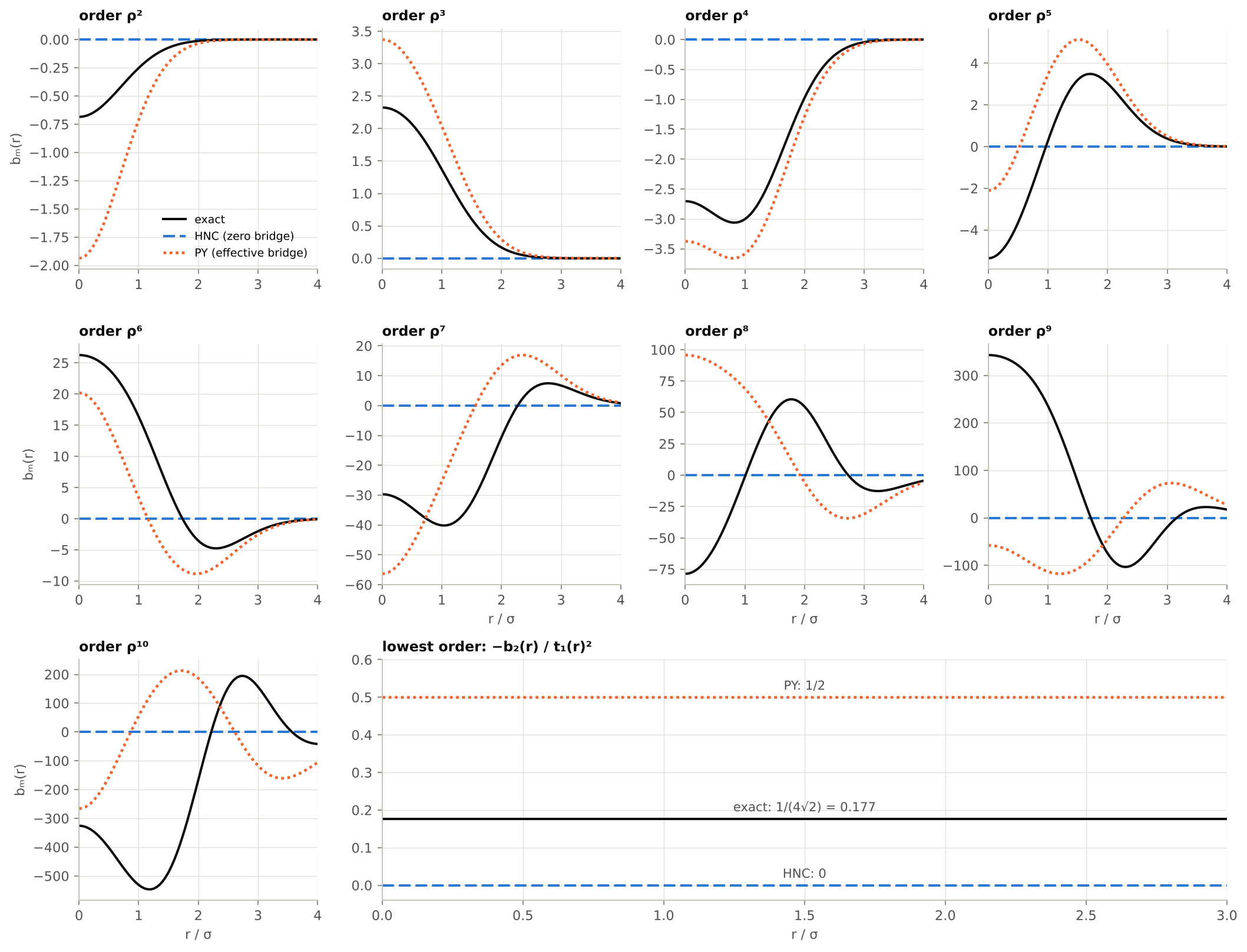}
\caption{The coefficients $b_{m}(r)$ of the bridge function, from order $\rho ^{2}$ to order $\rho ^{10}$, for $d = 3$. The black lines show the exact series, as in Fig.~\ref{fig:5}. The blue dashed lines show HNC, for which the bridge function is zero. The orange dotted lines show PY. For PY we plot the effective bridge function that the closure implies, $\ln y(r) - t(r)$, computed with the PY series. The vertical scale changes from panel to panel. The last panel shows the ratio $-b_{2}(r)/t_{1}(r)^{2}$. It does not depend on $r$. The exact series gives $1/(4\sqrt{2}) \approx 0.177$, by the identity of Eq.~(\ref{eq:id}). PY gives 1/2, almost three times too large. HNC gives 0.}\label{fig:6}
\end{figure*}

\begin{figure*}
\includegraphics[width=0.98\textwidth]{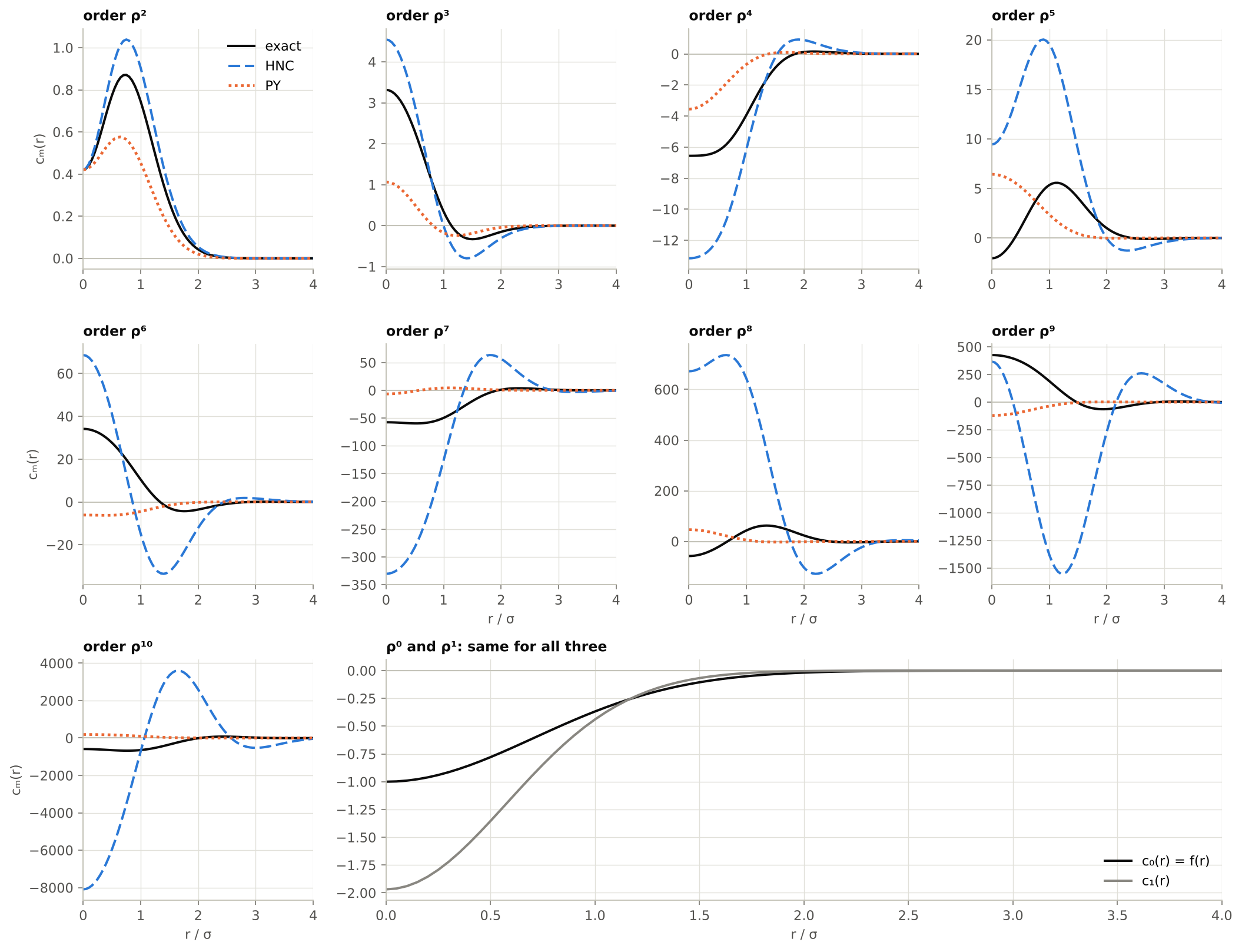}
\caption{The coefficients $c_{m}(r)$ of the direct correlation function, from order $\rho ^{2}$ to order $\rho ^{10}$, for $d = 3$. The lines are the same as in Fig.~\ref{fig:5}. For each of the three series, $c_{m}(r) = [1 + f(r)]\, y_{m}(r) - t_{m}(r)$. At $r = 0$ this gives $c_{m}(0) = -t_{m}(0)$, since $f(0) = -1$. The $c_{m}(r)$ of the exact series have a shorter range than $y_{m}(r)$: beyond $3\sigma$ they stay below 6\,\% of their largest value, at every order shown. The last panel shows the orders $\rho ^{0}$ and $\rho ^{1}$, $c_{0}(r) = f(r)$ and $c_{1}(r) = f(r) t_{1}(r)$. They are the same for the exact series, HNC and PY.}\label{fig:7}
\end{figure*}

\lead{Closed forms of the lowest orders.} The first coefficients are short enough to be written in full. They show the structure of all the others: a sum of Gaussians, each with a rational weight, a prefactor $(\pi ^{m}/D)^{d/2}$ and a rational exponent. The data files also keep the number of bonds $L$ of each Gaussian: sorting by $L$ gives the series of a wider family of models (Appendix~\ref{app:D}). With $\sigma = 1$, the first coefficients read, in any dimension $d$:

\begin{equation}\label{eq:closed}
\begin{aligned}
c_0(r) &= -e^{-r^2} \\
t_1(r) &= y_1(r) = \left(\frac{\pi}{2}\right)^{d/2} e^{-r^2/2} \\
c_1(r) &= -\left(\frac{\pi}{2}\right)^{d/2} e^{-3r^2/2} \\
t_2(r) &= 2\left(\frac{\pi^2}{5}\right)^{d/2} e^{-3r^2/5} - \left(\frac{\pi^2}{3}\right)^{d/2} e^{-r^2/3} \\
b_2(r) &= -\frac{1}{2}\left(\frac{\pi^2}{8}\right)^{d/2} e^{-r^2} \\
y_2(r) &= t_2(r) + \tfrac{1}{2}\, t_1(r)^2 + b_2(r) \\
c_m(r) &= \left[1 + f(r)\right] y_m(r) - t_m(r) \quad (m \ge 1)
\end{aligned}
\end{equation}

The last two lines give $y_{2}$ and every $c_{m}$ from the other functions. These forms show how the range builds up. The direct correlation function stays short-ranged: $c_{1}$ decays faster than the Mayer function. The indirect correlation function spreads with the order: the widest Gaussian of $t_{2}$, $\exp (-r^{2}/3)$, is the chain of two field points, which reaches further than the chain of one.

\lead{The coefficient $b_{3}$.} It is the sum of nine Gaussians, one for each bridge diagram with three field points (Table~\ref{tab:b3}):

\begin{equation}
b_3(r) = \sum_{i=1}^{9} q_i \left(\frac{\pi^{3}}{D_i}\right)^{d/2} e^{-\alpha_i r^2}
\end{equation}

\begin{table}
\caption{The nine Gaussians of $b_3(r)$: weight $q_i$, integer $D_i$ and exponent $\alpha_i$. The four lines marked with a dagger are those of the first skeleton (Sec.~\ref{sec:skel}).}\label{tab:b3}
\begin{ruledtabular}
\begin{tabular}{lcc}
$q$ & $D$ & $\alpha$ \\
\colrule
2$^{\dagger}$ & 13 & 11/13 \\
$-1$ & 24 & 7/8 \\
1/2$^{\dagger}$ & 12 & 1 \\
$-1/2^{\dagger}$ & 20 & 1 \\
$-2^{\dagger}$ & 19 & 21/19 \\
$-1$ & 21 & 8/7 \\
1 & 35 & 8/7 \\
1/2 & 30 & 3/2 \\
$-1/6$ & 50 & 3/2 \\
\end{tabular}
\end{ruledtabular}
\end{table}

\lead{Higher orders.} The coefficient $b_{4}$ is the sum of 118 Gaussians, listed in Appendix~\ref{app:E}. From order $\rho ^{5}$ on, the sums are too long to print (Table~\ref{tab:1}). They are given as data files.

\lead{An analytical identity.} The closed forms above give, in any dimension $d$,

\begin{equation}\label{eq:id}
\begin{gathered}
b_2(r) = -\frac{t_1(r)^2}{2^{\,1+d/2}}, \\
\text{so, for } d = 3:\quad b_2(r) = -\frac{t_1(r)^2}{4\sqrt{2}} \approx -0.1768\; t_1(r)^2
\end{gathered}
\end{equation}

So, at lowest order, the bridge function is proportional to $t^{2}$ at every distance. In the electrical picture, the two field points are at the same potential by symmetry, so the bond between them carries no current: it changes the prefactor of the Gaussian, not its exponent. Zhang et al. noted that, for this model, the correction to the PY closure at order $\rho ^{2}$ has the functional form of $t_{1}^{2}$, a Gaussian $\exp (-r^{2})$~\cite{Zhang2015}. Many closures assume a form of this kind. Section~\ref{sec:VI} shows that it does not survive the next order.

\begin{table}
\caption{Coefficients at $r = 0$, for $d = 3$. The unit of length is $\sigma$. Since $g(0) = 0$, $c_{m}(0) = -t_{m}(0)$ for $m \ge 1$.}\label{tab:2}
\begin{ruledtabular}
\begin{tabular}{lccc}
Order $m$ & $y_{m}(0)$ & $t_{m}(0)$ & $b_{m}(0)$ \\
\colrule
1 & +1.968701 & +1.968701 & 0 \\
2 & +0.832155 & $-0.420589$ & $-0.685148$ \\
3 & $-1.894989$ & $-3.314198$ & +2.324365 \\
4 & +1.004746 & +6.562354 & $-2.703355$ \\
5 & +3.517465 & +2.058551 & $-5.358397$ \\
6 & $-9.416416$ & $-34.118083$ & +26.252815 \\
7 & +4.182697 & +57.485431 & $-29.704503$ \\
8 & +30.336749 & +57.872306 & $-78.656108$ \\
9 & $-78.024935$ & $-425.380273$ & +342.902991 \\
10 & +19.954191 & +590.860897 & $-325.691419$ \\
\end{tabular}
\end{ruledtabular}
\end{table}

\lead{Three features of the bridge coefficients.}

\begin{itemize}
\item The signs repeat with period 3: minus, plus, minus. Section~\ref{sec:IX} links this to the singularity of the series.
\item The size grows with the order: the largest value of $|b_{m}(r)|$ goes from 0.69 at order $\rho ^{2}$ to 547 at order $\rho ^{10}$ (Fig.~\ref{fig:6}). This is a factor of about 2.3 per order, which is what a radius of convergence of $\rho \sigma ^{3} \approx 0.44$ implies (Sec.~\ref{sec:IX}). At $r = 0$ the growth is not regular: $|b_{10}(0)| = 326$ is below $|b_{9}(0)| = 343$ (Table~\ref{tab:2}).
\item The range grows with the order. The slowest Gaussian is $\exp (-r^{2})$ in $b_{2}$, $\exp (-11r^{2}/13)$ in $b_{3}$, $\exp (-2r^{2}/3)$ in $b_{4}$ and $\exp (-17r^{2}/29)$ in $b_{5}$.
\end{itemize}

\lead{Other dimensions.} The dimension enters a Gaussian only through the power $d/2$ of its prefactor [Eq.~(\ref{eq:sum})]. The weights, the integers $D$ and the exponents do not depend on $d$. So the same tables give the coefficients in any dimension. For example, $b_{2}(0) = -(\pi ^{2}/8)^{d/2}/2$, which is $-0.555$ for $d = 1$, $-0.617$ for $d = 2$ and $-0.685$ for $d = 3$.

\lead{The two routes to the pressure.} The pressure can be computed from $y(r)$, through the virial theorem: this is the virial route. It can also be computed from $c(r)$, through the compressibility: this is the compressibility route. An exact theory gives the same pressure by both routes. An approximate closure does not (Sec.~\ref{sec:VI}). For the exact series the two routes give the same virial coefficients at every order (Table~\ref{tab:4}), and they match the published values~\cite{BaramRowlinson1991,Zhang2015,PaulaLeite2016}.

\begin{table}
\caption{Reduced virial coefficients $B_{n}/B_{2}^{n-1}$, for $d = 3$. The exact column is analytical up to $B_{9}$, from the tables of Sec.~\ref{sec:V}, and numerical for $B_{10}$ and $B_{11}$. For $B_{12}$ it gives the value obtained from $y_{10}(r)$ by the virial route, which agrees with the published one~\cite{PaulaLeite2016} to all the digits shown. The HNC and PY columns are analytical. The letters v and c mark the virial route and the compressibility route.}\label{tab:4}
\begin{ruledtabular}
\begin{tabular}{lccccc}
$n$ & Exact & HNC (v) & HNC (c) & PY (v) & PY (c) \\
\colrule
3 & +0.25660 & +0.25660 & +0.25660 & +0.25660 & +0.25660 \\
4 & $-0.12546$ & $-0.10983$ & $-0.15403$ & $-0.15403$ & $-0.07322$ \\
5 & +0.01333 & $-0.04084$ & +0.05543 & +0.06827 & +0.01392 \\
6 & +0.03846 & +0.13120 & +0.01976 & $-0.01105$ & +0.00526 \\
7 & $-0.03308$ & $-0.12113$ & $-0.05877$ & $-0.01771$ & $-0.00855$ \\
8 & +0.00418 & +0.01885 & +0.05933 & +0.02448 & +0.00610 \\
9 & +0.01520 & +0.11615 & $-0.03028$ & $-0.01822$ & $-0.00259$ \\
10 & $-0.01385$ & $-0.19757$ & $-0.01135$ & +0.00743 & $-0.00001$ \\
11 & +0.00133 & +0.15696 & +0.04618 & +0.00184 & +0.00123 \\
12 & +0.00760 & +0.01189 & $-0.05890$ & $-0.00669$ & $-0.00134$ \\
\end{tabular}
\end{ruledtabular}
\end{table}

\lead{The coefficients as functions of $r$.} Figures~\ref{fig:5}, \ref{fig:6} and \ref{fig:7} show the coefficients $y_{m}(r)$, $b_{m}(r)$ and $c_{m}(r)$ at every order from $\rho ^{2}$ to $\rho ^{10}$. They also show the coefficients of HNC and PY, which are discussed in Sec.~\ref{sec:VI}. The coefficients of $y(r)$ are long-ranged. From order $\rho ^{4}$ to order $\rho ^{9}$, their largest absolute value moves outward by about $0.6\sigma$ per order, from $r = 1.2\sigma$ at order $\rho ^{4}$ to $r = 4.35\sigma$ at order $\rho ^{9}$. At order $\rho ^{10}$ this lobe reaches the edge of our grid: $y_{10} = 839$ at $r = 5\sigma$, and it still rises there. On the grid, the largest value is that of the lobe behind it, $y_{10} = -905$ at $3.1\sigma$. The bridge coefficients stay near the origin: at every order their largest absolute value is at $r \le 1.2\sigma$.

\lead{What the shape of $y_{m}(r)$ means.} Each curve of Fig.~\ref{fig:5} is a train of lobes of alternating sign, which moves outward with the order. Beyond $3.5\sigma$, $y_{m}(r)$ follows $t_{m}(r)$ to about 1\,\%. Summed with the weights $\rho ^{m}$, the lobes of successive orders partly cancel: at $\rho \sigma ^{3} = 0.2$ the first maximum of $g(r)$ is only 1.006, at $r = 2.05\sigma$. We interpret these facts as follows. Each order adds one particle to the chains that relay the correlation, so the structure moves outward. Far apart, two particles are correlated only through such chains. What remains after the cancellation is the shell of neighbours, still faint where the series converges.

\lead{What the shape of $b_{m}(r)$ means.} The curves of Fig.~\ref{fig:6} are concentrated at short distance. At low density the bridge function is negative wherever it is not negligible, since $b_{2}(r) < 0$: compared with HNC it lowers $y(r)$. Its largest values sit where pairs are rare. In $g(r) = [1 + f(r)]\, y(r)$ the factor $1 + f(r)$ vanishes at the origin, so each coefficient weighs most on the structure between $0.85\sigma$ and $1.8\sigma$, not at $r = 0$. In our interpretation, a bridge diagram needs its particles close to each other, which explains the short range, and the negative sign acts like an extra repulsion at short range.

\lead{What the shape of $c_{m}(r)$ means.} The curves of Fig.~\ref{fig:7} fall to about 1\,\% of their largest value at $3.5\sigma$, and below 0.7\,\% at $4\sigma$, while those of $y_{m}(r)$ do not. Outside the range of the potential, $c(r)$ reduces to $y(r) - 1 - t(r)$, the sum of the parallel and bridge diagrams, which decay faster than the chains. The long range of $h(r)$ is then rebuilt by the OZ equation, which chains a short-ranged $c(r)$.

\begin{figure*}
\includegraphics[width=0.98\textwidth]{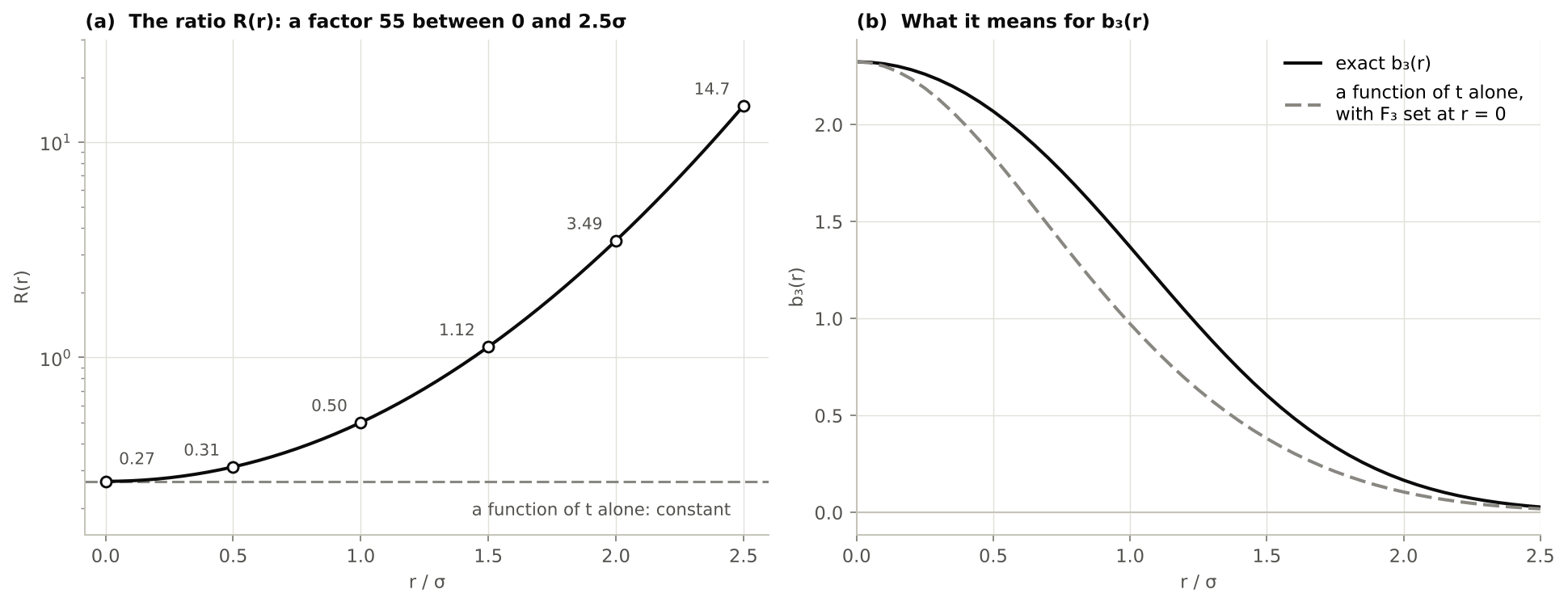}
\caption{The bridge function is not a function of $t(r)$ alone: test at order $\rho ^{3}$, for $d = 3$. (a) The ratio $R(r)$ of Eq.~(\ref{eq:R}) is shown on a logarithmic scale. If $b(r)$ were a function $F$ of $t(r)$ alone, $R(r)$ would be a constant, equal to the coefficient $F_{3}$ of $F$ (dashed line). The $R(r)$ of the exact series grows by a factor 55 between $r = 0$ and $r = 2.5\sigma$. The circles are the values of Table~\ref{tab:R}. (b) The same test is made on $b_{3}(r)$ itself. The black line is the $b_{3}(r)$ of the exact series. The grey dashed line is $2F_{2} t_{1}(r) t_{2}(r) + F_{3} t_{1}(r)^{3}$, with $F_{2} = -1/(4\sqrt{2})$, the value fixed by order $\rho ^{2}$, and $F_{3} = R(0) = 0.27$, so that the two curves agree at $r = 0$. At $r = \sigma$ this function of $t$ alone gives 0.97. The exact series gives 1.37.}\label{fig:8}
\end{figure*}

\section{HNC and PY order by order}\label{sec:VI}

HNC and PY are the two classic closures (Sec.~\ref{sec:II}). HNC sets $b(r) = 0$. PY sets $b(r) = \ln [1 + t(r)] - t(r)$. Each closure, solved with the OZ equation, defines an approximate fluid with its own density expansion. This section computes these two series up to order $\rho ^{10}$, in analytical form, and compares them with the exact series, coefficient by coefficient (Results 1 to 4). It then tests a wider family of closures, those that write $b$ as a function of $t$ (Result 5).

\lead{How we obtain their series.} For each closure we solve the OZ equation and the closure together, order by order in the density. Sums of Gaussians are closed under products and convolutions, so every step stays analytical: at every order up to $\rho ^{10}$, the HNC and PY series are finite sums of Gaussians with rational parameters. This order-by-order route was used before, in numerical form, to obtain the virial coefficients of closures~\cite{Shaul2011,Zhang2015}.

\lead{Result 1. Both closures are correct up to order $\rho$ and wrong from order $\rho ^{2}$.} At order $\rho ^{2}$, the definition of $b$ gives $y_{2} = t_{2} + t_{1}^{2}/2 + b_{2}$. HNC gives $y_{2} = t_{2} + t_{1}^{2}/2$: it misses the bridge term $b_{2}$, by construction, since it sets $b = 0$. PY gives $y_{2} = t_{2}$: it misses both $t_{1}^{2}/2$ and $b_{2}$. In physical terms, $t_{1}^{2}/2$ describes two other particles that act on the pair independently, and $b_{2}$ corrects for the repulsion between these two. HNC keeps the first term and drops the second. PY drops both, and since they have opposite signs, its two errors partly cancel. Table~\ref{tab:3} compares the three series at $r = 0$, order by order, and Figs.~\ref{fig:5} and \ref{fig:6} show them at every distance.

\begin{table}
\caption{The coefficient $y_{m}(0)$: exact series, HNC and PY, for $d = 3$. The exact column is analytical up to $m = 7$ and numerical for $m = 8$ to 10. The HNC and PY columns are analytical at every order.}\label{tab:3}
\begin{ruledtabular}
\begin{tabular}{lccc}
Order $m$ & Exact & HNC & PY \\
\colrule
1 & +1.96870 & +1.96870 & +1.96870 \\
2 & +0.83215 & +1.51730 & $-0.42059$ \\
3 & $-1.89499$ & $-4.09976$ & $-1.06659$ \\
4 & +1.00475 & +4.11498 & +3.55613 \\
5 & +3.51746 & +9.46966 & $-6.42179$ \\
6 & $-9.41642$ & $-58.89371$ & +6.10554 \\
7 & +4.18270 & +147.93202 & +6.50855 \\
8 & +30.33675 & $-102.92285$ & $-46.23449$ \\
9 & $-78.02493$ & $-877.57984$ & +121.05108 \\
10 & +19.95419 & +4\,793.73787 & $-187.02606$ \\
\end{tabular}
\end{ruledtabular}
\end{table}

\lead{Result 2. The errors grow with the order.} At order $\rho ^{10}$, the largest error on $y_{10}(r)$ on our grid of distances, $0 \le r \le 5\sigma$, is 11\,473 for HNC and 1\,467 for PY. The $y_{10}(r)$ of the exact series itself never exceeds 905 in absolute value there (Fig.~\ref{fig:5}, last panel). The ratio of the largest HNC error to the largest value of the coefficient grows steadily: 3.5, 6.0, 9.5 and 12.7 at orders $\rho ^{7}$ to $\rho ^{10}$. The errors are not confined to short distance: at order $\rho ^{10}$ the largest one is at $r = 2.7\sigma$ for HNC and at $r = 3.25\sigma$ for PY. These are errors on coefficients. At a given density the terms of a series partly cancel, so they do not tell which closure is better there.

\lead{Result 3. The closures keep few diagrams.} Table~\ref{tab:1} counts the Gaussians of $y_{m}(r)$ for the three series. At order $\rho ^{7}$ the exact series has 2\,431\,808 Gaussians, against 2\,220 for HNC and 260 for PY. In number, a closure therefore leaves out almost all the terms: HNC keeps about one Gaussian in a thousand, and PY about one in ten thousand. Our interpretation is that a closure can only work if the terms left out largely cancel.

\lead{Result 4. The two routes to the pressure disagree.} Table~\ref{tab:4} gives the reduced virial coefficients $B_{n}/B_{2}^{n-1}$ from the virial route (v) and from the compressibility route (c). For the exact series the two routes agree. For HNC and PY they differ from $B_{4}$ on. This is the thermodynamic side of Result 1: an error on $y(r)$ at order $\rho ^{2}$ first enters the pressure at $B_{4}$. At $n = 4$ the columns HNC (c) and PY (v) show the same number. This is not a misprint: for this model the two coefficients are equal in any dimension, $B_{4}/B_{2}^{3} = 5/2^{3d/2} - 3/2^{d}$. Our $B_{4}$ and $B_{5}$ for HNC and PY match those of Chung~\cite{Chung1976}. The values from $B_{6}$ to $B_{12}$ are new, to our knowledge.

\lead{Result 5. The bridge function is not a function of $t$ alone.} Many closures assume $b(r) = F[t(r)]$, with one function $F$ for all distances and all densities. Examples are the PY closure, $F(t) = \ln (1 + t) - t$; the Martynov-Sarkisov closure, $F(t) = \sqrt{1 + 2t} - 1 - t$~\cite{MartynovSarkisov1983}; the Verlet closure, $F(t) = -t^{2}/[2(1 + 4t/5)]$~\cite{Verlet1980}; and the closure of Ballone, Pastore, Galli and Gazzillo, $F(t) = (1 + st)^{1/s} - 1 - t$ with $s = 15/8$~\cite{Ballone1986}. HNC is the trivial case $F = 0$. The Rogers-Young closure is not of this type, because its bridge function also depends on $r$ explicitly~\cite{RogersYoung1984}. Let us test the assumption $b(r) = F[t(r)]$ analytically, in four steps. First, since $b$ starts at order $\rho ^{2}$ and $t$ at order $\rho$, $F$ must start as $F(t) = F_{2}t^{2} + F_{3}t^{3} + \cdots$. Order by order, this gives

\begin{equation}\label{eq:F}
b_2 = F_2\, t_1^2,
\qquad
b_3 = 2 F_2\, t_1 t_2 + F_3\, t_1^3
\end{equation}

Second, order $\rho ^{2}$ fixes $F_{2} = -1/(4\sqrt{2}) \approx -0.177$, by the identity of Eq.~(\ref{eq:id}). The closures above have $F_{2} = -1/2$ (PY, Martynov-Sarkisov, Verlet) or $F_{2} = -7/16$ (Ballone et al.). Third, at order $\rho ^{3}$, the ratio below must then be a constant, equal to $F_{3}$:

\begin{equation}\label{eq:R}
R(r) = \frac{b_3(r) - 2 F_2\, t_1(r)\, t_2(r)}{t_1(r)^3}
\end{equation}

\begin{table}
\caption{The ratio $R(r)$ of Eq.~(\ref{eq:R}), for $d = 3$.}\label{tab:R}
\begin{ruledtabular}
\begin{tabular}{lcccccc}
$r/\sigma$ & 0 & 0.5 & 1.0 & 1.5 & 2.0 & 2.5 \\
\colrule
$R(r)$ & 0.27 & 0.31 & 0.50 & 1.12 & 3.49 & 14.7 \\
\end{tabular}
\end{ruledtabular}
\end{table}

\begin{table*}
\caption{Results known for the Gaussian-model fluid, analytical or numerical, and what our tables reproduce.}\label{tab:9}
\begin{ruledtabular}
\begin{tabular}{>{\raggedright\arraybackslash}p{0.313\textwidth}>{\raggedright\arraybackslash}p{0.313\textwidth}>{\raggedright\arraybackslash}p{0.313\textwidth}}
Result & Source & Reproduced here \\
\colrule
Value of a diagram from its spanning trees & Uhlenbeck and Ford 1962~\cite{UhlenbeckFord1962} & Basis of the method (Sec.~\ref{sec:III}) \\
$g(r)$ and $c(r)$ up to order $\rho ^{5}$, all diagrams up to order $\rho ^{4}$ & Helfand and Kornegay 1964~\cite{HelfandKornegay1964}; Carley 1969~\cite{Carley1969} & Yes, with the discrepancies of Appendix~\ref{app:C} \\
Pair functions of the two-species mixture up to order $\rho ^{9}$ & Helfand and Wasserman 1972~\cite{HelfandWasserman1972} & Not treated here: pure fluid only \\
Virial coefficients up to $B_{9}$, $B_{12}$ and $B_{13}$ & Baram and Rowlinson 1991~\cite{BaramRowlinson1991}; Zhang et al. 2015~\cite{Zhang2015}; Paula Leite et al. 2016~\cite{PaulaLeite2016} & Up to $B_{11}$, in dimensions 1 to 10; $B_{12}$ for $d = 3$, from $y_{10}(r)$ \\
Virial coefficients of HNC and PY up to $B_{5}$ & Chung 1976~\cite{Chung1976} & Yes, and extended to $B_{12}$ (Sec.~\ref{sec:VI}) \\
Equation of state in $d = 0$ and $d = -2$ & Baram and Luban 1986~\cite{BaramLuban1986} & In integer arithmetic, up to eleven points (Secs.~\ref{part:A} and \ref{part:B}) \\
Sum rule for the virial coefficients in $d = -2$ & Baram and Rowlinson 1991~\cite{BaramRowlinson1991} & In integer arithmetic, for $n = 3$ to 11 (Sec.~\ref{part:B}) \\
Polynomial fugacity series in $d = -2k$ & Conjecture: Baram and Luban 1986~\cite{BaramLuban1986}. Proof: Adin 1992~\cite{Adin1992} & In rational arithmetic, up to nine points, for $d = -4$, $-6$, $-8$ (Sec.~\ref{part:B}) \\
Equation of state in infinite dimension & Baram and Rowlinson 1991~\cite{BaramRowlinson1991} & Not checked here \\
Singularity of the ring and theta sub-series of the pressure & Temperley 1977~\cite{Temperley1977} & Not checked here (see Sec.~\ref{sec:IX}) \\
Gaussian shape of the correction to PY at order $\rho ^{2}$ & Zhang et al. 2015~\cite{Zhang2015} & Identity for $b_{2}$ [Eq.~(\ref{eq:id})] \\
A diagram with unequal Gaussian bonds is still one Gaussian & Weighted matrix-tree theorem & Yes (Sec.~\ref{sec:III}) \\
\end{tabular}
\end{ruledtabular}
\end{table*}

Fourth, the ratio is not a constant: it changes by a factor 55 between $r = 0$ and $r = 2.5\sigma$ (Table~\ref{tab:R} and Fig.~\ref{fig:8}). So no function $F$ exists: for this fluid, the bridge function is not a function of $t$ alone. A closure of this type can still be a good approximation. It cannot be exact, even at order $\rho ^{3}$. The reason can be read on the diagrams: the bridge function at distance $r$ is an integral over the positions of other particles [Eq.~(\ref{eq:skel})], so it depends on the correlations at all distances, not only on the value of $t$ at the same $r$.

\section{Checks against known results}\label{sec:VII}

The tables of Sec.~\ref{sec:V} hold for every dimension $d$. This gives analytical results in special cases. This section collects the results already known for this model (Table~\ref{tab:9}) and checks our tables against each of them. They are scattered over sixty years of literature, so we restate them here in one notation. Section~\ref{sec:new} gives the results that we did not find in the literature.

\subsection{Zero dimension: everything in closed form}\label{part:A}

In zero dimension every function has a closed form. This gives a test of each table, at every order. In $d = 0$ all particles sit at one point, where $f = -1$. So at most one particle can be present. This is the single-occupancy cavity on which fundamental measure theory is built~\cite{Rosenfeld1997,TarazonaRosenfeld1997}. The equation of state in $d = 0$, $\beta P = -\ln (1 - \rho)$ with $P$ the pressure, was obtained by Baram and Luban~\cite{BaramLuban1986}. The pair functions follow in the same way, at every order:

\begin{equation}
\begin{gathered}
t = \frac{\rho}{1-\rho}, \qquad c = -\frac{1}{1-\rho}, \\
y = \frac{1}{1-\rho} = 1 + t, \qquad b = \ln(1+t) - t
\end{gathered}
\end{equation}

So the PY closure is exact in zero dimension. To see it, note that the grand partition function is $\Xi = 1 + z$, where $z$ is the fugacity, so $\rho = z/(1 + z)$. Two fixed particles exclude all others, so $y = (z/\rho)^{2}/\Xi = 1 + z$. In words, $y = 1/(1 - \rho)$ is the inverse of the probability that the site is empty. We read it as follows: the cavity function measures how hard it is to make room for the pair. Here the pair needs the whole space, and room becomes rare as $\rho$ approaches 1, the density at which the site is always occupied.

\lead{A sum rule at every order.} In $d = 0$ every Gaussian is equal to 1. So the weights $q_{i}$ of the Gaussians of each coefficient add up to a known number:

\begin{equation}
\begin{gathered}
\sum_i q_i\,[t_m] = 1, \qquad \sum_i q_i\,[y_m] = 1, \\
\sum_i q_i\,[b_m] = -\frac{m-1}{m}
\end{gathered}
\end{equation}

For example, the nine weights of $b_{3}$ in Table~\ref{tab:b3} add up to $-2/3$. We checked these rules from order $\rho ^{2}$ to order $\rho ^{7}$. The analogous rule for the cluster integrals of the pressure is known~\cite{BaramRowlinson1991}. We did not find the rules for the pair functions elsewhere.

\subsection{Negative even dimensions: a closed equation of state}\label{part:B}

In negative even dimensions the equation of state closes. This gives a second test, on the virial coefficients. The formulas can be continued to any real $d$. A negative dimension is not a physical space: it is a continuation of the formulas in the variable $d$. Its interest here is that it gives values known in closed form, against which the tables can be tested. For the pressure, a connected graph with $n$ points contributes $(-1)^{L} \tau ^{-d/2}$, where $L$ is its number of bonds and $\tau$ its number of spanning trees~\cite{UhlenbeckFord1962}. In $d = -2$ this is $(-1)^{L} \tau$. Summing over all graphs that contain a given tree gives zero as soon as $n \ge 3$. So every cluster integral beyond the second vanishes, and the equation of state is closed. This result is due to Baram and Luban~\cite{BaramLuban1986}:

\begin{equation}
\begin{gathered}
\frac{\beta P}{\rho} = \frac{1}{2} + \frac{1 - \sqrt{1 - 8 B_2 \rho}}{8 B_2 \rho}, \\
\frac{B_n}{B_2^{\,n-1}} = 2^{\,n-2}\, C_{n-1} \qquad (d = -2)
\end{gathered}
\end{equation}

Here $C_{j} = (2j)!/[j!\,(j+1)!]$ is the $j$-th Catalan number: 1, 2, 5, 14, and so on. The formula for $B_{n}$ is equivalent to a sum rule of Baram and Rowlinson~\cite{BaramRowlinson1991}. For comparison, in $d = 0$ the pressure is $\beta P = -\ln (1 - \rho)$, so $B_{n}/B_{2}^{n-1} = 2^{n-1}/n$. Our calculation reproduces both formulas in integer arithmetic, for $n = 3$ to 11.

\lead{The conjecture of Baram and Luban, proved by Adin.} Baram and Luban conjectured that in $d = -2k$ the fugacity series of the pressure, $\beta P = \Sigma _{n} \cb_{n} z^{n}$, is a polynomial of degree $2k$. The cluster integrals $\cb_{n}$ are written in Fraktur type, to keep $b_{m}$ for the bridge coefficients. Baram and Luban checked their conjecture up to seven points, for $d = -4$ and $d = -6$. The proof was given later by Adin~\cite{Adin1992}. His argument extends the one above. In $d = -2k$ a connected graph with $n$ points contributes $(-1)^{L} \tau ^{k}$, and $\tau ^{k}$ is the number of ordered sets of $k$ spanning trees of the graph. Summing over all graphs that contain a given set of $k$ trees gives zero, unless these $k$ trees together use every bond of the complete graph. Now $k$ trees have at most $k(n - 1)$ bonds, and the complete graph has $n(n - 1)/2$ bonds. So $\cb_{n}$ vanishes for $n > 2k$. With $\sigma = 1$, the result is

\begin{equation}
\begin{gathered}
\cb_n = \frac{(-1)^{n(n-1)/2}}{n!\;\pi^{k(n-1)}}\; \mathcal{N}_k(n) \quad (n \le 2k), \\
\cb_n = 0 \quad (n > 2k) \qquad (d = -2k)
\end{gathered}
\end{equation}

Here $\mathcal{N}_{k}(n)$ is the number of ordered sets of $k$ spanning trees that cover the complete graph with $n$ points. Adin also showed that the degree is exactly $2k$, and he gave $\cb_{3}$ and $\cb_{4}$ in closed form. We use these results as one more check in rational arithmetic. Our tables reproduce the two polynomials of Baram and Luban for $d = -4$ and $d = -6$, the closed forms of Adin for $\cb_{3}$ and $\cb_{4}$, and the vanishing of $\cb_{n}$ up to nine points for $d = -4$, $-6$ and $-8$.

\subsection{A relation at the origin}\label{part:D}

The bridge function at the origin follows from quantities that a simulation can measure. Since $f(0) = -1$, $g(r)$ vanishes like $r^{2}$ at the origin. The cavity function at the origin is then the curvature of $g$:

\begin{equation}
\begin{gathered}
y(0) = \tfrac{1}{2}\, g''(0), \\
b(0) = \ln y(0) - t(0), \\
t(0) = -1 - c(0)
\end{gathered}
\end{equation}

So $b(0)$ can be measured in a simulation, from the short-distance behaviour of $g(r)$. The first line says that $g(r) \approx y(0)\, r^{2}/\sigma ^{2}$ at short distance. The factor $r^{2}/\sigma ^{2}$ is what the pair potential alone gives, and $y(0)$ is the factor by which the surrounding fluid changes the number of close pairs.

\section{New analytical results}\label{sec:new}

The three results of this section are new, to our knowledge.

\subsection{Ladders: the bridge function follows $t^{2}$}\label{part:E}

A whole family of bridge diagrams, the ladders, can be summed in closed form at every even order. Their sum is proportional to the square of a chain, which extends the identity of Eq.~(\ref{eq:id}) beyond the lowest order. Consider the bridge diagrams made of two chains of $\ell$ field points each, joined by rungs between facing points. In the electrical picture of Sec.~\ref{sec:III}, facing points are at the same potential. A rung carries no current, so the Gaussian keeps the exponent of the two chains. The sum of these ladder diagrams is therefore proportional to the square of the chain function, at every distance:

\begin{equation}\label{eq:ladder}
\begin{gathered}
b^{\rm ladder}_{2\ell}(r) = -K_\ell(d)\, \left[t^{\rm chain}_\ell(r)\right]^2, \\
t^{\rm chain}_\ell(r) = (-1)^{\ell+1}\left(\frac{\pi^\ell}{\ell+1}\right)^{d/2} e^{-r^2/(\ell+1)}
\end{gathered}
\end{equation}

\begin{equation}\label{eq:K}
K_\ell(d) = \frac{1}{2} \sum_{S \neq \emptyset} (-1)^{|S|+1}
\left[\frac{\ell+1}{\det\left(\Lambda_\ell + 2 \Pi_S\right)}\right]^{d/2}
\end{equation}

The sum runs over the non-empty sets $S$ of rungs, and $|S|$ is the number of rungs in $S$. The matrix $\Lambda _{\ell}$ is the $\ell \times \ell$ matrix with 2 on the diagonal and $-1$ next to it. The matrix $\Pi _{S}$ has 1 on the diagonal at the positions of the rungs, and 0 elsewhere. The formula follows from Eq.~(\ref{eq:diag}). The prefactor of a diagram is set by $D$, the determinant of the Laplacian matrix restricted to the field points. In a ladder, the two chains are coupled only by the rungs. Written with the sums and the differences of facing points, this matrix splits into two blocks, $\Lambda _{\ell}$ and $\Lambda _{\ell} + 2\Pi _{S}$. So $D = \det (\Lambda _{\ell}) \det (\Lambda _{\ell} + 2\Pi _{S})$, with $\det (\Lambda _{\ell}) = \ell + 1$. The squared chain has $D = (\ell + 1)^{2}$. The ratio of the two gives the factor in Eq.~(\ref{eq:K}). The sign counts the rungs, and the factor 1/2 is the symmetry factor for the exchange of the two chains.

\begin{itemize}
\item For $\ell = 1$ this is the identity of Eq.~(\ref{eq:id}): $K_{1} = 2^{-(1+d/2)}$.
\item For $d = 3$, $K_{1} = 0.177$, $K_{2} = 0.236$ and $K_{3} = 0.264$. The tables confirm these values at orders $\rho ^{2}$, $\rho ^{4}$ and $\rho ^{6}$.
\item The ladders carry the slowest Gaussian of $b_{2\ell}$. So, at large distance, $b_{2\ell}(r)$ tends to $-K_{\ell} [t^{\rm chain}_{\ell}(r)]^{2}$.
\item For long ladders $K_{\ell}$ tends to a limit: 1/2 in one and two dimensions, and 0.340 in three. Appendix~\ref{app:walk} derives it from a random walk.
\end{itemize}

\subsection{The range of each coefficient}\label{part:F}

The range of a coefficient is set by its slowest Gaussian, the one with the smallest exponent $\alpha$ in Eq.~(\ref{eq:sum}). For $b_{m}$ the exponents lie between $4/(m + 2)$ and $m/2$. The largest, $m/2$, comes from the diagrams in which every field point is bonded to both roots. The smallest, $4/(m + 2)$, is reached for even $m$ by the ladders. For odd $m$ there is no ladder, and the smallest exponent is slightly larger: 11/13, 17/29 and 23/51 for $m = 3$, 5 and 7. The slowest Gaussian of $t_{m}$ is the chain, with exponent $1/(m + 1)$. So at each order the coefficient of the bridge function decays faster than the coefficient of the indirect correlation function. This is because a chain puts all its $m$ field points on one path between the roots, whereas a bridge diagram must tie the roots by at least two paths, which share the field points: the ladder, with half of the points on each path, reaches the furthest. Helfand and Kornegay already observed that a diagram which is not a bridge diagram has, for the most part, a larger magnitude and a longer range than a bridge diagram~\cite{HelfandKornegay1964}. The exponents make this observation quantitative. At high order the longest length of $b_{m}$ is half that of $t_{m}$.

\subsection{The role of the dimension}\label{part:G}

The first bridge coefficient shows how the dimension moves the fluid between the two classic closures. The ratio $K_{1} = 2^{-(1+d/2)}$ of Eq.~(\ref{eq:id}) decreases fast with $d$. At $d = 0$, $K_{1} = 1/2$. This is the PY value, $F_{2} = -1/2$, as it must be, since PY is exact in zero dimension (Sec.~\ref{part:A}). In high dimension the bridge terms become small compared with the parallel terms, which is the HNC limit. This second statement is an indication from the lowest order, not a proof. Our interpretation is geometric: in high dimension, two particles that are both close to the pair are rarely close to each other, so the bond between them, which makes the bridge diagram, counts less and less. It agrees with the trend found for hard spheres, where PY works best in low dimensions and HNC in high dimensions~\cite{Zhang2015}.

\section{The skeleton expansion: how much does the first bridge diagram carry?}\label{sec:skel}

The bridge function can be rewritten as a sum of diagrams whose bonds are the full $h(r)$ instead of $f(r)$. These diagrams are called skeletons, and their sum is the skeleton expansion. This section measures how much of the bridge function its first terms carry. The method and the counting of diagrams are known. The values for this fluid are new, to our knowledge. The first skeleton is the first bridge diagram with five $h$ bonds:

\begin{equation}\label{eq:skel}
\begin{aligned}
b^{(1)}(r) = \frac{\rho^2}{2} \int d\mathbf{r}_3\, d\mathbf{r}_4\; & h(r_{13})\, h(r_{32})\, h(r_{14}) \\
& \times h(r_{42})\, h(r_{34})
\end{aligned}
\end{equation}

In words, the first skeleton is two other particles, each correlated with both members of the pair and with each other. With $f$ bonds only the direct interactions count. With $h$ bonds each link carries the full correlation in the fluid, at the density considered. Helfand and Kornegay counted the $f$-bond diagrams that this first skeleton generates, without their values~\cite{HelfandKornegay1964}. Approximate bridge functions have been built from the first two orders of the skeleton expansion, for hard spheres and for the Lennard-Jones fluid~\cite{Rast1999,Perkyns2002}. For hard spheres, this expansion was found to converge very slowly~\cite{KwakKofke2005}. Here each coefficient of $h(r)$ is a sum of Gaussians. So Eqs.~(\ref{eq:W}) and (\ref{eq:G}) give the first skeleton analytically, order by order, and we can compare it with the exact series of the bridge function (Table~\ref{tab:skel}). We write $b^{(2)}(r)$ for the sum of the next skeletons, those with three field points, which are described below.

\begin{itemize}
\item At order $\rho ^{2}$, the first skeleton is the whole bridge coefficient $b_{2}$.
\item At order $\rho ^{3}$, the first skeleton gives exactly four of the nine Gaussians of $b_{3}$, marked in Table~\ref{tab:b3}. The other five come from the skeletons with three field points.
\item At higher orders, the coefficients of the first skeleton alternate in sign and grow. Those of the exact series do not. Coefficient by coefficient, the two series look unrelated.
\end{itemize}

\begin{table}
\caption{Coefficients at $r = 0$, for $d = 3$, of the first skeleton $b^{(1)}$, of the skeletons with three field points $b^{(2)}$, and of the exact series of the bridge function. The coefficients of $b^{(2)}$ start at order $\rho ^{3}$. At order $\rho ^{10}$, five terms of $b^{(1)}$ contain the coefficient of order $\rho ^{8}$ of $h(r)$, whose Gaussians are not stored: they are integrated numerically from its values at the 101 distances.}\label{tab:skel}
\begin{ruledtabular}
\begin{tabular}{lccc}
Order $m$ & $b^{(1)}_{m}(0)$ & $b^{(2)}_{m}(0)$ & $b_{m}(0)$ \\
\colrule
2 & $-0.69$ &  & $-0.69$ \\
3 & +4.31 & $-1.98$ & +2.32 \\
4 & $-17.3$ & +19.1 & $-2.70$ \\
5 & +54.4 & $-110$ & $-5.36$ \\
6 & $-143$ & +483 & +26.3 \\
7 & +332 & $-1\,769$ & $-29.7$ \\
8 & $-712$ & +5\,670 & $-78.7$ \\
9 & +1\,486 & $-16\,446$ & +343 \\
10 & $-3\,129$ & +44\,308 & $-326$ \\
\end{tabular}
\end{ruledtabular}
\end{table}

This comparison of coefficients is misleading. The skeletons cancel each other strongly at each order: at order $\rho ^{4}$, $b^{(1)}$ and $b^{(2)}$ give $-17.3$ and $+19.1$ at $r = 0$, for a coefficient of the exact series of $-2.70$. The right test is at fixed density (Table~\ref{tab:7}).

\begin{table*}
\caption{The first skeleton against the resummed bridge function. The second column is the resummed $b(0)$. The other columns give the ratio of the first skeleton to the resummed bridge function, for three choices of bonds: the $h(r)$ obtained with the resummed bridge function, at three distances; the $h(r)$ of HNC, at $r = 0$; and chain bonds only, at $r = 0$.}\label{tab:7}
\begin{ruledtabular}
\begin{tabular}{lcccccc}
 & & \multicolumn{3}{c}{$h$ from resummed $b$} & HNC $h$ bonds & Chain bonds only \\
$\rho \sigma ^{3}$ & Resummed $b(0)$ & $r = 0$ & $r = 0.5\sigma$ & $r = \sigma$ & $r = 0$ & $r = 0$ \\
\colrule
0.1 & $-0.00483$ & 0.80 & 0.79 & 0.78 & 0.79 & 0.45 \\
0.2 & $-0.01362$ & 0.69 & 0.69 & 0.67 & 0.68 & 0.28 \\
0.3 & $-0.02205$ & 0.64 & 0.63 & 0.62 & 0.62 & 0.20 \\
0.5 & $-0.03436$ & 0.58 & 0.58 & 0.58 & 0.57 & 0.13 \\
0.75 & $-0.04308$ & 0.55 & 0.55 & 0.59 & 0.54 & 0.08 \\
0.9 & $-0.04630$ & 0.54 & 0.54 & 0.60 & 0.53 & 0.07 \\
\end{tabular}
\end{ruledtabular}
\end{table*}

\lead{The resummed bridge function.} Above $\rho \sigma ^{3} \approx 0.44$ the density expansion does not converge (Sec.~\ref{sec:IX}). In Tables~\ref{tab:7} and \ref{tab:8}, the reference is therefore the resummed bridge function: the series up to $\rho ^{10}$, summed at each distance by Padé approximants in the density. Carley summed the density expansion of the cavity function $y(r)$ in the same way, with five coefficients~\cite{Carley1969}. We write $[\mu /\nu ]$ for the approximant with a numerator of degree $\mu$ and a denominator of degree $\nu$. We use the nine approximants [4/4], [5/3], [3/5], [6/2], [2/6], [4/3], [3/4], [5/2] and [2/5], and we take their median. At $r = 0$ the approximants [4/4], [3/5], [2/6], [3/4] and [2/5] agree within 1\,\% up to $\rho \sigma ^{3} = 0.9$. We tested this resummed bridge function against Monte Carlo simulations of 4\,000 particles at constant volume, with the Metropolis algorithm, in a periodic cubic box. The comparison takes into account the finite number of particles, with the correction of Lebowitz and Percus~\cite{LebowitzPercus1961LongRange,LebowitzPercus1961}, which is also used when correlation functions are extracted from simulations~\cite{Belloni2017}. The OZ equation, solved with the resummed bridge function, gives a $g(r)$ that agrees with the simulations: the $\chi ^{2}$ per bin is between 1.0 and 1.4 up to $\rho \sigma ^{3} = 0.9$, where HNC gives 20 to 30. Here $\chi ^{2}$ per bin is the mean, over the 68 bins of $g(r)$ between $r = 0.1\sigma$ and $3.5\sigma$, of the squared difference between theory and simulation, divided by the squared statistical error of the simulation. A value near 1 means agreement within the error bars. The tenth order matters only at the highest densities. With the series up to $\rho ^{9}$ and seven approximants, the resummed $b(0)$ differs by 0.1\,\% at $\rho \sigma ^{3} = 0.75$ and by 0.3\,\% at 0.9, the resummed bridge function at $r = \sigma$ by 3\,\% and 6\,\%, and the $\chi ^{2}$ per bin is 1.2 at 0.75 and 1.9 at 0.9. This resummed bridge function is an estimate. In the columns of Tables~\ref{tab:7} and \ref{tab:8} that use it for the bonds, $h(r)$ is the solution of the OZ equation with this resummed bridge function. The resummation and the simulations will be described in full elsewhere.

The comparison at fixed density gives three lessons.

\begin{enumerate}
\item The first skeleton has the right shape. Up to $\rho \sigma ^{3} = 0.5$, its ratio to the resummed bridge function changes by at most 4\,\% between $r = 0$ and $r = \sigma$. At 0.75 and 0.9 it changes by 7\,\% and 12\,\%: there the resummed bridge function is least certain at $r = \sigma$ (Table~\ref{tab:7}).
\item It is too small. It carries 80\,\% of $b(0)$ at $\rho \sigma ^{3} = 0.1$ and 54\,\% at $\rho \sigma ^{3} = 0.9$ (Table~\ref{tab:7}). The rest comes from the skeletons with three or more field points.
\item Chain bonds fail. Replace each bond by the sum of all chains of $f$ bonds between its two ends. In Fourier space this sum is $\hat{f}/(1 - \rho \hat{f})$, where $\hat{f}$ is the Fourier transform of $f$. The first skeleton then carries 45\,\% of $b(0)$ at $\rho \sigma ^{3} = 0.1$ and 7\,\% at $\rho \sigma ^{3} = 0.9$ (Table~\ref{tab:7}, last column). So the first skeleton needs bonds close to the true $h(r)$. The $h(r)$ of HNC is close enough: it changes the share by 0.02 at most.
\end{enumerate}

\lead{How Table~\ref{tab:7} was computed.} At a given density, $y(r) - 1$ is fitted by 10 Gaussians, which gives $h(r)$ as a sum of 21 Gaussians with $h(0) = -1$ exactly. Each of the $21^{5}$ terms is a closed form. At $\rho \sigma ^{3} = 0.1$ the result agrees with the density expansion of the first skeleton, summed up to order $\rho ^{9}$, to $3 \times 10^{-7}$.

\lead{The five skeletons with three field points.} The skeletons that come next have three field points. There are five of them, the same count as for hard spheres~\cite{KwakKofke2005}. They come from the three graphs with five points that stay connected when any two points are removed: the wheel (a hub joined to a ring of four points), the complete graph minus one bond, and the complete graph. Each one is a closed form for Gaussian bonds, by the rule of Sec.~\ref{sec:III}. With $f$ bonds they give back exactly the five Gaussians of $b_{3}$ that the first skeleton misses. So $b^{(1)}$ and $b^{(2)}$ together reproduce the analytical $b_{3}$.

\begin{table}
\caption{Share of the resummed $b(0)$ carried by the first skeleton $b^{(1)}$, alone and with the skeletons with three field points $b^{(2)}$. The bonds are the $h(r)$ obtained with the resummed bridge function.}\label{tab:8}
\begin{ruledtabular}
\begin{tabular}{lcc}
$\rho \sigma ^{3}$ & $b^{(1)}$ & $b^{(1)} + b^{(2)}$ \\
\colrule
0.1 & 0.80 & 0.97 \\
0.2 & 0.69 & 0.93 \\
0.3 & 0.64 & 0.90 \\
0.5 & 0.58 & 0.87 \\
0.75 & 0.55 & 0.85 \\
0.9 & 0.54 & 0.86 \\
\end{tabular}
\end{ruledtabular}
\end{table}

At high density the first skeleton misses about 45\,\% of $b(0)$. The skeletons with three field points bring back about 30\,\%. About 15\,\% still comes from the skeletons with four or more field points. The expansion appears to converge, but slowly, as found for hard spheres~\cite{KwakKofke2005}.

Two warnings are in order.

\begin{itemize}
\item The density expansion of $b^{(2)}$ alone cannot be summed safely. Its coefficients alternate in sign and grow fast (Table~\ref{tab:skel}). Padé approximants of such a series disagree with each other above $\rho \sigma ^{3} \approx 0.5$. Table~\ref{tab:8} therefore uses a direct calculation at fixed density.
\item A Padé approximant built on these two terms, $b \approx b^{(1)}/(1 - b^{(2)}/b^{(1)})$, overshoots. It gives 101\,\% of the resummed $b(0)$ at $\rho \sigma ^{3} = 0.1$ and 119\,\% at 0.75. The resummed value lies between the plain sum $b^{(1)} + b^{(2)}$ and this approximant.
\end{itemize}

\lead{Accuracy of Table~\ref{tab:8}.} The sum $b^{(2)}$ is computed as in Table~\ref{tab:7}, with fewer Gaussians: $y(r) - 1$ is fitted by 4 Gaussians, which gives $h(r)$ as a sum of 9. With 5 Gaussians for $y(r) - 1$, and 11 for $h(r)$, the sum changes by 0.1\,\% at $\rho \sigma ^{3} = 0.3$ and by 4\,\% at 0.75. This moves the last column of Table~\ref{tab:8} by 0.01 at the highest densities.

\section{A compact fitted formula for quick tests}\label{sec:VIII}

\lead{Purpose.} The data files are the reference, but they are not handy for a quick test. The coefficient $b_{7}(r)$ alone is a sum of 2\,259\,200 Gaussians, and orders $\rho ^{8}$ to $\rho ^{10}$ exist only at 101 distances. To test a closure as in Sec.~\ref{sec:VI}, one needs $b_{m}(r)$ at any distance, in a few lines of code. The formula below gives this: one Gaussian times a polynomial for each order, with nine lines of parameters in all (Appendix~\ref{app:fit}). \textbf{It is a fit: an approximation, with the errors of Table~\ref{tab:5}.}

\lead{Form.} For $d = 3$ and $\sigma = 1$, each coefficient is fitted by one Gaussian times a polynomial in $r^{2}$:

\begin{equation}
b_m(r) \simeq e^{-a_m r^2} \sum_{j=0}^{J_m} p_{mj}\, r^{2j},
\qquad 0 \le r \le 5
\end{equation}

For $m = 2$ the formula is the analytical $b_{2}$, with $a_{2} = 1$ and one term. Table~\ref{tab:5} gives the accuracy of the fit at each order.

\begin{table}
\caption{Accuracy of the fit. The error is the largest deviation for $0 \le r \le 5\sigma$, divided by the largest value of $|b_{m}|$.}\label{tab:5}
\begin{ruledtabular}
\begin{tabular}{lccc}
Order $m$ & Degree $J_{m}$ & Exponent $a_{m}$ & Relative error \\
\colrule
2 & 0 & 1 & 0 \\
3 & 4 & 1.037744 & $3 \times 10^{-6}$ \\
4 & 5 & 0.955810 & $1 \times 10^{-5}$ \\
5 & 6 & 0.883934 & $3 \times 10^{-5}$ \\
6 & 6 & 0.779808 & $2 \times 10^{-5}$ \\
7 & 8 & 0.738797 & $1 \times 10^{-4}$ \\
8 & 8 & 0.690313 & $1 \times 10^{-4}$ \\
9 & 8 & 0.648645 & $1 \times 10^{-4}$ \\
10 & 8 & 0.583824 & $2 \times 10^{-4}$ \\
\end{tabular}
\end{ruledtabular}
\end{table}

For orders 3 to 5 we also checked the fit between the grid points, against the analytical tables. The accuracy is the same. Appendix~\ref{app:fit} lists the parameters.

\lead{How to use it.} The bridge function at density $\rho$ is the sum of $b_{m}(r)\, \rho ^{m}$ for $m = 2$ to 10. This truncated series is reliable at low density only:

\begin{itemize}
\item At $\rho \sigma ^{3} = 0.1$ it gives $b(0) = -0.00483$. This value no longer changes from order $\rho ^{7}$ on.
\item At $\rho \sigma ^{3} = 0.2$ it gives $b(0) = -0.0136$, with an uncertainty of about 1\,\% from the truncation.
\item Above $\rho \sigma ^{3} \approx 0.2$ the truncated series must not be used (Sec.~\ref{sec:IX}). Higher densities require a resummation of the series.
\end{itemize}

\lead{A simple test for a closure.} Expand the proposed bridge function in powers of the density. Compare its coefficients with $b_{2}$, $b_{3}$ and the following ones. Or evaluate it at $\rho \sigma ^{3} = 0.1$ and compare with the formula above.

\section{Where the series stops}\label{sec:IX}

\lead{The series has a finite radius of convergence.} The signs of the coefficients repeat with period 3. This is the signature of a pair of complex singularities, at angles close to $\pm 120^{\circ}$ in the complex plane of the density. Indeed, a pair of singularities at angles $\pm \theta$ makes the coefficients oscillate like $\cos (m\theta )$ with the order $m$: for $\theta = 120^{\circ}$ the signs come back every three orders. Padé approximants locate them (Table~\ref{tab:6}). Our best estimate comes from the longest series, the pressure series with 13 terms: $|\rho |\sigma ^{3} \approx 0.44$.

\begin{table*}
\caption{Nearest singularity in the complex plane of the density.}\label{tab:6}
\begin{ruledtabular}
\begin{tabular}{>{\raggedright\arraybackslash}p{0.413\textwidth}>{\raggedright\arraybackslash}p{0.321\textwidth}>{\raggedright\arraybackslash}p{0.206\textwidth}}
Series & Modulus, in units of $\sigma ^{-3}$ & Angle \\
\colrule
Pressure, exact series, 13 terms & 0.43 to 0.45 & $\pm 119^{\circ}$ to $\pm 121^{\circ}$ \\
Bridge function, exact series & 0.41 to 0.42 & $\pm 118^{\circ}$ to $\pm 119^{\circ}$ \\
$y(r)$, exact series & 0.45 to 0.49 & $\pm 117^{\circ}$ to $\pm 121^{\circ}$ \\
$y(r)$, HNC & 0.32 to 0.35 & $\pm 138^{\circ}$ to $\pm 139^{\circ}$ \\
$y(r)$, PY & 0.45 to 0.49 & $\pm 143^{\circ}$ to $\pm 146^{\circ}$ \\
\end{tabular}
\end{ruledtabular}
\end{table*}

The pressure series uses our coefficients up to $B_{11}$ and the values of $B_{12}$ and $B_{13}$ of Paula Leite et al.~\cite{PaulaLeite2016}. The pair functions are taken at $r = 0$ and at $r = \sigma$, up to order $\rho ^{10}$. For each series we take the Padé approximants $[\mu /\nu ]$ (Sec.~\ref{sec:skel}) that use all its coefficients, or all but one, with $\mu$ and $\nu$ within 2 of each other. The estimates from the shorter series scatter between 0.41 and 0.49. HNC and PY have their singularities elsewhere.

\lead{This limit is mathematical, not physical.} The singularities lie away from the real axis, with a negative real part. Nothing special happens to the fluid at $\rho \sigma ^{3} = 0.44$. Only the power series stops converging. The series in the fugacity has been studied in detail. Its nearest singularity lies on the negative real axis, with an exponent that depends only on the dimension~\cite{BaramLuban1987,LaiFisher1995}. The series in the density is a different object. Baram and Rowlinson noted that about a third of the virial coefficients of this model are negative, and that virial series are in general governed by nonphysical singularities in the complex plane~\cite{BaramRowlinson1991}. They did not locate them. Temperley grouped the virial series by the number of independent cycles of the graphs. He showed that the sub-series of the rings and of the theta graphs have their nearest singularity on the negative real axis, at $2B_{2}\rho = -1$, and he noted that this does not fix the radius of the whole series~\cite{Temperley1977}. For the whole series in $d = 3$ we find $2B_{2}|\rho | \approx 2.4$ to 2.5. Clisby and McCoy noted that the signs of the virial coefficients of this model oscillate, which points to dominant singularities in the complex plane~\cite{ClisbyMcCoy2006}. We locate them in this section.

\lead{An illustration.} At $\rho \sigma ^{3} = 0.5$, the partial sums of $b(0)$ up to orders 5 to 10 are $-0.22$, +0.19, $-0.04$, $-0.35$, +0.32 and +0.01, with no sign of convergence.

\lead{The dimension turns the singularity.} Since the tables hold for any $d$, we can follow the nearest singularity of the pressure series when $d$ varies. For $d \le 0$ it lies on the positive real axis: at $B_{2}\rho = 1/8$ for $d = -2$, and at $B_{2}\rho = 1/2$ for $d = 0$, two analytical results (Secs.~\ref{part:A} and \ref{part:B}). For $d \ge 5$ it lies on the negative real axis, and the signs of the coefficients alternate from $B_{3}$ on. In between it is a complex pair, and its angle grows with $d$. The angles of Table~\ref{tab:dim} come from the Padé approximants of the series up to $B_{11}$, with the rule of Table~\ref{tab:6}. Leaving out $B_{11}$ changes them by less than $3^{\circ}$; in $d = 2$ one of the five approximants then fails. Hard spheres show the same trend: their virial coefficients of even order are negative for $d \ge 5$, so their leading singularity also leaves the positive real axis~\cite{ClisbyMcCoy2006}.

\begin{table*}
\caption{Angle of the nearest singularity of the pressure series in the complex plane of the density, as a function of the dimension $d$.}\label{tab:dim}
\begin{ruledtabular}
\begin{tabular}{lccccccc}
Dimension $d$ & $-2$ & 0 & 1 & 2 & 3 & 4 & 5 and more \\
\colrule
Angle & $0^{\circ}$ & $0^{\circ}$ & about $50^{\circ}$ & about $88^{\circ}$ & about $121^{\circ}$ & about $150^{\circ}$ & $180^{\circ}$ \\
\end{tabular}
\end{ruledtabular}
\end{table*}

In three dimensions the angle happens to be close to $120^{\circ}$. This is why the signs repeat with period 3.

\lead{Why we stop at the tenth order.} The eleventh order is within reach, but we did not compute it. With the second engine, the ninth order took 11.4 core-hours, which is 43 minutes on a laptop with 16 cores, and the tenth order would have taken about 2\,400 core-hours: it needs the 153\,620\,333\,545 biconnected graphs with twelve points, 170 times the number of eleven-point graphs, and each graph costs about 25\,\% more. With the third engine (Sec.~\ref{sec:IV}) the tenth order took 17 core-hours, about 140 times less. Order $\rho ^{11}$ needs the 1\,006\,700\,565 connected graphs with eleven points~\cite{OEISA001349}, 86 times the number of ten-point graphs, and each graph carries four times as many attachments. From the time measured on a sample of random graphs with eleven points, we estimate its cost at about 6\,000 core-hours: 15 days on that laptop, or one night on a few hundred cores. The calculation is cut into independent blocks that can be stopped and restarted, so it spreads over many machines. The engine that we provide keeps the list of the field graphs in memory, which is enough for ten points. For eleven points the graphs must be generated one parent at a time, as the second engine does. This extension is not written. The gain would be modest. The series converges only below $\rho \sigma ^{3} \approx 0.44$. Take $b(0)$ and ask for a relative accuracy of $10^{-3}$, judged by the first neglected term. The series truncated at orders 6, 7, 8 and 9 holds up to $\rho \sigma ^{3} = 0.109$, 0.133, 0.143 and 0.180. So the gain was 21\,\% from order 6 to order 7, 8\,\% from order 7 to order 8, and 26\,\% from order 8 to order 9: it is irregular, like the coefficients themselves. A simple estimate, with an error of order $(\rho \sigma ^{3}/0.44)^{M+1}$ for a series truncated at order $M$, gives about 5\,\% from order 10 to order 11. The tenth order did not move the singularity of the bridge series (Table~\ref{tab:6}), and it changed the resummed bridge function only at the highest densities (Sec.~\ref{sec:skel}). One more term would therefore not give access to the dense fluid, whereas a resummation of the series can (Sec.~\ref{sec:X}).

\lead{What comes next.} The coefficients still contain the information on the dense fluid. It must be extracted by resummation. We come back to this point in the outlook (Sec.~\ref{sec:X}).

\section{Conclusion}\label{sec:X}

\lead{Summary.} For the Gaussian-model fluid we computed the density expansions of the cavity function, the direct correlation function, the indirect correlation function and the bridge function, up to order $\rho ^{10}$. Every coefficient is a finite sum of Gaussians. Up to order $\rho ^{7}$ the sums are given in full: these orders are analytical, in any dimension. At orders $\rho ^{8}$ to $\rho ^{10}$ the sums are too long to store. They are given as numbers, in three dimensions, with at least 19 digits at orders $\rho ^{8}$ and $\rho ^{9}$ and at least 10 digits at order $\rho ^{10}$: these orders are numerical. We gave the lowest orders in closed form, all orders as data, and a fitted formula for quick use.

\lead{What is analytical, and what is not.} The results of this article are of three kinds, which must not be confused.

\begin{itemize}
\item Analytical results are closed formulas with integer or rational parameters, valid at any distance, with no numerical error. They are: (i) the coefficients of $y(r)$, $c(r)$, $t(r)$ and $b(r)$ from order $\rho$ to order $\rho ^{7}$, in any dimension; (ii) the virial coefficients up to $B_{9}$; (iii) the density expansions of HNC and PY up to order $\rho ^{10}$, with their virial coefficients by both routes up to $B_{12}$; (iv) the identity $b_{2} = -t_{1}^{2}/2^{1+d/2}$; (v) the proof that the bridge function is not a function of $t$ alone; (vi) the sum of the ladder diagrams at every even order; (vii) the closed forms and the sum rules in zero dimension; (viii) the first skeleton for bonds written as sums of Gaussians.
\item Numerical results are the same finite sums, evaluated with every diagram included and no statistical error: their only error is that of the arithmetic. They are the coefficients of orders $\rho ^{8}$ and $\rho ^{9}$, given at 101 distances in three dimensions with at least 19 digits; the coefficients of order $\rho ^{10}$, given in the same way with at least 10 digits; and the virial coefficients $B_{10}$ and $B_{11}$, given in dimensions 1 to 10.
\item Estimates are neither: their error is not that of the arithmetic alone. They are the fitted formula of Sec.~\ref{sec:VIII}, the position of the singularity (Sec.~\ref{sec:IX}), and the resummed bridge function with the shares of the skeletons at fixed density (Sec.~\ref{sec:skel}). The Monte Carlo simulations that test the resummed bridge function carry statistical noise.
\end{itemize}

\lead{Why it matters.} The bridge function is the one unknown of liquid-state theory. Here is a fluid for which it is known order by order: analytically up to order $\rho ^{7}$, and numerically at orders $\rho ^{8}$ to $\rho ^{10}$. Any closure and any bridge functional can now be expanded in the density and compared with these coefficients, one by one. The test needs no simulation and has no noise.

\lead{A reference for machine-learned bridge functions and functionals.} This is, in our view, the main interest of this fluid today. Bridge functions and density functionals are now learned from simulation data~\cite{GoodallLee2021,Sammuller2023,Sammuller2024,SammullerSchmidt2026,Panholzer2025}. Such data carry statistical noise and depend on the size of the simulated system. The Gaussian-model fluid gives these models an analytical reference. A learned bridge function, or a learned functional, can be applied to this fluid and compared with the coefficients above: order by order where its density expansion can be taken, or directly at low density, where the series has converged (Sec.~\ref{sec:VIII}).

\lead{Three lessons.}

\begin{enumerate}
\item HNC and PY are correct up to order $\rho$ and wrong from order $\rho ^{2}$. Their errors grow fast with the order.
\item At lowest order the bridge function is proportional to $t^{2}$, with the constant $2^{-(1+d/2)}$.
\item Beyond lowest order the bridge function is not a function of $t$ alone. This is an analytical result for this fluid.
\end{enumerate}

\lead{Limits.} The Gaussian-model fluid is soft and purely repulsive. Real atoms and molecules repel each other steeply at short distance, which hard spheres describe. They also attract each other, which neither model describes. Soft repulsions exist too: they are the effective interactions between large flexible objects, such as polymer coils~\cite{Louis2000,Likos2001}. So the two models bracket the repulsions of real fluids, with hard spheres on the steep side and the Gaussian-model fluid on the soft side. Neither replaces a realistic model. Both are fluids where an approximate theory can be tested against known results. The series itself is useful only at low density.

\lead{Outlook.} Three extensions use the same method: (i) higher orders, at the cost given in Sec.~\ref{sec:IX}; (ii) mixtures; (iii) the inhomogeneous fluid, which is the natural setting of classical DFT. The most direct next step is different: the dense fluid. The series can be resummed, for example with Padé approximants in the density at each distance, as Carley did with five coefficients~\cite{Carley1969}, and the result can be tested against Monte Carlo simulations. This work is in progress.

\lead{Acknowledgments.} I thank Luc Belloni for finding page 3722 of Carley's article~\cite{Carley1969}, which is missing from the publisher's PDF file. I thank Samuel Cajahuaringa, Rodolfo Paula Leite and Maurice de Koning for their reply on the virial coefficients of the model in two dimensions, and for their recalculation (Appendix~\ref{app:C}). I thank Luc Belloni and Daniel Borgis for introducing me, more than fifteen years ago, to correlation functions, to bridge functions and, more generally, to the theory of liquids. I thank Aqemia for funding this research. I thank Laura Scalfi, Samuel Coles, Lorien Benda, Violette Gontran, Nicolas Canou\"{\i} and Emmanuelle Martiano for stimulating discussions about direct correlation functions and molecular density functional theory. I thank Lorien Benda, Nicolas Canou\"{\i} and Emmanuelle Martiano for creating the environment that made this work possible. I also thank Samuel Coles, Violette Gontran and Laura Scalfi for their careful reading of the manuscript.

\lead{Competing interests.} The author is a co-founder and the chief executive officer of Aqemia.

\lead{Data availability.} The coefficients and the code are provided as ancillary files with the arXiv version of this article. The files contain: the complete tables of Gaussians of $t_{m}$, $b_{m}$ and $y_{m}$ for orders $\rho$ to $\rho ^{7}$, analytical and valid in any dimension, with the number of bonds of each Gaussian; the values of $t_{m}$, $b_{m}$, $y_{m}$ and $c_{m}$ at 101 distances in three dimensions, for orders $\rho$ to $\rho ^{10}$, numerical at orders $\rho ^{8}$ and $\rho ^{9}$ with at least 19 digits and at order $\rho ^{10}$ with at least 10 digits; the virial coefficients $B_{2}$ to $B_{11}$ in dimensions 1 to 10; the parameters of the fitted formula of Sec.~\ref{sec:VIII}; and the source code of the enumeration engines. The files are under the Creative Commons license CC BY-NC-SA 4.0, which does not allow commercial use. The file LICENSE.txt gives the terms.

\lead{Use of AI tools.} The author used the AI assistant Claude (Anthropic, model Claude Fable 5.2) throughout this work. The author also used Qemi Research, a prototype AI for atomic and molecular physics developed by Aqemia. The author takes full responsibility for the content of this article.

\appendix

\section{Enumeration and fingerprints}\label{app:A}

The enumeration and the checks work as follows.

\begin{itemize}
\item Graphs with $n$ points are built from connected graphs with $n - 1$ points, by adding one point in all possible ways.
\item Each graph is reduced to a canonical form: the largest adjacency code over all orderings of the points with decreasing degrees. Duplicates are removed by comparing canonical forms.
\item The number of orderings that reach the canonical form is the number of symmetries of the graph.
\item For the ninth order no table of graphs is kept. A graph is accepted only if the point just added lies in the orbit of the last point of its canonical form (canonical augmentation). Each graph then comes from one parent only, so the parents are treated independently, in blocks, on any number of cores.
\item At orders $\rho ^{8}$ and $\rho ^{9}$ the sums over graphs are done in double-double arithmetic, with no call to a mathematical library except the square root. The result is the same, bit for bit, on different processors.
\item At orders $\rho ^{8}$ and $\rho ^{9}$ the identities between the tables are tested through fingerprints (Sec.~\ref{sec:IV}). Each Gaussian gets a pseudo-random code, and the sums of weight times code are kept modulo three 31-bit primes.
\item For the tenth order the list holds the connected graphs with ten points, the field graphs (Sec.~\ref{sec:IV}). For each field graph, the determinant and the adjugate of the matrix $M$ of Eq.~(\ref{eq:root}) are computed for the $2^{10}$ attachments in which each field point is bonded to one root or to none. Each one follows from the one before by an update of rank one, in exact integers. The other attachments follow by additions.
\item In this third engine, a diagram is kept if none of its field points is an articulation point, and it is nodal if one of its field points separates the roots. Both tests only involve the points that cut the field graph. The work is again split into independent blocks, and the result does not depend on the number of cores.
\end{itemize}

\section{Validation}\label{app:B}

The checks are the following.

\begin{enumerate}
\item The number of biconnected graphs for $n = 2$ to 11 matches the known sequence A002218 of the On-Line Encyclopedia of Integer Sequences (OEIS)~\cite{OEISA002218}.
\item The number of labelled biconnected graphs with eleven points, 32\,093\,527\,159\,296\,128, matches the block decomposition.
\item The number of labelled diagrams of each class with eleven points matches the generating functions: 544\,416\,794\,939\,520 nodal diagrams, 141\,939\,712\,765\,952 parallel diagrams and 15\,632\,615\,469\,412\,352 bridge diagrams.
\item The sum rules of Secs.~\ref{part:A} and \ref{part:B} hold in dimensions 0 and $-2$.
\item Foster's identity holds, in integers, on every graph.
\item Two identities are tested in integer arithmetic at every order, on the tables up to $\rho ^{7}$ and through fingerprints at $\rho ^{8}$ and $\rho ^{9}$: the OZ equation gives the nodal sum, and the exponential gives the parallel sum.
\item Two recalculations at ten points use another library: the 438 million determinants, and the symmetry numbers of 20\,000 random graphs.
\item The second engine, used at eleven points, gives the same counts, the same fingerprints and the same list of graphs as the first engine at ten points. It gives the same file, bit for bit, on two processors, for any number of cores, and after a stop and a restart. At order $\rho ^{9}$ the parallel diagrams equal the product of the lower orders to $6 \times 10^{-26}$, at 101 distances.
\item A direct sum over labelled diagrams with eight points agrees with the tables in $d = 3$. A numerical integration in $d = 1$ by Wheatley's recursion~\cite{Wheatley2013} agrees at orders $\rho ^{6}$ and $\rho ^{7}$.
\item The virial coefficients agree with the literature: $B_{3}$ to $B_{8}$ with Baram and Rowlinson (to one unit of the sixth decimal), and $B_{9}$, $B_{10}$ and $B_{11}$ with Zhang et al. and their erratum~\cite{Zhang2016} (10 digits), in dimensions 1 to 10; $B_{3}$ to $B_{11}$ with Paula Leite et al. (20 digits), in dimension 3. The virial route from $y_{9}(r)$ gives back $B_{11}$ to $2 \times 10^{-8}$.
\item For the tenth order, the list of the 11\,716\,571 connected graphs with ten points is the list of parents of the second engine at eleven points. Its length is the known number of connected graphs with ten points~\cite{OEISA001349}. It represents 34\,496\,488\,594\,816 labelled graphs, the number of labelled connected graphs with ten points.
\item The number of labelled diagrams with ten field points matches the generating functions: 655\,852\,384\,581\,164\,800 nodal diagrams and 33\,927\,615\,167\,525\,021\,824 bridge diagrams.
\item The third engine gives the same counts and the same fingerprints as the second one up to order $\rho ^{9}$. Up to order $\rho ^{8}$ this holds for its two independent ways of summing over the attachments. At orders $\rho ^{8}$ and $\rho ^{9}$ its values agree with those of the second engine to 16 digits, relative to the largest value of each coefficient, and to 25 digits at $r = 0$.
\item At order $\rho ^{10}$, an independent program checks the third engine on 448 field graphs: 8 chosen graphs, among them the complete graph, which gives the largest integers, and 440 graphs drawn at random. It builds every attachment of the two roots on these graphs, keeps the $4.4 \times 10^{8}$ that are diagrams of $\ln y$, by removing each point in turn, and computes their $\tau$ and $D$ by fraction-free elimination in integer arithmetic. It gives the same counts and the same fingerprints as the third engine.
\item At order $\rho ^{10}$ and $r = 0$, a separate run sums the attachments in another order, with weights in double precision. It agrees with the main run to $9 \times 10^{-11}$ for $t_{10}$ and to $3 \times 10^{-11}$ for $b_{10}$.
\item The virial route from $y_{10}(r)$ gives back the $B_{12}$ of Paula Leite et al.~\cite{PaulaLeite2016} to $5 \times 10^{-9}$ with the integral cut at $r = 5\sigma$, and to $1 \times 10^{-10}$ when the tail beyond $5\sigma$ is estimated.
\item For HNC and PY, three checks agree: the counts of labelled diagrams, the analytical values in dimension 0, and a direct numerical solution of the integral equations. The difference between that solution and the series truncated at order $M$ scales as $\rho ^{M+1}$, for $M = 3$ to 10.
\item These checks have limits. At eleven points the determinants were not recomputed with another library, and no independent numerical integration was done at orders $\rho ^{8}$ and $\rho ^{9}$. At these two orders the result rests on the identities tested through fingerprints, on the counts, on the second engine and on the virial coefficients. At order $\rho ^{10}$ the values at $r > 0$ come from one run of the third engine. The identities between tables were not tested at this order: the exponential relation is used to obtain $y_{10}$, so it is not a check. The result rests on the counts, on the agreement of the third engine with the second one at the lower orders, on the independent program, on the run at $r = 0$ and on $B_{12}$.
\end{enumerate}

\section{Discrepancies with published tables}\label{app:C}

Table~\ref{tab:10} lists the published values that differ from ours. The notes below the table give the details and the checks.

\begin{table*}
\caption{Discrepancies with published tables. The determinant $|M_{11}|$ of Helfand and Kornegay is our $\tau$. The coefficient $g_{5}(r)$ is the term of order $\rho ^{5}$ of $g(r)$: $[1 + f(r)]\, y_{5}(r)$ in our notation.}\label{tab:10}
\begin{ruledtabular}
\begin{tabular}{>{\raggedright\arraybackslash}p{0.255\textwidth}>{\raggedright\arraybackslash}p{0.255\textwidth}>{\raggedright\arraybackslash}p{0.219\textwidth}>{\raggedright\arraybackslash}p{0.211\textwidth}}
Source & Quantity & Printed & This work \\
\colrule
Helfand and Kornegay 1964~\cite{HelfandKornegay1964}, Table I & Number of labelled PY diagrams with seven points & 94\,560 & 47\,280 \\
Helfand and Kornegay 1964~\cite{HelfandKornegay1964}, Table III & 5 of the 227 lines: three bond strings and two determinants $|M_{11}|$ & $|M_{11}| = 45$ and 50 & $|M_{11}| = 55$ and 40 \\
Carley 1969~\cite{Carley1969}, Table I & Coefficient $g_{5}(r)$ at 20 distances & 19 values of 20 differ from ours in the last digits & Deviations up to $8.9 \times 10^{-5}$, all of the same sign \\
Baram and Rowlinson 1991~\cite{BaramRowlinson1991}, Table 1 & Cluster integral $\cb_{3}$, $d = 3$ & 1.871\,699\,40 & 1.871\,699\,94 \\
Baram and Rowlinson 1991~\cite{BaramRowlinson1991}, Table 2 & $B_{9}/B_{2}^{8}$, $d = 1$, 2, 3, 4 & 0.239\,043, $-0.050\,421$, 0.015\,205, $-0.010\,199$ & 0.239\,049, $-0.050\,424$, 0.015\,198, $-0.010\,196$ \\
Cajahuaringa, Paula Leite and de Koning 2026~\cite{Cajahuaringa2026}, Table I & $B_{10}/B_{2}^{9}$, $d = 2$ & 0.017\,748\,037\,305 & 0.017\,748\,037\,021 \\
\end{tabular}
\end{ruledtabular}
\end{table*}

\begin{itemize}
\item Table III of Helfand and Kornegay 1964~\cite{HelfandKornegay1964} has five misprints in 227 lines. Three are in the bond strings. One string with five points has 8 digits instead of 9. Two strings, one with five points and one with six, describe another diagram of the table: each differs from the right string by one digit. Two misprints are in the determinant $|M_{11}|$ of diagrams with six points: 45 is printed for 55, and 50 for 40. The other 222 lines agree with ours on all five fields.
\item In Table I of Helfand and Kornegay 1964~\cite{HelfandKornegay1964}, the number of labelled PY diagrams with seven points is printed as 94\,560. We find 47\,280, exactly half, by three separate counts. (i) We expand the PY equations in the density, in rational arithmetic, with every bond set to 1: each coefficient then counts diagrams. (ii) We enumerate all labelled diagrams with seven points and test each one against the recursive definition of the PY diagrams. This count uses no equation. (iii) We use the counting series of the PY diagrams, $\Phi = \zeta (1 + \Phi )(1 + 2\Phi )$, with one power of $\zeta$ per field point. Its coefficients are the little Schröder numbers 1, 3, 11, 45, 197, and the count is $2 \times 5! \times 197 = 47\,280$. The three counts also reproduce the printed values at three to six points: 2, 12, 132 and 2\,160.
\item For the coefficient $g_{5}$ of Carley 1969~\cite{Carley1969}, 1 value out of 20 agrees to the last digit. The deviations reach $8.9 \times 10^{-5}$ and all have the same sign. Carley thanks Helfand and Kornegay for these numbers. In his Tables III to VII, the values of the Padé approximants are truncated to four decimals, not rounded: with truncation, his own coefficients give back all 500 values.
\item In Table 2 of Baram and Rowlinson 1991~\cite{BaramRowlinson1991}, the coefficient $B_{9}/B_{2}^{8}$ is printed with six decimals in dimensions 1 to 4, as 0.239\,043, $-0.050\,421$, 0.015\,205 and $-0.010\,199$. We find 0.239\,049, $-0.050\,424$, 0.015\,198 and $-0.010\,196$. The deviations are between $3 \times 10^{-6}$ and $7 \times 10^{-6}$. Our values agree with the 10 digits of Zhang et al. 2015~\cite{Zhang2015} in the four dimensions, and with the 20 digits of Paula Leite et al. 2016~\cite{PaulaLeite2016} in three dimensions. The coefficients $B_{3}$ to $B_{8}$ of the same table are right to one unit of the sixth decimal. The cluster integral $\cb_{9}$ of their Table 1 is right to all its printed digits. This points to the conversion from the cluster integrals $\cb_{n}$ to $B_{9}$, where large terms cancel: it amplifies an error on the $\cb_{n}$ by a factor of several hundred. In Table 1, the cluster integral $\cb_{3}$ in three dimensions is printed as 1.871\,699\,40. The analytical value, in units of $B_{2}^{2}$, is $2 - 2/(9\sqrt{3}) = 1.871\,699\,94$. This is a misprint: the coefficient $B_{3}$ of Table 2 is right.
\item In Table IV of Zhang, Lai and Pettitt 2015~\cite{Zhang2015}, the coefficient $B_{11}/B_{2}^{10}$ in three dimensions was printed as $1.334\,755\,917 \times 10^{-3}$. The authors corrected it to $1.334\,757\,917 \times 10^{-3}$ in an erratum~\cite{Zhang2016}. We find the corrected value, so this entry is not in Table~\ref{tab:10}. Our value comes from two routes: the direct sum over the 900\,969\,091 biconnected graphs with eleven points, and the virial route from $y_{9}(r)$. The two routes agree to $2 \times 10^{-8}$, which is the size of the tail cut at $r = 5\sigma$. Our value also agrees to 20 digits with Table 1 of Paula Leite et al. 2016~\cite{PaulaLeite2016}. In the nine other dimensions of Table IV, the printed values agree with ours to all 10 digits.
\item In Table I of Cajahuaringa, Paula Leite and de Koning 2026~\cite{Cajahuaringa2026}, the virial coefficients of the model in two dimensions, $B_{3}$ to $B_{10}$, are printed with 20 digits. We computed the same coefficients analytically, as fractions. The printed values are right to all 20 digits up to $B_{6}$. Beyond $B_{6}$ they deviate. The deviations of $B_{n}/B_{2}^{n-1}$ from the analytical values are $1 \times 10^{-19}$ $(n = 7)$, $1 \times 10^{-18}$ $(n = 8)$, $9 \times 10^{-17}$ $(n = 9)$ and $3 \times 10^{-10}$ $(n = 10)$. The coefficient $B_{10}/B_{2}^{9}$ is printed as 0.017\,748\,037\,305. The analytical value is 0.017\,748\,037\,021. It agrees with the 10 digits printed by Zhang et al. 2015~\cite{Zhang2015}. The deviation grows with the order, as expected when the terms of the sum cancel more and more. We wrote to the authors. They replied that their calculation used 20 decimal places, and that a recalculation with 30 agrees with our values (S.~Cajahuaringa, private communication, December 2026). The deviations are small. They matter only if the 20 printed digits are all taken as correct. In three dimensions, the coefficients $B_{3}$ to $B_{11}$ of the same group~\cite{PaulaLeite2016} agree with ours to 20 digits.
\item In Carley 1964~\cite{Carley1964}, the full numerical solutions of HNC and PY fit a density unit $(1.100\,\sigma )^{3}$ better than the unrounded one. This is an observation, not an error.
\end{itemize}

\begin{table*}
\caption{The 118 Gaussians of $b_4(r)$, for $\sigma = 1$: $b_4(r) = \sum_i q_i (\pi^4/D_i)^{d/2} \exp(-\alpha_i r^2)$. The weights add up to $-3/4$, and $b_4(0) = -2.703\,355$ for $d = 3$.}\label{tab:b4}
\begin{ruledtabular}
\footnotesize
\begin{tabular}{ccc@{\hspace{1.2em}}ccc@{\hspace{1.2em}}ccc@{\hspace{1.2em}}ccc}
$q$ & $D$ & $\alpha$ & $q$ & $D$ & $\alpha$ & $q$ & $D$ & $\alpha$ & $q$ & $D$ & $\alpha$ \\
\colrule
$-1$ & $21$ & $2/3$ & $2$ & $105$ & $104/105$ & $1$ & $104$ & $15/13$ & $-2$ & $151$ & $209/151$ \\
$1/2$ & $45$ & $2/3$ & $-1/2$ & $16$ & $1$ & $-1$ & $156$ & $15/13$ & $-1/2$ & $160$ & $7/5$ \\
$-1$ & $21$ & $5/7$ & $1/2$ & $28$ & $1$ & $-1$ & $51$ & $20/17$ & $1/2$ & $240$ & $7/5$ \\
$2$ & $40$ & $29/40$ & $9/4$ & $32$ & $1$ & $1$ & $85$ & $20/17$ & $-1$ & $46$ & $3/2$ \\
$-1$ & $75$ & $11/15$ & $-1/4$ & $48$ & $1$ & $-1$ & $44$ & $13/11$ & $-1/6$ & $54$ & $3/2$ \\
$-1$ & $20$ & $3/4$ & $-1$ & $52$ & $1$ & $1$ & $88$ & $13/11$ & $1$ & $74$ & $3/2$ \\
$-2$ & $18$ & $7/9$ & $-5/4$ & $64$ & $1$ & $-1$ & $45$ & $6/5$ & $1/2$ & $80$ & $3/2$ \\
$2$ & $37$ & $29/37$ & $1/4$ & $96$ & $1$ & $-1$ & $55$ & $6/5$ & $1/2$ & $90$ & $3/2$ \\
$1/4$ & $45$ & $4/5$ & $2$ & $34$ & $35/34$ & $1$ & $95$ & $6/5$ & $-1/2$ & $120$ & $3/2$ \\
$-1/2$ & $75$ & $4/5$ & $-2$ & $64$ & $33/32$ & $-2$ & $50$ & $61/50$ & $-1/2$ & $144$ & $3/2$ \\
$1/4$ & $125$ & $4/5$ & $-2$ & $59$ & $61/59$ & $-1$ & $45$ & $11/9$ & $1/6$ & $216$ & $3/2$ \\
$1$ & $36$ & $5/6$ & $2$ & $110$ & $57/55$ & $2$ & $81$ & $11/9$ & $2$ & $71$ & $114/71$ \\
$-1$ & $66$ & $5/6$ & $-1$ & $66$ & $23/22$ & $2$ & $94$ & $115/94$ & $1$ & $69$ & $37/23$ \\
$-2$ & $19$ & $16/19$ & $1$ & $110$ & $23/22$ & $-2$ & $151$ & $185/151$ & $-1$ & $115$ & $37/23$ \\
$2$ & $33$ & $28/33$ & $1$ & $105$ & $37/35$ & $-1$ & $44$ & $5/4$ & $2$ & $79$ & $130/79$ \\
$2$ & $37$ & $32/37$ & $-1$ & $175$ & $37/35$ & $1/2$ & $96$ & $5/4$ & $-2$ & $127$ & $209/127$ \\
$1$ & $40$ & $7/8$ & $2$ & $27$ & $29/27$ & $-1/2$ & $144$ & $5/4$ & $-1$ & $136$ & $28/17$ \\
$-2$ & $59$ & $52/59$ & $1$ & $33$ & $12/11$ & $-1/2$ & $160$ & $5/4$ & $1$ & $204$ & $28/17$ \\
$4$ & $34$ & $15/17$ & $-1$ & $55$ & $12/11$ & $1/2$ & $240$ & $5/4$ & $1/3$ & $81$ & $5/3$ \\
$-2$ & $69$ & $61/69$ & $2$ & $29$ & $32/29$ & $-2$ & $50$ & $32/25$ & $-1$ & $135$ & $5/3$ \\
$-1$ & $60$ & $9/10$ & $-2$ & $47$ & $52/47$ & $2$ & $81$ & $104/81$ & $1$ & $216$ & $5/3$ \\
$1$ & $110$ & $9/10$ & $-4$ & $49$ & $55/49$ & $1/2$ & $96$ & $4/3$ & $-1/3$ & $324$ & $5/3$ \\
$2$ & $32$ & $29/32$ & $2$ & $31$ & $35/31$ & $-1/2$ & $144$ & $4/3$ & $-1/6$ & $108$ & $2$ \\
$-2$ & $59$ & $55/59$ & $-2$ & $54$ & $61/54$ & $-2$ & $49$ & $66/49$ & $-1/2$ & $112$ & $2$ \\
$2$ & $31$ & $29/31$ & $-2$ & $61$ & $69/61$ & $-1$ & $51$ & $23/17$ & $1/2$ & $180$ & $2$ \\
$2$ & $34$ & $16/17$ & $2$ & $98$ & $111/98$ & $1$ & $85$ & $23/17$ & $1/8$ & $192$ & $2$ \\
$-2$ & $59$ & $56/59$ & $-1$ & $56$ & $8/7$ & $-1$ & $55$ & $15/11$ & $-1/4$ & $288$ & $2$ \\
$2$ & $31$ & $30/31$ & $1$ & $84$ & $8/7$ & $1$ & $95$ & $26/19$ & $1/24$ & $432$ & $2$ \\
$-2$ & $66$ & $32/33$ & $-2$ & $53$ & $61/53$ & $1$ & $88$ & $11/8$ &  &  &  \\
$-2$ & $56$ & $55/56$ & $2$ & $86$ & $99/86$ & $2$ & $94$ & $65/47$ &  &  &  \\
\end{tabular}
\end{ruledtabular}
\end{table*}

\section{Sorting the coefficients by number of bonds}\label{app:D}

A diagram with $L$ bonds gets a factor $A^{L}$ for the wider family $f(r) = -A \exp (-r^{2}/\sigma ^{2})$. The case $A = 1$ is the Gaussian-model fluid. For $A < 1$ the particles can overlap: the potential at the origin is finite, $\beta u(0) = -\ln (1 - A)$. So sorting each coefficient by $L$ gives the series for every $A$. This is the same as sorting by the number of independent cycles, as Temperley did for the pressure~\cite{Temperley1977}. The data files give $L$ for every Gaussian up to order $\rho ^{7}$. The chain bonds of Sec.~\ref{sec:skel} keep, in each bond, the leading term of this sorting: the diagrams without a cycle.

\section{The coefficient $b_{4}$}\label{app:E}

Table~\ref{tab:b4} lists the 118 Gaussians of $b_4(r)$.

\section{Ladders as random walks}\label{app:walk}

The constant $K_{\ell}$ of Eq.~(\ref{eq:K}) has a random-walk reading, which gives its limit for long ladders. It is one half of the probability that a random walk is killed on the way. The walk starts at the origin and comes back to it after $\ell + 1$ steps. Each step is Gaussian, with unit variance in each direction $(\sigma = 1)$. At each of its $\ell$ intermediate points the walk is killed with probability $\exp (-\xi ^{2})$, where $\xi$ is its distance from the origin. In one and two dimensions a random walk always comes back, and $K_{\ell}$ tends to 1/2 for long ladders. In three dimensions it can escape, and $K_{\ell}$ tends to 0.340. In four dimensions $K_{\ell}$ first rises to 0.200 at $\ell = 11$, and then decreases to its limit, 0.179. In both cases the limit is $(1 - w_{\infty}^{2})/2$, where $w_{\infty}$ is the probability that a free walk that starts at the origin is never killed. We find $w_{\infty} = 0.566$ in three dimensions and $w_{\infty} = 0.801$ in four. In two dimensions the approach to 1/2 is slow: $K_{\ell} = 0.486$ at $\ell = 3\,000$.

\section{Parameters of the fitted formula}\label{app:fit}

Table~\ref{tab:fit} lists the parameters of the fitted formula of Sec.~\ref{sec:VIII}.

\begin{table*}
\caption{Parameters of the fitted formula for $d = 3$ and $\sigma = 1$: one line per order $m$, with $a_m$, then $p_{m0}$ to $p_{m8}$. The notation $1.5\mathrm{e}{-}03$ means $1.5 \times 10^{-3}$. Empty cells are zero.}\label{tab:fit}
\begin{ruledtabular}
\begin{tabular}{ccccccc}
$m$ & $a_m$ & $p_{m0}$ & $p_{m1}$ & $p_{m2}$ & $p_{m3}$ & $p_{m4}$ \\
\colrule
2 & 1.000000 & $-6.851484\mathrm{e}{-}01$ &  &  &  &  \\
3 & 1.037744 & $2.324360\mathrm{e}{+}00$ & $1.391790\mathrm{e}{+}00$ & $1.486364\mathrm{e}{-}01$ & $1.302043\mathrm{e}{-}03$ & $9.125385\mathrm{e}{-}04$ \\
4 & 0.955810 & $-2.703389\mathrm{e}{+}00$ & $-3.744083\mathrm{e}{+}00$ & $-1.262631\mathrm{e}{+}00$ & $-1.066436\mathrm{e}{-}01$ & $3.791649\mathrm{e}{-}03$ \\
5 & 0.883934 & $-5.358552\mathrm{e}{+}00$ & $2.538191\mathrm{e}{+}00$ & $2.723646\mathrm{e}{+}00$ & $7.413907\mathrm{e}{-}01$ & $3.617021\mathrm{e}{-}02$ \\
6 & 0.779808 & $2.625234\mathrm{e}{+}01$ & $1.191859\mathrm{e}{+}01$ & $-1.061809\mathrm{e}{+}00$ & $-1.132691\mathrm{e}{+}00$ & $-3.263197\mathrm{e}{-}01$ \\
7 & 0.738797 & $-2.970316\mathrm{e}{+}01$ & $-4.319727\mathrm{e}{+}01$ & $-1.137343\mathrm{e}{+}01$ & $-2.997416\mathrm{e}{-}01$ & $4.371641\mathrm{e}{-}01$ \\
8 & 0.690313 & $-7.864746\mathrm{e}{+}01$ & $3.673622\mathrm{e}{+}01$ & $3.317335\mathrm{e}{+}01$ & $5.218511\mathrm{e}{+}00$ & $1.260233\mathrm{e}{+}00$ \\
9 & 0.648645 & $3.428857\mathrm{e}{+}02$ & $1.455977\mathrm{e}{+}02$ & $-2.016979\mathrm{e}{+}01$ & $-1.454400\mathrm{e}{+}01$ & $-2.503443\mathrm{e}{+}00$ \\
10 & 0.583824 & $-3.257931\mathrm{e}{+}02$ & $-5.308269\mathrm{e}{+}02$ & $-1.173926\mathrm{e}{+}02$ & $2.327340\mathrm{e}{+}01$ & $-6.056675\mathrm{e}{+}00$ \\
\colrule
$m$ & & $p_{m5}$ & $p_{m6}$ & $p_{m7}$ & $p_{m8}$ & \\
\colrule
4 &  & $-8.858547\mathrm{e}{-}04$ &  &  &  &  \\
5 &  & $-2.505696\mathrm{e}{-}03$ & $4.056200\mathrm{e}{-}04$ &  &  &  \\
6 &  & $2.397432\mathrm{e}{-}02$ & $-1.418150\mathrm{e}{-}03$ &  &  &  \\
7 &  & $1.212323\mathrm{e}{-}01$ & $-1.143802\mathrm{e}{-}02$ & $6.268456\mathrm{e}{-}04$ & $-4.992210\mathrm{e}{-}06$ &  \\
8 &  & $-4.245604\mathrm{e}{-}01$ & $1.065789\mathrm{e}{-}02$ & $2.142740\mathrm{e}{-}04$ & $-4.242131\mathrm{e}{-}05$ &  \\
9 &  & $-5.666219\mathrm{e}{-}01$ & $1.704382\mathrm{e}{-}01$ & $-1.048159\mathrm{e}{-}02$ & $3.112157\mathrm{e}{-}04$ &  \\
10 &  & $4.449107\mathrm{e}{+}00$ & $-5.534946\mathrm{e}{-}01$ & $2.577456\mathrm{e}{-}02$ & $-5.665588\mathrm{e}{-}04$ &  \\
\end{tabular}
\end{ruledtabular}
\end{table*}

\bibliography{refs}

@incollection{UhlenbeckFord1962,
  author = {Uhlenbeck, G. E. and Ford, G. W.},
  title = {The theory of linear graphs with applications to the theory of the virial development of the properties of gases},
  booktitle = {Studies in Statistical Mechanics},
  editor = {de Boer, J. and Uhlenbeck, G. E.},
  volume = {1},
  publisher = {North-Holland},
  address = {Amsterdam},
  pages = {119},
  year = {1962}
}

@article{HelfandKornegay1964,
  author = {Helfand, E. and Kornegay, R. L.},
  title = {Study of the pair correlation function diagrams},
  journal = {Physica},
  volume = {30},
  pages = {1481},
  year = {1964},
  doi = {10.1016/0031-8914(64)90174-0}
}

@article{Carley1964,
  author = {Carley, D. D.},
  title = {Radial distribution functions for the {G}aussian model},
  journal = {Phys. Rev.},
  volume = {136},
  pages = {A127},
  year = {1964},
  doi = {10.1103/PhysRev.136.A127}
}

@article{Carley1969,
  author = {Carley, D. D.},
  title = {{P}ad{\'e} approximants for radial distribution functions of the {G}aussian model},
  journal = {J. Chem. Phys.},
  volume = {51},
  pages = {3718},
  year = {1969},
  doi = {10.1063/1.1672585}
}

@article{HelfandWasserman1972,
  author = {Helfand, E. and Wasserman, Z.},
  title = {Correlation functions for a mixture of {G}aussian molecules},
  journal = {J. Chem. Phys.},
  volume = {57},
  pages = {1480},
  year = {1972},
  doi = {10.1063/1.1678428}
}

@article{Chung1976,
  author = {Chung, H. S.},
  title = {Generalized integral equations of classical fluids},
  journal = {J. Phys. Chem.},
  volume = {80},
  pages = {1321},
  year = {1976},
  doi = {10.1021/j100553a013}
}

@article{Temperley1977,
  author = {Temperley, H. N. V.},
  title = {On the possible transition of the {G}aussian model of an imperfect gas},
  journal = {Proc. R. Soc. Lond. A},
  volume = {357},
  pages = {345},
  year = {1977},
  doi = {10.1098/rspa.1977.0172}
}

@article{BaramLuban1986,
  author = {Baram, A. and Luban, M.},
  title = {The {G}aussian model of a fluid in dimensions {$D = 0$, $-2$}: an exact solution},
  journal = {J. Phys. A: Math. Gen.},
  volume = {19},
  pages = {L585},
  year = {1986},
  doi = {10.1088/0305-4470/19/10/005}
}

@article{BaramLuban1987,
  author = {Baram, A. and Luban, M.},
  title = {Universality of the cluster integrals of repulsive systems},
  journal = {Phys. Rev. A},
  volume = {36},
  pages = {760},
  year = {1987},
  doi = {10.1103/PhysRevA.36.760}
}

@article{BaramRowlinson1991,
  author = {Baram, A. and Rowlinson, J. S.},
  title = {Studies of the {G}aussian model. 1. {T}he one-component system},
  journal = {Mol. Phys.},
  volume = {74},
  pages = {707},
  year = {1991},
  doi = {10.1080/00268979100102521}
}

@article{Adin1992,
  author = {Adin, R. M.},
  title = {The {G}aussian model for fluids and covering a graph by spanning trees},
  journal = {J. Phys. A: Math. Gen.},
  volume = {25},
  pages = {L433},
  year = {1992},
  doi = {10.1088/0305-4470/25/8/009}
}

@article{LaiFisher1995,
  author = {Lai, S.-N. and Fisher, M. E.},
  title = {The universal repulsive-core singularity and {Y}ang--{L}ee edge criticality},
  journal = {J. Chem. Phys.},
  volume = {103},
  pages = {8144},
  year = {1995},
  doi = {10.1063/1.470178}
}

@article{Zhang2015,
  author = {Zhang, C. and Lai, C.-L. and Pettitt, B. M.},
  title = {Computation of virial coefficients from integral equations},
  journal = {J. Chem. Phys.},
  volume = {142},
  pages = {214110},
  year = {2015},
  doi = {10.1063/1.4921790}
}

@article{Zhang2016,
  author = {Zhang, C. and Lai, C.-L. and Pettitt, B. M.},
  title = {Erratum: ``{C}omputation of virial coefficients from integral equations'' [{J. Chem. Phys.} \textbf{142}, 214110 (2015)]},
  journal = {J. Chem. Phys.},
  volume = {144},
  pages = {229901},
  year = {2016},
  doi = {10.1063/1.4953659}
}

@article{PaulaLeite2016,
  author = {Paula Leite, R. and Freitas, R. and Azevedo, R. and de Koning, M.},
  title = {The {U}hlenbeck-{F}ord model: Exact virial coefficients and application as a reference system in fluid-phase free-energy calculations},
  journal = {J. Chem. Phys.},
  volume = {145},
  pages = {194101},
  year = {2016},
  doi = {10.1063/1.4967775}
}

@article{Cajahuaringa2026,
  author = {Cajahuaringa, S. and Paula Leite, R. and de Koning, M.},
  title = {The {U}hlenbeck--{F}ord model in two dimensions: Reference system for fluid-phase free-energy calculations},
  journal = {J. Chem. Phys.},
  volume = {165},
  pages = {164101},
  year = {2026},
  doi = {10.1063/5.0354001},
  archivePrefix = {arXiv},
  eprint = {2607.23824v1}
}

@article{Shaul2011,
  author = {Shaul, K. R. S. and Schultz, A. J. and Perera, A. and Kofke, D. A.},
  title = {Integral-equation theories and {M}ayer-sampling {M}onte {C}arlo: a tandem approach for computing virial coefficients of simple fluids},
  journal = {Mol. Phys.},
  volume = {109},
  pages = {2395},
  year = {2011},
  doi = {10.1080/00268976.2011.615764}
}

@article{ClisbyMcCoy2006,
  author = {Clisby, N. and McCoy, B. M.},
  title = {Ninth and tenth order virial coefficients for hard spheres in {$D$} dimensions},
  journal = {J. Stat. Phys.},
  volume = {122},
  pages = {15},
  year = {2006},
  doi = {10.1007/s10955-005-8080-0}
}

@article{McKay1998,
  author = {McKay, B. D.},
  title = {Isomorph-free exhaustive generation},
  journal = {J. Algorithms},
  volume = {26},
  pages = {306},
  year = {1998},
  doi = {10.1006/jagm.1997.0898}
}

@article{Verlet1980,
  author = {Verlet, L.},
  title = {Integral equations for classical fluids. {I}. {T}he hard sphere case},
  journal = {Mol. Phys.},
  volume = {41},
  pages = {183},
  year = {1980},
  doi = {10.1080/00268978000102671}
}

@article{MartynovSarkisov1983,
  author = {Martynov, G. A. and Sarkisov, G. N.},
  title = {Exact equations and the theory of liquids. {V}},
  journal = {Mol. Phys.},
  volume = {49},
  pages = {1495},
  year = {1983},
  doi = {10.1080/00268978300102111}
}

@article{RogersYoung1984,
  author = {Rogers, F. J. and Young, D. A.},
  title = {New, thermodynamically consistent, integral equation for simple fluids},
  journal = {Phys. Rev. A},
  volume = {30},
  pages = {999},
  year = {1984},
  doi = {10.1103/PhysRevA.30.999}
}

@article{Ballone1986,
  author = {Ballone, P. and Pastore, G. and Galli, G. and Gazzillo, D.},
  title = {Additive and non-additive hard sphere mixtures: {M}onte {C}arlo simulation and integral equation results},
  journal = {Mol. Phys.},
  volume = {59},
  pages = {275},
  year = {1986},
  doi = {10.1080/00268978600102071}
}

@article{Levesque2012,
  author = {Levesque, M. and Vuilleumier, R. and Borgis, D.},
  title = {Scalar fundamental measure theory for hard spheres in three dimensions: Application to hydrophobic solvation},
  journal = {J. Chem. Phys.},
  volume = {137},
  pages = {034115},
  year = {2012},
  doi = {10.1063/1.4734009}
}

@misc{Sergiievskyi2015,
  author = {Sergiievskyi, V. and Jeanmairet, G. and Levesque, M. and Borgis, D.},
  title = {Pressure correction in classical density functional theory: Hyper netted chain and hard sphere bridge functionals},
  archivePrefix = {arXiv},
  eprint = {1509.01409},
  year = {2015}
}

@misc{Gageat2017,
  author = {Gageat, C. and Belloni, L. and Borgis, D. and Levesque, M.},
  title = {Bridge functional for the molecular density functional theory with consistent pressure and surface tension and its importance for solvation in water},
  archivePrefix = {arXiv},
  eprint = {1709.10139},
  year = {2017}
}

@article{Belloni2017,
  author = {Belloni, L.},
  title = {Exact molecular direct, cavity, and bridge functions in water system},
  journal = {J. Chem. Phys.},
  volume = {147},
  pages = {164121},
  year = {2017},
  doi = {10.1063/1.5001684}
}

@article{Mohamed2025,
  author = {Mohamed, M. H. and Belloni, L. and Borgis, D. and Ingrosso, F. and Carof, A.},
  title = {Molecular integral equations theory in the near critical region of {CO$_2$}},
  journal = {J. Mol. Liq.},
  volume = {418},
  pages = {126623},
  year = {2025},
  doi = {10.1016/j.molliq.2024.126623}
}

@article{KwakKofke2005,
  author = {Kwak, S. K. and Kofke, D. A.},
  title = {Evaluation of bridge-function diagrams via {M}ayer-sampling {M}onte {C}arlo simulation},
  journal = {J. Chem. Phys.},
  volume = {122},
  pages = {104508},
  year = {2005},
  doi = {10.1063/1.1860559}
}

@article{KolafaLabik2006,
  author = {Kolafa, J. and Lab{\'\i}k, S.},
  title = {Density expansion of the radial distribution and bridge functions of the hard sphere fluid},
  journal = {Mol. Phys.},
  volume = {104},
  pages = {1915},
  year = {2006},
  doi = {10.1080/00268970600664925}
}

@article{GoodallLee2021,
  author = {Goodall, R. E. A. and Lee, A. A.},
  title = {Data-driven approximations to the bridge function yield improved closures for the {O}rnstein--{Z}ernike equation},
  journal = {Soft Matter},
  volume = {17},
  pages = {5393},
  year = {2021},
  doi = {10.1039/D1SM00402F}
}

@article{Sammuller2023,
  author = {Samm{\"u}ller, F. and Hermann, S. and de las Heras, D. and Schmidt, M.},
  title = {Neural functional theory for inhomogeneous fluids: Fundamentals and applications},
  journal = {Proc. Natl. Acad. Sci. U.S.A.},
  volume = {120},
  pages = {e2312484120},
  year = {2023},
  doi = {10.1073/pnas.2312484120}
}

@misc{Panholzer2025,
  author = {Panholzer, M. and Haring, M. and Wallek, T. and Zillich, R. E.},
  title = {The bridge function as a functional of the radial distribution function: Operator learning and application},
  archivePrefix = {arXiv},
  eprint = {2505.17840},
  year = {2025}
}

@article{Rast1999,
  author = {Rast, S. and Fries, P. H. and Krienke, H.},
  title = {A new biased {M}onte-{C}arlo method for computing coefficients of the bridge functions of liquids},
  journal = {Mol. Phys.},
  volume = {96},
  pages = {1543},
  year = {1999},
  doi = {10.1080/00268979909483097}
}

@article{Perkyns2002,
  author = {Perkyns, J. S. and Dyer, K. M. and Pettitt, B. M.},
  title = {Computationally useful bridge diagram series. {II}. {D}iagrams in {$h$}-bonds},
  journal = {J. Chem. Phys.},
  volume = {116},
  pages = {9404},
  year = {2002},
  doi = {10.1063/1.1473660}
}

@article{OrnsteinZernike1914,
  author = {Ornstein, L. S. and Zernike, F.},
  title = {Accidental deviations of density and opalescence at the critical point of a single substance},
  journal = {Proc. K. Ned. Akad. Wet.},
  volume = {17},
  pages = {793},
  year = {1914}
}

@article{Salsburg1953,
  author = {Salsburg, Z. W. and Zwanzig, R. W. and Kirkwood, J. G.},
  title = {Molecular distribution functions in a one-dimensional fluid},
  journal = {J. Chem. Phys.},
  volume = {21},
  pages = {1098},
  year = {1953},
  doi = {10.1063/1.1699116}
}

@article{PercusYevick1958,
  author = {Percus, J. K. and Yevick, G. J.},
  title = {Analysis of classical statistical mechanics by means of collective coordinates},
  journal = {Phys. Rev.},
  volume = {110},
  pages = {1},
  year = {1958},
  doi = {10.1103/PhysRev.110.1}
}

@article{vanLeeuwen1959,
  author = {van Leeuwen, J. M. J. and Groeneveld, J. and de Boer, J.},
  title = {New method for the calculation of the pair correlation function. {I}},
  journal = {Physica},
  volume = {25},
  pages = {792},
  year = {1959},
  doi = {10.1016/0031-8914(59)90004-7}
}

@article{MoritaHiroike1960,
  author = {Morita, T. and Hiroike, K.},
  title = {A new approach to the theory of classical fluids. {I}},
  journal = {Prog. Theor. Phys.},
  volume = {23},
  pages = {1003},
  year = {1960},
  doi = {10.1143/ptp.23.1003}
}

@article{Evans1979,
  author = {Evans, R.},
  title = {The nature of the liquid-vapour interface and other topics in the statistical mechanics of non-uniform, classical fluids},
  journal = {Adv. Phys.},
  volume = {28},
  pages = {143},
  year = {1979},
  doi = {10.1080/00018737900101365}
}

@book{HansenMcDonald2013,
  author = {Hansen, J.-P. and McDonald, I. R.},
  title = {Theory of Simple Liquids},
  edition = {4th},
  publisher = {Academic Press},
  address = {Amsterdam},
  year = {2013}
}

@article{Jeanmairet2013,
  author = {Jeanmairet, G. and Levesque, M. and Vuilleumier, R. and Borgis, D.},
  title = {Molecular density functional theory of water},
  journal = {J. Phys. Chem. Lett.},
  volume = {4},
  pages = {619},
  year = {2013},
  doi = {10.1021/jz301956b}
}

@article{Ding2017,
  author = {Ding, L. and Levesque, M. and Borgis, D. and Belloni, L.},
  title = {Efficient molecular density functional theory using generalized spherical harmonics expansions},
  journal = {J. Chem. Phys.},
  volume = {147},
  pages = {094107},
  year = {2017},
  doi = {10.1063/1.4994281}
}

@book{Santos2016,
  author = {Santos, A.},
  title = {A Concise Course on the Theory of Classical Liquids},
  publisher = {Springer},
  address = {Cham},
  year = {2016},
  note = {Chap.~5},
  doi = {10.1007/978-3-319-29668-5_5}
}

@article{MonteroSantos2019,
  author = {Montero, A. M. and Santos, A.},
  title = {Triangle-well and ramp interactions in one-dimensional fluids: A fully analytic exact solution},
  journal = {J. Stat. Phys.},
  volume = {175},
  pages = {269},
  year = {2019},
  doi = {10.1007/s10955-019-02255-x}
}

@article{KolafaLabikMalijevsky2002,
  author = {Kolafa, J. and Lab{\'\i}k, S. and Malijevsk{\'y}, A.},
  title = {The bridge function of hard spheres by direct inversion of computer simulation data},
  journal = {Mol. Phys.},
  volume = {100},
  pages = {2629},
  year = {2002},
  doi = {10.1080/00268970210136357}
}

@article{LlanoRestrepoChapman1994,
  author = {Llano-Restrepo, M. and Chapman, W. G.},
  title = {Bridge function and cavity correlation function for the soft sphere fluid from simulation: Implications on closure relations},
  journal = {J. Chem. Phys.},
  volume = {100},
  pages = {5139},
  year = {1994},
  doi = {10.1063/1.467241}
}

@article{Poll1988,
  author = {Poll, P. D. and Ashcroft, N. W. and DeWitt, H. E.},
  title = {One-component plasma bridge function},
  journal = {Phys. Rev. A},
  volume = {37},
  pages = {1672},
  year = {1988},
  doi = {10.1103/PhysRevA.37.1672}
}

@article{Rosenfeld1997,
  author = {Rosenfeld, Y. and Schmidt, M. and L{\"o}wen, H. and Tarazona, P.},
  title = {Fundamental-measure free-energy density functional for hard spheres: Dimensional crossover and freezing},
  journal = {Phys. Rev. E},
  volume = {55},
  pages = {4245},
  year = {1997},
  doi = {10.1103/PhysRevE.55.4245}
}

@article{TarazonaRosenfeld1997,
  author = {Tarazona, P. and Rosenfeld, Y.},
  title = {From zero-dimension cavities to free-energy functionals for hard disks and hard spheres},
  journal = {Phys. Rev. E},
  volume = {55},
  pages = {R4873},
  year = {1997},
  doi = {10.1103/PhysRevE.55.R4873}
}

@article{Kirchhoff1847,
  author = {Kirchhoff, G.},
  title = {{Ueber die Aufl{\"o}sung der Gleichungen, auf welche man bei der Untersuchung der linearen Vertheilung galvanischer Str{\"o}me gef{\"u}hrt wird}},
  journal = {Ann. Phys. (Leipzig)},
  volume = {148},
  pages = {497},
  year = {1847},
  doi = {10.1002/andp.18471481202}
}

@article{Bareiss1968,
  author = {Bareiss, E. H.},
  title = {Sylvester's identity and multistep integer-preserving {G}aussian elimination},
  journal = {Math. Comp.},
  volume = {22},
  pages = {565},
  year = {1968},
  doi = {10.1090/S0025-5718-1968-0226829-0}
}

@article{Dekker1971,
  author = {Dekker, T. J.},
  title = {A floating-point technique for extending the available precision},
  journal = {Numer. Math.},
  volume = {18},
  pages = {224},
  year = {1971},
  doi = {10.1007/BF01397083}
}

@inproceedings{Hida2001,
  author = {Hida, Y. and Li, X. S. and Bailey, D. H.},
  title = {Algorithms for quad-double precision floating point arithmetic},
  booktitle = {Proceedings of the 15th IEEE Symposium on Computer Arithmetic},
  publisher = {IEEE},
  pages = {155},
  year = {2001},
  doi = {10.1109/ARITH.2001.930115}
}

@article{Stillinger1976,
  author = {Stillinger, F. H.},
  title = {Phase transitions in the {G}aussian core system},
  journal = {J. Chem. Phys.},
  volume = {65},
  pages = {3968},
  year = {1976},
  doi = {10.1063/1.432891}
}

@article{Wheatley2013,
  author = {Wheatley, R. J.},
  title = {Calculation of high-order virial coefficients with applications to hard and soft spheres},
  journal = {Phys. Rev. Lett.},
  volume = {110},
  pages = {200601},
  year = {2013},
  doi = {10.1103/PhysRevLett.110.200601}
}

@article{Labelle2007,
  author = {Labelle, G. and Leroux, P. and Ducharme, M. G.},
  title = {Graph weights arising from {M}ayer's theory of cluster integrals},
  journal = {S{\'e}m. Lothar. Combin.},
  volume = {54},
  pages = {B54m},
  year = {2007}
}

@misc{OEISA002218,
  author = {{OEIS Foundation Inc.}},
  note = {{T}he On-Line Encyclopedia of Integer Sequences, sequence A002218, \url{https://oeis.org/A002218}},
  year = {2026}
}

@misc{OEISA001349,
  author = {{OEIS Foundation Inc.}},
  note = {{T}he On-Line Encyclopedia of Integer Sequences, sequence A001349, \url{https://oeis.org/A001349}},
  year = {2026}
}

@article{vanLeeuwen2023,
  author = {van Leeuwen, J. M. J.},
  title = {Extension of the {U}hlenbeck--{F}ord model with an attraction},
  journal = {Physica A},
  volume = {612},
  pages = {128475},
  year = {2023},
  doi = {10.1016/j.physa.2023.128475}
}

@incollection{Montroll1952,
  author = {Montroll, E. W. and Berlin, T. H. and Hart, R. W.},
  booktitle = {Changements de Phases},
  publisher = {Soci{\'e}t{\'e} de Chimie Physique},
  address = {Paris},
  pages = {211},
  year = {1952}
}

@article{WattsHenderson1969,
  author = {Watts, R. O. and Henderson, D.},
  title = {Equation of state of {G}aussian molecules},
  journal = {J. Chem. Phys.},
  volume = {50},
  pages = {1651},
  year = {1969},
  doi = {10.1063/1.1671254}
}

@article{Sammuller2024,
  author = {Samm{\"u}ller, F. and Hermann, S. and Schmidt, M.},
  title = {Why neural functionals suit statistical mechanics},
  journal = {J. Phys.: Condens. Matter},
  volume = {36},
  pages = {243002},
  year = {2024},
  doi = {10.1088/1361-648X/ad326f}
}

@article{SammullerSchmidt2026,
  author = {Samm{\"u}ller, F. and Schmidt, M.},
  title = {Determining the chemical potential via universal density functional learning},
  journal = {Phys. Rev. Lett.},
  volume = {136},
  pages = {068202},
  year = {2026},
  doi = {10.1103/7bqn-y2d7}
}

@article{PuibassetBelloni2012,
  author = {Puibasset, J. and Belloni, L.},
  title = {Bridge function for the dipolar fluid from simulation},
  journal = {J. Chem. Phys.},
  volume = {136},
  pages = {154503},
  year = {2012},
  doi = {10.1063/1.4703899}
}

@article{BelloniPuibasset2017,
  author = {Belloni, L. and Puibasset, J.},
  title = {Finite-size corrections in simulation of dipolar fluids},
  journal = {J. Chem. Phys.},
  volume = {147},
  pages = {224110},
  year = {2017},
  doi = {10.1063/1.5005912}
}

@article{Belloni2018,
  author = {Belloni, L.},
  title = {Finite-size corrections in numerical simulation of liquid water},
  journal = {J. Chem. Phys.},
  volume = {149},
  pages = {094111},
  year = {2018},
  doi = {10.1063/1.5046835}
}

@article{LebowitzPercus1961,
  author = {Lebowitz, J. L. and Percus, J. K.},
  title = {Thermodynamic properties of small systems},
  journal = {Phys. Rev.},
  volume = {124},
  pages = {1673},
  year = {1961},
  doi = {10.1103/PhysRev.124.1673}
}

@article{LebowitzPercus1961LongRange,
  author = {Lebowitz, J. L. and Percus, J. K.},
  title = {Long-range correlations in a closed system with applications to nonuniform fluids},
  journal = {Phys. Rev.},
  volume = {122},
  pages = {1675},
  year = {1961},
  doi = {10.1103/PhysRev.122.1675}
}

@article{Louis2000,
  author  = {Louis, A. A. and Bolhuis, P. G. and Hansen, J. P. and Meijer, E. J.},
  title = {Can polymer coils be modeled as ``soft colloids''?},
  journal = {Phys. Rev. Lett.},
  volume  = {85},
  pages   = {2522},
  year    = {2000},
  doi     = {10.1103/PhysRevLett.85.2522}
}

@article{Likos2001,
  author  = {Likos, C. N.},
  title = {Effective interactions in soft condensed matter physics},
  journal = {Phys. Rep.},
  volume  = {348},
  pages   = {267},
  year    = {2001},
  doi     = {10.1016/S0370-1573(00)00141-1}
}

\end{document}